\documentclass[twocolumn, floatfix, prb, aps, showpacs, longbibliography]{revtex4-2}
\usepackage{graphicx, amssymb, xcolor, amsmath}
\usepackage{nicefrac}
\usepackage{multirow, array, booktabs}
\usepackage{longtable}
\usepackage{float}
\usepackage{romannum}
\usepackage{mathtools}
\usepackage{bbm}
\usepackage{mathrsfs}
\usepackage{IEEEtrantools}
\usepackage{bm}
\usepackage{braket}

\usepackage[titletoc, title]{appendix}
\usepackage[colorlinks, bookmarks=true, citecolor=blue, linkcolor=red, urlcolor=blue]{hyperref}
\usepackage{orcidlink}
\AtBeginDocument{\pagenumbering{arabic}}
\begin{document}

\title{Three-density correlations, triplet amplitudes, and the dispersion of the density-wave mode for three-body interactions in fractional quantum Hall fluids}

\author{Abhijeet Patel\orcidlink{0009-0002-5582-6363}}
\email{abhijeet.patel@students.iiserpune.ac.in}
\affiliation{Indian Institute of Science Education and Research, Pune, India 411008}
 
\author{Rakesh K. Dora\orcidlink{0009-0009-0043-2982}}
\email{rakeshdora@iitb.ac.in}
\affiliation{Department of Physics, Indian Institute of Technology Bombay, Mumbai, MH 400076, India}

\author{Ajit C. Balram\orcidlink{0000-0002-8087-6015}}
\email{cb.ajit@gmail.com}
\affiliation{Institute of Mathematical Sciences, CIT Campus, Chennai 600113, India}
\affiliation{Homi Bhabha National Institute, Training School Complex, Anushaktinagar, Mumbai 400094, India} 

\date{\today}

\begin{abstract}
We introduce and study three-body density correlators on the Haldane sphere in the fractional quantum Hall (FQH) regime. These correlators generalize the static structure factor to three-point density correlations and provide a framework for calculating triplet amplitudes in FQH states and analyzing neutral excitations within the Girvin–MacDonald–Platzman (GMP) density-mode ansatz. For a range of bosonic and fermionic FQH states, including the Laughlin, Moore–Read, and Read–Rezayi states, we use these correlators to calculate the real-space density profiles of the GMP mode and its dispersion for three-body interactions. We also derive an exact relation between the unprojected three-body density correlator and its lowest-Landau-level-projected counterpart, analogous to the corresponding relation for the static structure factor. This allows us to obtain projected correlators from Monte Carlo evaluations of unprojected correlators, extending our calculations to systems beyond the reach of exact diagonalization. Applying this framework to the Gaffnian and Haffnian states, which are believed to be gapless, we find that their GMP density modes nevertheless remain gapped. Thus, the gapless excitation in these states is not the GMP density mode.
\end{abstract}

\maketitle

\section{Introduction}

Ever since its discovery in 1982~\cite{Tsui82}, the fractional quantum Hall (FQH) effect has profoundly shaped our understanding of strongly interacting many-body systems. It provided the first experimental realization of a phase with intrinsic topological order~\cite{Wen95} which cannot be characterized by a local order parameter and therefore lies beyond the Ginzburg--Landau paradigm of symmetry breaking. FQH fluids host fractionally charged quasiparticles obeying anyonic statistics~\cite{Laughlin83, Arovas84, Leinaas77}, and both properties have been observed experimentally~\cite{de-Picciotto97, Nakamura20, Bartolomei20}. Certain exotic FQH states are also predicted to support non-Abelian anyons, whose braiding could enable fault-tolerant topological quantum computation~\cite{Kitaev03, Freedman03, Nayak08}.

Much of our understanding of the FQH effect has emerged from the study of trial wavefunctions, such as those proposed by Laughlin~\cite{Laughlin83}, Jain's composite fermion (CF) and parton constructions~\cite{Jain89, Jain89b}, Moore--Read (MR)~\cite{Moore91}, and $k$-cluster Read-Rezayi (RR$k$)~\cite{Read99}, among others. These trial states often provide good microscopic descriptions of the ground states of Coulomb interactions in certain Landau levels (LLs)~\cite{Ambrumenil88, Morf98, Morf02, Kusmierz18, Balram20b, Balram21b}, although they are not exact ground states of the corresponding Coulomb Hamiltonians. Typically, these states possess well-defined clustering properties, characterized by how their wavefunctions vanish as a certain number of particles approach one another. These properties enable the construction of model Hamiltonians for which the trial states are exact densest zero-energy ground states. The Laughlin states and certain Jain states are unique densest ground states of the shortest-range two-body interactions when the occupancy is restricted to a specified number of the lowest LLs, which are taken to be degenerate~\cite{Haldane83, Trugman85, Rezayi91, Wen91, Wu17, Bandyopadhyay18, Bandyopadhyay20, Ahari23}. The MR and RR$k$ states are exact densest zero-energy ground states of the shortest-range three-body and $(k{+}1)$-body interactions, respectively, in the lowest Landau level (LLL)~\cite{Greiter91, Greiter92a, Read99}. These states are of particular interest because they support quasiparticle excitations with non-Abelian statistics. Interestingly, MR, or its hole-conjugate, the anti-Pfaffian (aPf)~\cite{Levin07, Lee07}, and the hole-conjugate of the RR$3$ state, anti-RR$3$, appear numerically to be the leading candidates for describing the experimentally observed plateaus at filling factors of $5/2$~\cite{Willett87, Morf98, Rezayi00, Morf02, Scarola02, Pakrouski15, Rezayi17, Balram18, Mishmash18} and $12/5$~\cite{Xia04, Pan08, Choi08, Kumar10, Zhang12, Rezayi09, Wojs09, Zaletel12, Zhu15, Pakrouski16} in GaAs or in the analogous setting in bilayer graphene~\cite{Zibrov16, Huang22, Assouline23, Kumar24, Hu24, Kumar25}, respectively.

Beyond the ground states, neutral excitations of FQH fluids have recently attracted renewed attention, particularly the identification of FQH ``gravitons''~\cite{Haldane11, Golkar16, Liou19, Balram21d, Nguyen22, Wang22, Balram24, Liang24, Bose25, Yang26}. The FQH graviton corresponds to the long-wavelength limit of the Girvin--MacDonald--Platzman (GMP)~\cite{Girvin85, Girvin86} density mode, which describes neutral excitations as density modulations on top of the ground state. Within the single-mode approximation (SMA), GMP proposed a trial state for the neutral excitation that is obtained by applying the LLL-projected density operator to the ground state. Subsequent studies have shown that the GMP ansatz gives a good description of the lowest-lying neutral excitation for certain FQH states, particularly in the long-wavelength/graviton limit. However, its accuracy deteriorates at larger wavenumbers, and for certain other states the ansatz fails altogether~\cite{He94, Kamilla96b, Park00a, Scarola00, Balram21d, Dora24, Balram24, Dora25}. Despite these limitations, the SMA has a distinct advantage: the GMP-mode energy, which provides a variational upper bound to the excitation energy over an exact ground state, can be determined entirely from ground-state correlation functions.

For two-body interactions, the GMP mode has been extensively studied. Its dispersion has been calculated on the noncompact disk~\cite{Girvin86, Fulsebakke23, Kundu26a}, as well as the compact spherical~\cite{Dora24, Dora25} and torus geometries~\cite{Repellin14, Repellin15}. In contrast, the GMP mode for three-body interactions has received comparatively little attention~\cite{Kang17}. Besides serving as parent Hamiltonians for many FQH states as described above, three-body interactions also arise naturally as effective interactions due to Landau-level mixing (LLM)~\cite{Bishara09, Peterson13, Sodemann13, Simon13}. The contributions of these effective three-body interactions to FQH-state energies are determined by triplet amplitudes~\cite{Wojs05a}. However, a description of these amplitudes in terms of ground-state correlation functions has been lacking. In this work, we address this gap by extending the correlation-function approach previously developed for two-body interactions to three-body interactions. Specifically, we introduce the three-body density correlator, the three-body analogue of the static structure factor, and use it to calculate triplet amplitudes and the dispersion of the GMP mode for three-body interactions in a range of FQH states on the sphere. We derive an exact relation between the unprojected and LLL-projected forms for the three-body correlator, which allows us to obtain projected correlators from Monte Carlo (MC) evaluations of unprojected correlators, and thereby study larger systems than those accessible to exact diagonalization. We also employ this framework to obtain the real-space density profile of the GMP mode, since the expectation value of the density operator in the GMP state naturally connects to a three-body density correlator. Applying our framework to the gapless Gaffnian and Haffnian states~\cite{Simon07b, Green02}, we find that their GMP modes remain gapped for their model Hamiltonians, indicating that their gapless excitation is distinct from the GMP density mode.

The paper is organized as follows. In Sec.~\ref{sec: Background}, we set up the FQH problem on the Haldane sphere and briefly review density operators and the static structure factor, which is the two-point density correlation function. There we also discuss $n$-body pseudopotentials~\cite{Haldane83} and introduce the trial FQH wavefunctions considered in our work. In Sec.~\ref{sec: threeB_correlations}, we define the three-body density correlator, analogous to the static structure factor, and derive an exact relation between its unprojected and the LLL-projected forms. Since Monte Carlo (MC) simulations provide direct access to the unprojected correlators, this relation serves as the essential bridge between our MC evaluations and the physically relevant correlators within the LLL subspace. We then introduce the three-body interaction potential and show that its expectation value can be expressed in terms of three-density and two-density correlators. In Sec.~\ref{sec: Triplet_amplitudes}, we use these correlators to calculate the triplet amplitudes of many FQH states. In Sec.~\ref{sec: density_and_GMP_gap}, we use our formalism to evaluate the dispersion of the GMP mode for three-body interactions and its real-space density profile. Our main results are presented in Sec.~\ref{sec: Results}, and the paper is concluded in Sec.~\ref{sec: Discussion} with a summary of our findings and discussion of directions for future work. 

Appendices~\ref{App: relation_proj_unproj_D3}--\ref{App: osc_strength_derivation} contain several technical derivations. These include the relation between the LLL-projected and unprojected $3$-density correlators (Appendix~\ref{App: relation_proj_unproj_D3}), a sum rule satisfied by the projected $3$-density correlator of any fermionic state (Appendix~\ref{App: sum_rule_D3bar}), the expectation value of the three-body Hamiltonian (Appendix~\ref{App: energy_3body_derivation}), the expansion coefficients of the interaction potential (Appendix~\ref{App: expansion_coeffs_V_L1_L2_L3}), the equivalence of the Jain--Kamilla and direct projection schemes for composite-fermion wavefunctions (Appendix~\ref{App: equivalence_JK_direct_CFE}), and the projected oscillator strength, which determines the numerator of the GMP gap (Appendix~\ref{App: osc_strength_derivation}). Appendix~\ref{App: supplementary_figures} presents additional data and results not discussed in the main text.

\section{Background}
\label{sec: Background}

The present work extends the analysis of Ref.~\cite{Dora24} to three-body interactions. Since much of the relevant background is presented in detail there, we refer the reader to that work and only briefly review here the model, the density operators, projection of these operators onto the LLL, the static structure factor, the pseudopotentials, and the FQH trial states we focus on in our work.

\subsection{Model}
\label{subsec: Background_Model}

In a strong magnetic field, the single-particle energies of particles collapse into highly degenerate LLs separated by the cyclotron energy gap. Within each LL, the kinetic energy is quenched, so the low-energy physics is governed entirely by interactions, which open energy gaps at certain fractional fillings $\nu$ and give rise to incompressible FQH states. When the cyclotron energy gap is large compared with the interaction energy, mixing between LLs can be neglected, and the problem reduces to that of interacting particles projected onto the LLL~\cite{Girvin84b}.

Consider $N$ spin-polarized particles moving on the surface of a Haldane sphere which has a magnetic monopole of strength $Q{\in}\{0,1/2,1,3/2,\dotsi \}$ placed at its center~\cite{Haldane83}. The monopole produces a radially outward magnetic field $B$ with a total flux $2Qhc/e$ that passes through the surface of the sphere. It follows that the radius of the sphere is given by $R{=}\sqrt{Q}\ell$, where $\ell{=}\sqrt{\hbar c/(eB)}$ is the magnetic length. For each particle, the energy spectrum is discrete and splits into LLs, each characterized by an orbital angular momentum $l{=}Q, Q{+}1, Q{+}2,\dotsi$. Correspondingly, the eigenstates are given by monopole spherical harmonics $Y^{Q}_{l,m}$\cite{Wu77}, where we denote the azimuthal quantum number by $m$, which ranges from ${-}l$ to $l$ in steps of one. The LL represented by index $n_{\rm LL}{=}0,1,2,\dotsi$ is thus described by $l{=}Q{+}n_{\rm LL}$.

The incompressible quantum Hall states on this geometry follow the flux-particle relation $2Q{=}\nu^{-1}N{-}\mathcal{S}$, where $\mathcal{S}$ is the Wen-Zee ``shift"~\cite{Wen92}, which is a topological quantum number that characterizes the quantum Hall state. These states are uniform, or rotationally invariant, and therefore have total orbital angular momentum
$L{=}0$. Consequently, they are also eigenstates of $\hat L_z$ with eigenvalue zero.

\subsection{Density operator}
\label{subsec: Background_density_operator}

On the sphere, the density operator can be expanded in terms of spherical harmonics as
\begin{align}
\label{eq: rho_to_rho_LM}
    \rho(\bm \Omega) = \sum_{L=0}^{\infty}\sum_{M=-L}^L \left[Y_{L,M}\left(\bm\Omega\right)\right]^* \rho_{L,M} = \sum_{i=1}^N \delta\left(\bm{\Omega-\Omega_i}\right),
\end{align}
where $\rho_{L, M}$ is the density operator in the angular momentum space with total orbital angular momentum quantum number $L$ and its $z$-component quantum number $M$. The $Y_{L, M}$ appearing in Eq.~\eqref{eq: rho_to_rho_LM} is the spherical harmonic that matches the monopole harmonics at $Q{=}{0}$. Here, $\boldsymbol{\Omega}{=}(\theta,\phi)$ is the spherical coordinate with $\theta$ and $\phi$ being the polar and azimuthal angles, respectively. Employing the orthonormality of the spherical harmonics, one can make an inverse transformation in Eq.~\eqref{eq: rho_to_rho_LM} to obtain the following expression for the angular momentum space density operator~\cite{He94, Dora24}
\begin{align}
\label{eq: rhoLM_to_rho}
    \rho_{L,M} = \int d\bm\Omega~Y_{L,M}\left(\bm \Omega\right)\rho\left(\bm \Omega\right) = \sum_{i=1}^N Y_{L,M}\left(\bm \Omega_i\right).
\end{align}
As we are interested in FQH states residing entirely in the LLL, as is appropriate for the high magnetic field of our interest, we can project the density operator in Eq.~\eqref{eq: rho_to_rho_LM} onto the LLL by simply restricting the sum over $L$ up to $2Q$, to obtain~\cite{He94, Dora24}
\begin{align}
\label{eq: rhobar_to_rhobarLM}
    \bar{\rho}\left(\boldsymbol{\Omega}\right)&=\sum_{L{=}0}^{2Q}~\sum_{M{=}-L}^{L} \left[Y_{L, M} \left(\boldsymbol{\Omega} \right)\right]^{*} \bar{\rho}_{L, M}.
\end{align}
This is because the total angular momentum of the constituent particle-hole pair, each with $l{=}Q$, created by the density operator takes integer values from $0$ to $2Q$ in the LLL. Thus, $\bar{\rho}_{L{>}2Q, M}$ is a null operator and can be dropped from the summation. Similarly, by inverting Eq.~\eqref{eq: rhobar_to_rhobarLM}, we can write the LLL projected angular momentum space density operator as
\begin{align}
\label{eq: rhobarLM_to_rhobar}
    \bar\rho_{L,M} = \int d\bm\Omega~Y_{L,M}\left(\bm \Omega\right) \bar\rho\left(\bm \Omega\right).
\end{align}
Note that the spherical projected density operators of Eq.~\eqref{eq: rhobarLM_to_rhobar} obey a commutation algebra~\cite{Dora24} that is different from that of their planar counterparts~\cite{Girvin86}.

\subsection{Static structure factor}
\label{subsec: Background_structure_factor}

The static structure factor is the momentum-space density-density correlation function in any given state. In the spherical geometry, for a normalized FQH ground state $|\Psi_\nu\rangle$ at filling $\nu$, it is written as~\cite{Kamilla97}
\begin{align}
\label{eq: definition_S}
    S(L) = \frac{4\pi}{N}\langle\Psi_\nu| \left[\rho_{L,M}\right]^\dagger \rho_{L,M} |\Psi_\nu \rangle.
\end{align}
Owing to the rotational invariance of the state, the structure factor is independent of the choice of $M$. The LLL-projected structure factor is defined analogously by replacing the unprojected density operators in Eq.~\eqref{eq: definition_S} with their LLL-projected counterparts. $S(L)$ and $\bar{S}(L)$ are related as~\cite{Dora24}
\begin{align}
\label{eq: relation_S_Sbar}
\bar{S}(L) &= S(L) - \mathbb{O}(L),\notag\\
\text{where}~~
\mathbb{O}(L)&=1 - (2Q+1)~\left(\begin{array}{ccc}
Q & Q & L \\
-Q & Q & 0
\end{array}\right)^2,
\end{align}
where the quantity on the right-hand side containing six entries in round brackets is the Wigner-$3j$ symbol. For later convenience, we define the static structure factor as the $2$-density correlator and introduce the notation $S(L){\equiv}D^{(2)}(L)$ and $\bar{S}(L){\equiv}\bar{D}^{(2)}(L)$. These correlators are normalized such that $S(0){=}N{=}\bar{S}(0)$. 

\subsection{Multi-body pseudopotentials}
\label{subsec: Haldane_PP}
A generic rotationally invariant $n$-body interaction projected to a single LL can be parameterized by $n$-body pseudopotentials~\cite{Haldane83, Simon07}, $V^{(n)}_\mathfrak{m}$, as
\begin{align}
\label{eq: n_body_Haldane_PP}
    \bar{H}^{(n)} = \sum_{i_1<i_2<\dotsc<i_n}\sum_\mathfrak{m^\prime} V^{(n)}_\mathfrak{m^\prime} \hat{\mathcal{P}}^{(n)}_{i_1,\dotsc,i_n}(\mathfrak{m^\prime}).
\end{align}
On the sphere, the operator $\hat{\mathcal{P}}^{(n)}_{i_1,\dotsc,i_n}(\mathfrak{m^\prime})$ projects the $n$-particle wavefunction onto a state with relative angular momentum $\mathfrak{m^\prime}{=}nQ{-}J$, where $J$ denotes the total angular momentum of the cluster of $n$ particles. These coefficients have an intuitive interpretation as the energy costs assigned to $n$-particle clusters with relative angular momentum $\mathfrak{m^\prime}$.

In particular, for the choice $V^{(n)}_{\mathfrak{m}^\prime}{=}\delta_{\mathfrak{m},\mathfrak{m}'}$, the expectation value of $\bar{H}^{(n)}$ counts the average number of $n$-particle clusters with relative angular momentum $\mathfrak{m}$. Equivalently, it measures the total weight of the $n$-particle clusters in the relative angular momentum $\mathfrak{m}$ channel. Any general $n$-body interaction is a linear combination of these projector Hamiltonians, weighted by $V^{(n)}_{\mathfrak{m^\prime}}$. Shortest-range interactions correspond to pseudopotentials that are nonzero only for the smallest allowed values of $\mathfrak{m^\prime}$, and so penalize configurations in which $n$ particles come closest together. Note that for $n{\ge}3$, more than one $n$-particle state can share the same relative angular momentum~\cite{Simon07}. Such degeneracies are not considered in the present work. 

For $n{=}2$ and $n{=}3$, these quantities are commonly referred to as pair and triplet amplitudes, respectively.
These amplitudes provide useful diagnostics of the energetic competition between different FQH phases. For instance, the leading pair amplitudes provide information about the stability of a state when the short-range part of the Coulomb interaction is modified by residual interactions, such as lattice-scale anisotropies in graphene~\cite{Kharitonov12, An24, An24a}. More generally, these amplitudes provide a leading-order measure of the stability of a state against variations in the interaction pseudopotentials~\cite{Rezayi00, Kim19, Pu24}. Likewise, triplet amplitudes enter the energy corrections
associated with effective three-body interactions generated by LLM~\cite{Bishara09, Peterson13, Sodemann13, Simon13}. In particular, triplet amplitudes can help determine which of the states that are degenerate for two-body interactions is favored after LLM. For instance, the tie between the MR and aPf is broken by LLM at $\nu{=}5/2$~\cite{Wojs10, Storni10, Rezayi11, Peterson14, Zaletel15, Pakrouski15, Tyler15, Rezayi17}.

\subsection{Trial FQH states}
\label{subsec: Background_fqh_states}
In this section, we present the explicit real-space forms of the model wavefunctions employed in this work at various fillings. For ease of notation, we present the wavefunctions in planar geometry, but these can be readily mapped onto the sphere via the stereographic projection. The stereographic projection maps the planar complex coordinate $z{=}x{+}iy$ to the sphere as $z{=}u/v$, where $u{=}\cos{(\theta/2)}\exp{[i\phi/2]}$ and $v{=}\sin{(\theta/2)}\exp{[-i\phi/2]}$ are the spinor coordinates on the sphere. In all cases below, the spherical counterparts of the planar wavefunctions can be obtained by replacing the planar separation $(z_i{-}z_j)$ between two particles $i$ and $j$ by $(u_iv_j{-}u_jv_i)$ on the sphere. These spinors place the $m{=}{+}Q$ orbital at the north pole, whereas the Wu--Yang harmonics $Y^{Q}_{Q,m}$ used in this work place it at the south pole~\cite{Wu77}. The two are related by $\theta{\to}\pi{-}\theta$, which leaves all correlators of the uniform states considered here unchanged.

The Laughlin state~\cite{Laughlin83} describes the FQH effect at filling $\nu{=}1/\tilde{m}$, where $\tilde{m}$ is even and at least $2$ for bosons, and odd and positive for fermions. The Laughlin wavefunction~\cite{Laughlin83} is
\begin{align}
\label{eq: Laughlin_wf_real_space}
    &\Psi_{1/\tilde{m}}^{\rm Laughlin} = \prod_{1\leq i<j\leq N}\left(z_i-z_j\right)^{\tilde{m}} \exp\left[-\sum_{k=1}^{N}\frac{|z_k|^2}{4\ell^2}\right].
\end{align}
On the sphere, the $\nu{=}1/\tilde{m}$ Laughlin state occurs at the Wen-Zee shift $\mathcal{S}{=}\tilde{m}$~\cite{Wen92}. Moreover, the $\nu{=}1/\tilde{m}$ Laughlin state is the unique highest-density zero-energy ground state of any two-body Hamiltonian with $V^{(2)}_\mathfrak{m^\prime}{>}0$ for $\mathfrak{m^\prime}{<}\tilde{m}$ and $V^{(2)}_{\mathfrak{m^\prime}}{=}0$ otherwise~\cite{Haldane83, Trugman85}. From here on in, for ease of notation, we will drop the ubiquitous Gaussian factor, $\exp\left[{-}\sum_{k{=}1}^{N} |z_{k}|^2/(4\ell^2)\right]$, and show only the polynomial part of the wavefunctions.

The MR state~\cite{Moore91} occurs at filling $\nu{=}1/\tilde{m}$, with odd $\tilde{m}{>}0$ describing bosons and even $\tilde{m}{\geq}2$ describing fermions. The MR wavefunction is written as~\cite{Moore91}
\begin{align}
\label{eq: MR_wf_real_space}
    &\Psi_{1/\tilde{m}}^{\rm MR} = \mathrm{Pf}\left( \frac{1}{z_i-z_j}\right)\prod_{1\leq i<j\leq N} \left(z_i-z_j\right)^{\tilde{m}},
\end{align}
where $\rm Pf$ is an abbreviation for the Pfaffian. The Pf is related to the determinant of a skew-symmetric matrix $A$ as $\text{Pf}(A)^2{=}\text{Det}(A)$. In Eq.~\eqref{eq: MR_wf_real_space}, the matrix $A_{i,j}{=}(z_{i}-z_{j})^{-1}$ for $i{\neq}j$ and $0$ otherwise. On the sphere, the MR state occurs at Wen-Zee shift $\mathcal{S}{=}\tilde{m}{+}1$, with the extra one compared to the Laughlin state arising from the Pf factor. The $\tilde{m}{=}1,2$ MR states are the unique highest-density zero-energy eigenstates of the shortest-range repulsive three-body interactions~\cite{Greiter91, Greiter92a, Simon07a}. In terms of three-body pseudopotentials, for $\tilde{m}{=}1,2$, the $\nu{=}1/\tilde{m}$ MR state
is the unique highest-density zero-energy ground state of a three-body Hamiltonian with $V^{(3)}_{\mathfrak{m^\prime}}{>}0$ with $\mathfrak{m^\prime}{<}3\tilde{m}{-}1$ and $V^{(3)}_{\mathfrak{m^\prime}}{=}0$ with $\mathfrak{m^\prime}{\geq}3\tilde{m}{-}1$. In our study, we consider only these $\nu_{b}{=}1$ bosonic and $\nu{=}1/2$ fermionic MR states. The MR state can be viewed as a $p$-wave paired state of composite bosons/fermions, which are electron-vortex composites~\cite{Read00}, and thus can only be constructed for an even $N$. 

Extending the pairing to clustering leads us to the $k$-cluster RR$k$ state~\cite{Read99}, which occurs at filling $\nu{=}k/(kp+2)$, with even $p{\geq}0$ describing bosons and odd $p{\geq}1$ describing fermions. The wavefunction of the RR$k$ state is~\cite{Read99, Cappelli01}:
\begin{align}
\label{eq: RRk_wf_real_space}
    \Psi^{{\rm RR}k}_{k/(kp+2)} {=}& \mathbb{S}\Bigg[ \prod_{1{\leq}i_1<j_1{\leq}N/k}(z_{i_1}{-}z_{j_1})^2 \dots \nonumber  \\
    &\prod_{N-N/k{<}i_k<j_k{\leq}N}(z_{i_k}{-}z_{j_k})^2 \Bigg] \nonumber  \\
    &\times \prod_{1{\leq}i<j{\leq}N} (z_{i}{-}z_{j})^p,
\end{align}
where $\mathbb{S}$ denotes symmetrization of particle indices inside the square brackets over all permutations of $N$ particles into $k$ clusters. On the sphere, the RR$k$ state occurs at $\mathcal{S}{=}p{+}2$. Note that the total number of particles $N$ must be divisible by the cluster size $k$. The RR$1$ state is equivalent to the Laughlin wavefunction at $\nu{=}1/(p{+}2)$~\cite{Laughlin83}. Similarly, for $k{=}2$, the RR$2$ state coincides with the MR state~\cite{Moore91}. The symmetrized product of $1/2$ Laughlin factors in the two clusters, i.e., $\mathbb{S}\Bigg[ \prod_{1{\leq}i_1<j_1{\leq}N/2}(z_{i_1}{-}z_{j_1})^2\prod_{N/2{<}i_k<j_k{\leq}N}(z_{i_k}{-}z_{j_k})^2 \Bigg]$, is equal to $\mathrm{Pf}\!\left[1/(z_i-z_j)\right]\prod_{1\leq i<j\leq N}(z_i-z_j)$, an identity that follows from Cauchy's determinant formula~\cite{Cappelli01}. For $k{=}3$ onward, owing to the explicit requirement of symmetrization, constructing the RR$k$ wavefunctions and evaluating correlators in them numerically for large systems is computationally challenging, though some recent progress in this direction has been made~\cite{Bose26}. For $p{=}0,1$, the RR$k$ state at $\nu{=}k/(kp{+}2)$ is the unique highest-density zero-energy eigenstate of the shortest-range $(k{+}1)$-body interaction. Its zero-energy property follows from the fact that, among any $(k{+}1)$ particles, at least two belong to the same cluster. Consequently, the wavefunction of Eq.~\eqref{eq: RRk_wf_real_space} vanishes when any $(k{+}1)$ particles are brought together. In terms of $(k{+}1)$-body pseudopotentials, these model interactions can be written as $V^{(k{+}1)}_{\mathfrak{m^\prime}}{>}0$ with $\mathfrak{m^\prime}{<}[2{+}pk(k{+}1)/2]$ and $V^{(k{+}1)}_{\mathfrak{m^\prime}}{=}0$ with $\mathfrak{m^\prime}{\geq}[2{+}pk(k{+}1)/2]$ for $p{=}0,1$. We note that microscopically different wavefunctions that lie in the RR$k$ universality class have been constructed~\cite{Balram18, Balram19}, which are amenable to large-scale evaluation, but they do not share the desirable properties of the RR$k$ states, such as being exact zero-energy eigenstates of short-range $(k{+}1)$-body interactions or readily lending themselves to a parafermionic conformal field theory description. In our study, we consider the bosonic RR$3$ state at $\nu{=}3/2$ and the fermionic RR$3$ state at $\nu{=}3/5$. 

As noted in the Introduction, the fermionic MR or its hole-partner, the aPf, and anti-RR$3$ states could underlie the FQH effect observed at $5/2$ and $12/5$, respectively. Thus, for the fermionic MR and RR$3$ states, we also consider their hole-conjugate partners. The bosonic MR and RR$3$ states have been proposed as ground states of rapidly rotating Bose-Einstein condensates interacting via short-range repulsive potentials~\cite{Cooper01, Regnault03, Regnault04, Sharma23}. The Laughlin, MR, and RR$k$ states described above are believed to represent gapped incompressible FQH phases. Next, we describe two potential gapless/critical phases, which arise as zero-energy eigenstates of model three-body interactions. 

The Gaffnian wavefunction occurs at filling $\nu{=}2/(2p{+}3)$, where even $p{\geq}0$ applies to bosons and odd $p{\geq}1$ applies to fermions. The Gaffnian can only be constructed for even $N$ and can be written in many forms, one of which is~\cite{Simon07b, Kang17}
\begin{align}
    \label{eq: Gf_wf_real_space}
    \nonumber \Psi^{\rm Gf}_{2/(2p+3)} =& \prod_{1\leq i<j\leq N} (z_i{-}z_j)^{1+p} ~\mathbb{A}\bigg[ \prod_{a<b\le N/2}(z_a-z_b)\\ 
    & \times\prod_{N/2<c<d\leq N}(z_c-z_d)~\text{perm}[A] \bigg], \\ 
    A_{ij}=&(z_i-z_{j+N/2})^{-1}, \qquad i,j=1,\ldots,N/2 \nonumber.
\end{align}
Here, $\mathbb{A}$ refers to anti-symmetrization and perm$[A]$ refers to taking the permanent of a square matrix $A$ whose elements are given by $A_{i,j}$. On the sphere, the Gaffnian state occurs at $\mathcal{S}{=}p{+}3$~\cite{Simon07b}. In our study, we consider the bosonic Gaffnian state at $\nu_{b}{=}2/3$ ($p{=}0$) and the fermionic Gaffnian state at $\nu{=}2/5$ ($p{=}1$). The $2/3$ bosonic Gaffnian state is the highest-density exact zero-energy ground state of the three-body Hamiltonians with pseudopotentials $V^{(3)}_{0}{>}0$, $V^{(3)}_{2}{>}0$, and all other $V^{(3)}_{\mathfrak{m^\prime}}$ set to zero. Similarly, the $2/5$ fermionic Gaffnian state is the highest-density exact zero-energy ground state of the three-body Hamiltonian with pseudopotentials $V^{(3)}_{3}{>}0$, $V^{(3)}_{5}{>}0$, and all other $V^{(3)}_{\mathfrak{m}}$ set to zero. As with the $k{\geq}3$ RR$k$ states, the evaluation of the permanent factor and the anti-symmetrization involved in constructing the Gaffnian wavefunction [see Eq.~\eqref{eq: Gf_wf_real_space}] make its numerical evaluation for large systems computationally challenging.

The Haffnian wavefunction~\cite{Wen94, Green02} occurs at $\nu{=}1/(p{+}2)$, with even $p{\geq}0$ for bosons and odd $p{\geq}1$ for fermions. On the sphere, it has shift $\mathcal{S}{=}p{+}4$. Interestingly, the Haffnian wavefunction is relatively easy to evaluate in real space due to its simple form:
\begin{equation}
\label{eq: Hf_wf_real_space}
    \Psi^{\rm Hf}_{1/(p+2)} = \text{Det}\left(\frac{1}{z_i{-}z_j}\right)\prod_{1\leq i<j\leq N}(z_i{-}z_j)^{2+p}.
\end{equation}
As with the MR state, the determinant is of $N{\times} N$ antisymmetric matrix $A$ with $A_{ij}{=}(z_i{-}z_j)^{-1}$ for $i{\ne}j$ and $A_{ii}{=}0$. In our study, we consider the $\nu_{b}{=}1/2$ bosonic Haffnian state, which is the unique highest-density zero-energy ground state of the positive semi-definite three-body short-range interaction, with the pseudopotentials $V^{(3)}_{0,2,3}{>}0$, and all other $V^{(3)}_{\mathfrak{m^\prime}}$ set to zero. We also consider the $p{=}1$ case corresponding to the fermionic Haffnian state at $\nu{=}1/3$, which is the unique zero-energy highest-density ground state for three-body pseudopotentials with $V^{(3)}_{3,5,6}{>}0$, and all other $V^{(3)}_{\mathfrak{m}'}$ set to zero. The Haffnian state describes a $d$-wave paired state of composite bosons~\cite{Green02}, and thus can only be constructed for an even $N$. 

We note that the Gaffnian and Haffnian states are built from conformal blocks of a non-unitary rational~\cite{Simon07b, Bernevig08, Read09a} CFT and an irrational~\cite{Green02, Hermanns11} CFT, respectively. Thus, these states are believed to be gapless~\cite{Read00, Read09a, Freedman12}, but the microscopic neutral excitation that goes soft in them has not been definitively identified. Here we consider the GMP mode as a candidate and test whether it becomes gapless in the Gaffnian and Haffnian states.

To compute the exact correlators, we construct the exact Fock-space representations of the wavefunctions discussed above for small systems, using Jack polynomials~\cite{Bernevig08}, except for the Haffnian, for which we use local-exclusion conditions~\cite{Yang19}. For larger systems, we evaluate the unprojected correlators using MC sampling of the real-space wavefunctions, for those states whose wavefunctions are amenable to such calculations. Next, we discuss the three-density correlators.

%%%%%%%%%%%%%%%%%%%%%%%%%%%%%%%%%%%%%%%%%%%%%%%%%%%%%%%%%%%%%%%%%
\section{Three-density correlator in angular momentum space}
\label{sec: threeB_correlations}

Let $\mathcal{C}(\bm\Omega_1,\bm\Omega_2,\bm\Omega_3){=}\langle\rho(\bm\Omega_1)\rho(\bm\Omega_2)\rho(\bm\Omega_3)\rangle$ be the three-point density correlation function on the surface of a sphere, with $\bm\Omega_i$ the spherical coordinates of the $i^{\rm th}$ particle. We replace the real-space density operators in $\mathcal{C}$ with their angular-momentum space counterparts [see Eq.~\eqref{eq: rho_to_rho_LM}], which gives the spherical-harmonic transform of the real-space correlation function $\mathcal{C}$ into the angular momentum space. Owing to the Wigner--Eckart theorem~\cite{Biedenharn84}, the resulting angular momentum space three-point correlation function, i.e., the expectation value of the product of three angular momentum space density operators in a rotationally invariant state, can be written as
\begin{align}
\label{eq: D3_Wigner_Eckart_reduction}
\nonumber
    & \langle\rho_{L_1,M_1}\rho_{L_2,M_2}\rho_{L_3,M_3}\rangle = \langle \rho_{L_1}\rho_{L_2}\rho_{L_3}\rangle\left(\begin{array}{ccc} L_1 & L_2 & L_3 \\ M_1 & M_2 & M_3\end{array} \right) \\
     & =\langle\rho_{L_1,0} \rho_{L_2,0}\rho_{L_3,0} \rangle \left(\begin{array}{ccc} L_1 & L_2 & L_3 \\ 0 & 0 & 0\end{array} \right)^{-1}\left(\begin{array}{ccc} L_1 & L_2 & L_3 \\ M_1 & M_2 & M_3\end{array} \right),
\end{align}
where $\langle \rho_{L_1}\rho_{L_2}\rho_{L_3}\rangle$ is the reduced correlator, which is independent of the azimuthal quantum numbers $M_i$. An equivalent expression of the reduced correlator is given in the second line of Eq.~\eqref{eq: D3_Wigner_Eckart_reduction}, where we have set $M_1{=}M_2{=}M_3{=}0$. This choice is valid only if $L_1{+}L_2{+}L_3$ is even, since otherwise the Wigner-$3j$ symbol $\{(L_1,0),(L_2,0),(L_3,0)\}$ vanishes and its inverse is not defined. In addition, the $L_i$'s must satisfy the triangle inequality: $|L_1{-}L_2|\le L_3\le L_1{+}L_2$.

When $L_1{+}L_2{+}L_3$ is odd, Eq.~\eqref{eq: D3_Wigner_Eckart_reduction} is simply zero. To see this, we substitute the first quantized expression of $\rho_{L, M}$ as given in Eq.~\eqref{eq: rhoLM_to_rho} into $\langle\rho_{L_1, M_1}\rho_{L_ 2, M_2}\rho_{L _3, M_3}\rangle$. As $Y_{L,M}(\bm\Omega)$ are odd functions for odd $L$, i.e., under the transformation  $\bm\Omega{\rightarrow} -\bm\Omega$, they transform as $Y_{L,M}(\bm\Omega)\rightarrow Y_{L,M}(-\bm\Omega)=(-1)^LY_{L,M}(\bm\Omega)$, one obtains
\begin{align}
&\langle\rho_{L_1,M_1}\rho_{L_2,M_2}\rho_{L_3,M_3}\rangle \\ \nonumber & \qquad =(-1)^{L_1+L_2+L_3}\langle\rho_{L_1,M_1}\rho_{L_2,M_2}\rho_{L_3,M_3}\rangle.
\end{align}
In obtaining the above equation, we have also used the fact that the ground state probability density $|\Psi_\nu|^2$ is invariant under $\bm\Omega{\rightarrow}{-}\bm\Omega$, as the ground state is rotationally invariant and has real Fock-space coefficients. Thus, $\langle\rho_{L_1,M_1}\rho_{L_2,M_2}\rho_{L_3,M_3}\rangle$ vanishes for odd values of $L_1{+}L_2{+}L_3$.

Analogous to the $2$-density correlators, which are independent of azimuthal quantum numbers, we define the $M$-independent three-point correlation function, referred to as the $3$-density correlator, as follows 
\begin{align}
\label{eq: unprojD3_def}
    \nonumber &D^{(3)}(L_1,L_2,L_3) \\
    &= \frac{(\sqrt{4\pi})^3}{N^2} \sum_{M_i=-L_i}^{L_i} \left( \begin{array}{ccc} L_1 & L_2 & L_3 \\ M_1 & M_2 & M_3 \end{array}\right) \langle \rho_{L_1,M_1}\rho_{L_2,M_2}\rho_{L_3,M_3}\rangle \nonumber \\
    &= \frac{(\sqrt{4\pi})^3}{N^2} \left(\begin{array}{ccc} L_1 & L_2 & L_3 \\ 0 & 0 & 0\end{array} \right)^{-1}\langle\rho_{L_1,0}\rho_{L_2,0}\rho_{L_3,0}\rangle
\end{align}
when $L_{1}{+}L_{2}{+}L_{3}$ is even and zero otherwise. The second step of Eq.~\eqref{eq: unprojD3_def} is obtained by using Eq.~\eqref{eq: D3_Wigner_Eckart_reduction} and the fact that the sum of the squares of the remaining $M$-dependent Wigner-$3j$ symbols is unity. We reiterate that the $L_i$ must satisfy the triangle inequality; otherwise the Wigner-$3j$ symbol involving them is zero and in that case $D^{(3)}(L_1, L_2, L_3)$ is defined to be zero. The LLL-projected $3$-density correlator is defined analogously by replacing $\rho_{L, M}$ with $\bar{\rho}_{L, M}$, i.e.,
\begin{equation}
\label{eq: projD3_def}
 \bar{D}^{(3)}(L_1,L_2,L_3)=\frac{(\sqrt{4\pi})^3}{N^2} \frac{\langle\bar{\rho}_{L_1,0}\bar{\rho}_{L_2,0}\bar{\rho}_{L_3,0} \rangle}{\left(\begin{array}{ccc} L_1 & L_2 & L_3 \\ 0 & 0 & 0\end{array} \right)} 
\end{equation}
when $L_1{+}L_2{+}L_3$ is even. However, when the sum is odd, unlike the unprojected correlator $D^{(3)}$, the projected correlator $\bar D^{(3)}$ can be non-zero since the inversion symmetry argument presented above no longer holds. In that case, a different suitable choice other than setting all $M_i{=}0$ needs to be considered such that $|M_i|{\le} L_i$ and $M_1{+}M_2{+}M_3{=}0$. Interestingly, we will see below in Eq.~\eqref{eq: D3_proj_unproj_relation} that $\bar{D}^{(3)}$ can instead also be obtained from just the structure factors when $L_1{+}L_2{+}L_3$ is odd.

Since the LLL-projected density operators do not commute in general, $\bar{D}^{(3)}(L_1, L_2, L_3)$ need not be symmetric under permutations of $L_i$. The closed-form algebra that the density operators satisfy\cite{Dora24}, in fact, leads us to the following relation:
\begin{align}
\label{eq: D3bar_perm_relation}
\nonumber
    & \langle [\bar{\rho}_{L_1,M_1},\bar{\rho}_{L_2,M_2}]\bar{\rho}_{L_3,M_3}\rangle  = \frac{(-1)^{M_3}N}{4\pi}\alpha^{(L_1,L_2,M_1,M_2)}_{L_3}\bar{S}(L_3) \\ \nonumber &= \left( \bar{D}^{(3)}(L_1,L_2,L_3)-(-1)^{L_1+L_2+L_3}\bar{D}^{(3)}(L_2,L_1,L_3)\right)\\ & \quad\times \frac{N^2}{\left(\sqrt{ 4\pi}\right)^3}\left(\begin{array}{ccc}
    L_1 & L_2 & L_3 \\
    M_1 & M_2 & M_3
    \end{array}\right),
\end{align}
where the expansion coefficients are
\begin{align}
\label{eq: expansion_coeffs_alpha}
\nonumber
    & \alpha^{(L_1,L_2,M_1,M_2)}_{L_3} = (-1)^{M_3}(2L_3+1)\left[ (-1)^{L_1+L_2+L_3}-1\right]\\ & \quad \times\frac{\mathcal{F}(L_1)\mathcal{F}(L_2)}{\mathcal{F}(L_3)}\left(\begin{array}{ccc}
    L_1 & L_2 & L_3 \\
    M_1 & M_2 & M_3
    \end{array}\right)\left\{\begin{array}{lll}
    L_1 & L_2 & L_3 \\
    Q & Q & Q
    \end{array}\right\}.
\end{align}
The quantity on the right-hand side of Eq.~\eqref{eq: expansion_coeffs_alpha} containing six entries in curly brackets is the Wigner-$6j$ symbol, while $\mathcal{F}(K)$ is the LLL form factor given by
\begin{equation}
\label{eq: form_factor}
    \mathcal{F}(K)=(2Q+1)\sqrt{\frac{2K+1}{4\pi}} \left(\begin{array}{ccc}
    Q & Q & K \\
    -Q & Q & 0
    \end{array}\right).
\end{equation}
It is clear from Eq.~\eqref{eq: expansion_coeffs_alpha} that the expansion coefficients are zero whenever $L_1{+}L_2{+}L_3$ is even. Therefore, in that case, the projected correlator $\bar{D}^{(3)}$ is symmetric under permutations of $L_i$.

For small systems, $\bar{D}^{(3)}(L_1, L_2, L_3)$ can be evaluated directly in Fock space to machine precision. We refer to the $\bar{D}^{(3)}(L_1, L_2, L_3)$ obtained this way as $\bar{D}_{\rm exact}^{(3)}(L_1, L_2, L_3){\equiv}\bar{D}_{\rm exact}^{(3)}$. For larger systems, we obtain the projected correlator from MC evaluations of the unprojected correlator using the following exact relation:
\begin{align}
\label{eq: D3_proj_unproj_relation}
    \nonumber &\bar{D}^{(3)}(L_1,L_2,L_3) - D^{(3)}(L_1,L_2,L_3) \\ \nonumber
    & = \frac{\sqrt{4\pi}}{N}\left(\prod_{i=1}^3\mathcal{F}(L_i)\right)\left\{ \begin{array}{ccc} L_1 & L_2 & L_3 \\ Q & Q & Q\end{array} \right\}\Bigg[(-1)^{L_1+L_2+L_3} \\ \nonumber &  \times \left(\frac{4\pi}{2Q+1}\right) + \sum_{j=1}^3 (-1)^{j(L_1{+}L_2{+}L_3)}\frac{\left(2L_j{+}1\right)\left(S\left(L_j\right){-}1\right)}{\mathcal{F}(L_j)^2} \Bigg] \\
    & + \frac{1}{N}\left(\begin{array}{ccc} L_1 & L_2 & L_3 \\ 0 & 0 & 0\end{array}\right) \left(\prod_{i=1}^3\sqrt{2L_i{+}1}\right)\left(2-\sum_{i=1}^3 S(L_i) \right).
\end{align}
The derivation of the above relation is provided in Appendix~\ref{App: relation_proj_unproj_D3}. We refer to the $\bar{D}^{(3)}(L_1, L_2, L_3)$ obtained this way as $\bar{D}_{\rm MC}^{(3)}(L_1, L_2, L_3){\equiv}\bar{D}_{\rm MC}^{(3)}$.

As a nontrivial consistency check, Eq.~\eqref{eq: D3_proj_unproj_relation} reproduces Eq.~\eqref{eq: D3bar_perm_relation}, which we obtained independently from the algebra of projected density operators. For odd $L_1{+}L_2{+}L_3$, $D^{(3)}$ and the term proportional to Wigner-$3j$ symbol $\{(L_1,0),(L_2,0),(L_3,0)\}$ vanish. Adding Eq.~\eqref{eq: D3_proj_unproj_relation} for $(L_1,L_2,L_3)$ and
$(L_2,L_1,L_3)$, the $S(L_1)$ and $S(L_2)$ terms cancel, and using Eq.~\eqref{eq: relation_S_Sbar} to express $S(L_3)$ in terms of $\bar{S}(L_3)$ yields Eq.~\eqref{eq: D3bar_perm_relation}. For even $L_1{+}L_2{+}L_3$, every term on the right-hand side of Eq.~\eqref{eq: D3_proj_unproj_relation}, as well as $D^{(3)}$, is symmetric under permutations of the $L_i$. Hence $\bar{D}^{(3)}$ is symmetric, consistent with the vanishing of the commutator in this case.

Below, we mention some properties of the unprojected and LLL-projected $3$-density correlators which will be useful throughout the paper:
\begin{align}
\label{eq: D3_properties}
    &\text{(a) } D^{(3)}(0,0,0) = \bar D^{(3)}(0,0,0) = N, \nonumber \\
    &\text{(b) } D^{(3)}(L,L,0) = (-1)^L\sqrt{2L+1}~S(L), \nonumber\\
    &\text{(c) } \bar D^{(3)}(L,L,0) = (-1)^L\sqrt{2L+1}~\bar S(L), \nonumber\\ &\text{(d) } \bar{D}^{(3)}(1,L_1,L_2) = 0 = \bar{D}^{(3)}(L_3,L_4,1).
\end{align}
Properties (a), (b) and (c) can be derived using $\rho_{0,0}{=}\sum_{i=1}^N Y_{0,0}(\bm\Omega_i){=} N/\sqrt{4\pi}$ and from the definition of the structure factor [see Eq.~\eqref{eq: definition_S}]. The property $(d)$ follows from the fact that $\bar{\rho}_{1,0}$ annihilates an FQH ground state. This is because the operator $\bar{\rho}_{1,0}$ is proportional to the $z$-component of the total angular momentum operator, i.e., $\sum_i \hat{L_i^z}$, written in the second quantized form using the LLL basis~\cite{He94, Dora24}. A uniform (rotationally invariant) FQH ground state $|\Psi_\nu\rangle$ with $L{=}0$ thus vanishes when the operator $\bar{\rho}_{1,0}$ acts on it.

As a corollary, we mention that whenever $D^{(3)}{=}0$, the LLL-projected correlator $\bar{D}^{(3)}$ can be computed from the structure factor using the relation given in Eq.~\eqref{eq: D3_proj_unproj_relation}. Conversely, when $\bar{D}^{(3)}{=}0$, the same relations allow $D^{(3)}$ to be obtained from the structure factor. This way the projected $3$-density correlator can be obtained whenever $L_1{+}L_2{+}L_3$ is odd. Next, we discuss methods used in our work to minimize the effects of statistical uncertainties in MC-computed correlators, and then proceed towards expressing the three-body interaction energies in terms of $2$-density and $3$-density correlators.

\subsection{Monte Carlo uncertainties and regularization of density correlators}
\label{subsec: threeB_correlations_MC_errors}

To reduce the accumulation of errors from MC simulations in our work, we use the properties from Eq.~\eqref{eq: D3_properties} along with the fact that $\bar{D}^{(3)}_{\rm MC}$ can be obtained from $\bar{S}_{\rm MC}$ for odd-sum cases. To check the accuracy of the obtained $\bar{D}_{\rm MC}^{(3)}$ for fermions, we check that these correlators should satisfy, up to some error, a sum rule which is given in Appendix~\ref{App: sum_rule_D3bar}. For bosons, however, there is no analogous sum rule to refer to. We therefore only assess the accuracy of the MC density correlators by comparing them against the exact correlators for small systems.

We note that at sufficiently large angular momenta $L_i$, the MC values of the projected correlators, obtained from the corresponding MC unprojected counterparts, become comparable to their statistical uncertainties. In this regime, the MC estimate does not provide reliable information about the projected correlator, which compromises the accuracy of the results. We can mitigate this difficulty by following the procedures described below.

We observe that, as $L{\rightarrow}2Q$, $\bar{S}(L){\rightarrow}0$, since $S(L){\rightarrow}1$ and $\mathbb{O}(L){\rightarrow}1$ in Eq.~\eqref{eq: relation_S_Sbar}. Following Ref.~\cite{Dora24}, we define a cut-off angular momentum $L_{\rm cut{-}off}$ at which the statistical uncertainty in $\bar{S}(L)$, which is inherited from the MC uncertainty in $S(L)$, becomes nearly equal to $1{-}\mathbb{O}(L)$. For $L{>}L_{\rm cut-off}$, we set $\bar{S}_{\rm MC}(L)$ to zero and $S_{\rm MC}(L)$ to one and refer to them as ``regularized'' $2$-density correlators.

For the $3$-density correlators we note that $\bar{D}^{(3)}$ also goes to zero for large $L_i$. The uncertainty in the reconstructed projected correlator $\bar{D}^{(3)}_{\rm MC}$, denoted hereafter as $\delta_{\rm err} \bar{D}^{(3)}_{\rm MC}$, receives contributions from the statistical uncertainties in both $D^{(3)}_{\rm MC}$ and $S_{\rm MC}$. Hence, we look for those tuples $(L_1,L_2,L_3)$ such that
\begin{align}
\label{eq: err_D3_MC}
    \nonumber &\delta_{\rm err} \bar{D}_{\rm MC}^{(3)}(L_1,L_2,L_3) \\ \nonumber
    & \ge \Bigg| \frac{\sqrt{4\pi}}{N}\left(\prod_{i=1}^3\mathcal{F}(L_i) \right) \left\{ \begin{array}{ccc} L_1 & L_2 & L_3 \\ Q & Q & Q\end{array} \right\}\Bigg[ \left(\frac{4\pi}{2Q+1}\right) \\ & + \sum_{j=1}^3 (-1)^{(j-1)(L_1+L_2+L_3)}\frac{\left(2L_j+1\right)\left(S_{\rm MC}\left(L_j\right)-1\right)}{\mathcal{F}(L_j)^2} \Bigg]\Bigg|,
\end{align}
where we use regularized $S_{\rm MC}$ to minimize its contribution to the overall error. Note that the right-hand side of Eq.~\eqref{eq: err_D3_MC} is identical to the absolute value of the first term in Eq.~\eqref{eq: D3_proj_unproj_relation}. For such tuples we set $\bar{D}_{\rm MC}^{(3)}$ and the first term in Eq.~\eqref{eq: D3_proj_unproj_relation} to zero. $D_{\rm MC}^{(3)}$ for such tuples then reduces to
\begin{align}
    \nonumber &D_{\rm MC}^{(3)}(L_1,L_2,L_3)\\ & = \frac{-1}{N}\left(\begin{array}{ccc} L_1 & L_2 & L_3 \\ 0 & 0 & 0\end{array}\right) \left(\prod_{i=1}^3\sqrt{2L_i{+}1}\right)\left(2{-}\sum_{i=1}^3 S_{\rm MC}(L_i) \right).
\end{align}
We refer to them as ``regularized'' $3$-density correlators.

\subsection{Three-body interaction energies}
\label{subsec: threeB_correlations_interaction_energy}

We confine the particle dynamics to the LLL, effectively quenching their kinetic energy, such that the Hamiltonian consists solely of the interparticle interaction term. Let $\bm\Omega_1, \bm\Omega_2$ and $\bm\Omega_3$ be the positions of the three particles on sphere and $\Omega_{ij} {=} |\bm \Omega_i - \bm\Omega_j|$ denote the chord distance between the particles $i$ and $j$.

We consider a generic three-body rotationally invariant interaction potential $V(\Omega_{12}, \Omega_{23}, \Omega_{31})$ between the particles. 
The interaction potential can be expanded in terms of the spherical harmonics as follows~\cite{Biedenharn84}
\begin{align}
\label{eq: 3body_potential_expansion}
    \nonumber
    &V(\Omega_{12}, \Omega_{23}, \Omega_{31}) = (\sqrt{4\pi})^3\sum_{L_1, L_2,L_3}(-1)^{L_1+L_2+L_3}V_{L_1,L_2,L_3}\\ &\times \sum_{M_i} \left( \begin{array}{ccc} L_1 & L_2 & L_3 \\ M_1 & M_2 & M_3\end{array}\right)Y_{L_1,M_1}(\bm \Omega_1)Y_{L_2,M_2}(\bm \Omega_2)Y_{L_3,M_3}(\bm \Omega_3),
\end{align}
where $V_{L_1,L_2,L_3}$ are the expansion coefficients and $M_i$ run from $-L_i$ to $L_i$ in integer steps. The rotationally invariant nature of the interaction is encoded in the set of harmonics $\{V_{L_1, L_2, L_3}\}$, which parameterize it. These coefficients are real and non-zero only when $L_1{+}L_2{+}L_3$ is even, which follows from the inversion symmetry of the interaction potential.

The three-body Hamiltonian of the system can be written as
\begin{align}
\label{eq: 3body_proj_Hamiltonian}
    \bar{H}^{(3)} &{=} {\int} \frac{d\bm\Omega_1d\bm\Omega_2d\bm\Omega_3}{3!} V(\Omega_{12},\Omega_{23},\Omega_{31}) \colon\bar{\rho}(\bm\Omega_1)\bar{\rho}(\bm\Omega_2)\bar{\rho}(\bm\Omega_3)\colon,
\end{align}
where $:~:$ denotes normal ordering of operators inside it, i.e., placing all LLL creation operators to the left of the LLL annihilation operators. Self-interaction and two-body interaction contributions are thereby eliminated via normal-ordering.

To express the energy of a state for the Hamiltonian $\bar{H}^{(3)}$ in terms of density correlators, we express the normal-ordered three-body density operators in terms of bare density operators, which generates terms involving three-, two-, and single-body bare density operators. Moreover, as we are considering a rotationally invariant interaction potential, we can write $\bar{H}^{(3)}$ in the angular momentum space by expanding the bare (non-normal-ordered) density operators and the interaction potential in spherical harmonics using Eq.~\eqref{eq: rhobar_to_rhobarLM} and Eq.~\eqref{eq: 3body_potential_expansion}, respectively, and subsequently performing the integral over spherical coordinates in Eq.~\eqref{eq: 3body_proj_Hamiltonian}. The energy can then be obtained from the expectation value of $\bar{H}^{(3)}$ in an FQH ground state of interest, as
\begin{align}
\label{eq: 3body_energy_proj_Hamiltonian}
     \langle \bar{H}^{(3)} \rangle &= \frac{(\sqrt{4\pi})^3}{6}\sum_{L_1,L_2,L_3} V_{L_1,L_2,L_3} \left(\langle\mathrm{\bar h}^{(3)}\rangle {-} \langle\mathrm{\bar h}^{(2)}\rangle {+} \langle\mathrm{\bar h}^{(1)}\rangle \right),
\end{align}
where $\langle\mathrm{\bar h}^{(3)}\rangle$, $\langle\mathrm{\bar h}^{(2)}\rangle$ and $\langle\mathrm{\bar h}^{(1)}\rangle$ contain the expectation values of the three-body, two-body and single-body angular momentum-space density operators. These terms, derived in Appendix~\ref{App: energy_3body_derivation}, are written as:
\begin{align}
\label{eq: 3body_energy_proj_hterms}
    \nonumber
    \langle\mathrm{\bar h}^{(3)}\rangle &= \frac{N^2}{(\sqrt{4\pi})^3} \bar{D}^{(3)}(L_1,L_2,L_3), \\ \nonumber
    \langle\mathrm{\bar h}^{(2)}\rangle &= \frac{N}{4\pi}\mathcal{F}(L_1)\mathcal{F}(L_2)\mathcal{F}(L_3) \left\{ \begin{array}{ccc} L_1 & L_2 & L_3 \\ Q & Q & Q\end{array} \right\} \\ \nonumber &\quad  \times\left(\sum_{i=1}^3 \frac{2L_i+1}{\mathcal{F}(L_i)^2}\bar{S}(L_i)\right),\\
    \langle\mathrm{\bar h}^{(1)}\rangle &= \frac{2N}{(2Q+1)} \mathcal{F}(L_1)\mathcal{F}(L_2)\mathcal{F}(L_3) \left\{ \begin{array}{ccc} L_1 & L_2 & L_3 \\ Q & Q & Q\end{array} \right\}.
\end{align}
Due to the LLL projection of the Hamiltonian, $L_i$ runs from $0$ to $2Q$ in integer steps. Furthermore, $ \langle \bar{H}^{(3)} \rangle$ does not depend upon $M_i$, as the interaction potential and the FQH ground state are rotationally invariant.

Energies for large systems can be computed using the above relation with $\bar{D}^{(3)}_{\rm{MC}}$ and $\bar{S}_{\rm{MC}}$ for an arbitrary three-body interaction potential parameterized by $V_{L_1, L_2, L_3}$. In the next section, we will relate these expansion coefficients to the three-body pseudopotential and compute energies for unit-strength interactions, i.e., for pseudopotentials $V_\mathfrak{m^\prime}^{(3)}{=}\delta_{\mathfrak{m},\mathfrak{m^\prime}}$ where $\mathfrak{m}$ denotes relative orbital angular momentum between three particles.

%%%%%%%%%%%%%%%%%%%%%%%%%%%%%%%%%%%%%%%%%%%%%%%%%%%%%%%%%%%%%

\section{Triplet amplitudes of states}
\label{sec: Triplet_amplitudes}

In a given state, the $\mathfrak{m}^{\rm th}$ pair-amplitude~\cite{Wojs01} is equivalent to the interaction energy for a two-body Hamiltonian with pseudopotentials $V_\mathfrak{m'}^{(2)}{=}\delta_{\mathfrak{m},\mathfrak{m'}}$, where $\mathfrak{m}$ is the relative angular momentum of a pair of particles. In other words, the $\mathfrak{m}^{\rm th}$ pair amplitude measures the energy of the state when each particle pair interacts only in the $\mathfrak{m}^{\rm th}$ relative angular momentum channel. For single-component bosons (fermions), only even (odd) $\mathfrak{m}$ are relevant. 

Analogously, the $\mathfrak{m}^{\rm th}$ triplet amplitude~\cite{Wojs05a} is the total weight of all three-particle clusters in the relative-angular-momentum channel $\mathfrak{m}$ state. Equivalently, it is the energy of the state for the Hamiltonian in Eq.~\eqref{eq: n_body_Haldane_PP} for $n{=}3$, that is,
\begin{align}
\label{eq: 3body_pseudopotential_Hamiltonian}
    \bar{H}^{(3)} = \sum_{i<j<k}\sum_\mathfrak{m^\prime} V^{(3)}_\mathfrak{m^\prime} \hat{\mathcal{P}}^{(3)}_{ijk}(\mathfrak{m^\prime}),
\end{align}
where the three-body pseudopotentials are fixed to $V^{(3)}_\mathfrak{m^\prime}{=}\delta_{\mathfrak{m},\mathfrak{m'}}$. $\hat{\mathcal{P}}^{(3)}_{ijk}(\mathfrak{m})$ projects the three-particle wavefunction onto a state with relative angular momentum $\mathfrak{m}{=}3Q{-}J$, where $J$ denotes the total angular momentum of particles $i,j$ and $k$. 

As mentioned in Sec.~\ref{sec: Background}, the space of $n$-particle translationally invariant wavefunctions with relative angular momentum $\mathfrak{m}$ can have multiple states in it~\cite{Read96, Simon07}. We will, however, restrict ourselves to only the following non-degenerate cases in this paper for $n{=}3$~\cite{Simon07}:
\begin{align}
    \nonumber
    \text{bosons: } &\mathfrak{m}=0,2,3,4 \text{ and } 5\\ \nonumber
    \text{fermions: } &\mathfrak{m}=3,5,6,7 \text{ and } 8.
\end{align}

To compute the triplet amplitudes from Eq.~\eqref{eq: 3body_energy_proj_Hamiltonian} using density correlators, we require the coefficients $V_{L_1, L_2, L_3}$ for the unit-strength pseudopotential interactions [see Eq.~\eqref{eq: 3body_pseudopotential_Hamiltonian}], which are independent of the wavefunction but differ according to the fermionic or bosonic statistics. First, we expand the projector in Eq.~\eqref{eq: 3body_pseudopotential_Hamiltonian} as~\cite{Kang17}:
\begin{equation}
\label{eq: three_body_angular_momentum_projector}
    \sum_{i<j<k}\hat{\mathcal{P}}_{ijk}^{(3)}(\mathfrak{m}) = \frac{1}{3!} \sum_{M=-J}^J T^\dagger_{J,M}T_{J,M}.
\end{equation}
The three-particle creation operators in the sum are
\begin{equation}
\label{eq: operator_T_J}
    T^\dagger_{J,M} = \sum_{m_1+m_2+m_3{=}M} C^{m_1,m_2,m_3}_{J,M} \chi_{m_1}^\dagger\chi_{m_2}^\dagger\chi_{m_3}^\dagger,
\end{equation}
where $\chi_m^\dagger$ is the LLL creation operator at orbital $m\in [-Q,Q]$. Similarly, $T_{J, M}$ are the three-particle annihilation operators. We note that for bosonic or fermionic systems, operators $\chi_m^\dagger$ obey the appropriate commutation or anticommutation algebra, respectively. Based on the method described in Ref.~\cite{Kang17}, coefficients $C^{m_1,m_2,m_3}_{J, M}$, which are normalized as $\sum_{m_1,m_2,m_3}|C^{m_1,m_2,m_3}_{J, M}|^2{=}1$, and the corresponding operators $T^\dagger_{J, M}$ can be found by noting that the highest-weight state $T^\dagger_{J, J}|0\rangle$ is the unique state that is annihilated by the total raising operator $L^{(3)}_{+}$ of a three particle system. The state $|0\rangle$ here denotes the vacuum state. The operator $T^\dagger_{J, M}$ for $M{<}J$ can then be found by repeated application of the three-particle total lowering operator $L^{(3)}_{-}$, as shown in their paper.

Since $V_{L_1, L_2, L_3}$ is obtained by projecting $\bar{H}^{(3)}$ onto the rotationally invariant three-particle operators, and the diagonal matrix elements of a rotationally invariant operator are the same for every member of an angular momentum multiplet, all $2J{+}1$ components $T^\dagger_{J, M}T_{J, M}$ contribute equally. Hence, only $T_{J, J}^\dagger$ is required for determining $V_{L_1,L_2,L_3}$. Note that this reduction is independent of the many-body state. The procedure to determine $T^\dagger_{J, J}$ is presented in Appendix~\ref{App: expansion_coeffs_V_L1_L2_L3}.

Using Eqs.~\eqref{eq: three_body_angular_momentum_projector} and~\eqref{eq: operator_T_J}, we can write the Hamiltonian $\bar{H}^{(3)}$ in Eq.~\eqref{eq: 3body_pseudopotential_Hamiltonian} as
\begin{align}
\label{eq: 3body_pseudopotential_Hamiltonian_2}
    \bar{H}^{(3)} = \sum_{\{m_j\}} A^{m_1,m_2,m_3}_{m_4,m_5,m_6}~\chi_{m_1}^\dagger\chi_{m_2}^\dagger\chi_{m_3}^\dagger \chi_{m_6}\chi_{m_5}\chi_{m_4},
\end{align}
where we have written the product of all the coefficients and the normalization factor as $A^{m_1,m_2,m_3}_{m_4,m_5,m_6}$. The sum over $M$ vanishes, leaving behind the constraint: $m_1{+}m_2{+}m_3{=}m_4{+}m_5{+}m_6{=}M$; being denoted by notation $\{m_j\}$. From Eq.~\eqref{eq: 3body_pseudopotential_Hamiltonian_2}, one can determine the coefficients $V_{L_1, L_2, L_3}$ [see Appendix~\ref{App: expansion_coeffs_V_L1_L2_L3} for the derivation] for the pseudopotential interaction $V^{(3)}_\mathfrak{m^\prime}{=}\delta_{\mathfrak{m},\mathfrak{m'}}$:
\begin{align}
\label{eq: V_L1_L2_L3_final}
    \nonumber
    &V_{L_1,L_2,L_3}\\ \nonumber &= (-1)^\mathfrak{m}\frac{6(2J+1)}{(2Q+1)^3}\prod_{i=1}^3 \left( \sqrt{2L_i+1}\left(\begin{array}{ccc} Q & Q & L_i \\ -Q & Q & 0 \end{array}\right)^{-1}\right)\\ \nonumber &\quad \times \sum_{\{m_j\}^\prime} A^{m_1,m_2,m_3}_{m_4,m_5,m_6} \left(\begin{array}{ccc} L_1 & L_2 & L_3 \\ m_1-m_4 & m_2-m_5 & m_3-m_6 \end{array}\right) \\ & \quad \times \prod_{i=1}^3 \left(\begin{array}{ccc} Q & Q & L_i \\ -m_i & m_{i+3} & m_i - m_{i+3} \end{array}\right),
\end{align}
where $\{m_j\}^\prime$ denotes the additional constraint $m_1{+}m_2{+}m_3{=}m_4{+}m_5{+}m_6{=}J$ arising from our simplification of considering only the top block $M{=}J$.

We reiterate that $V_{L_1,L_2,L_3}$ is symmetric under permutations of $L_i$ and that it is zero whenever $L_1{+}L_2{+}L_3$ is odd. Also, these coefficients depend only on the total flux $2Q$, relative angular momentum channel $\mathfrak{m}$, and the type of state (fermionic or bosonic). In the case of fermions, each orbital can be occupied at most once, while in the case of bosons, there is no such restriction. This distinction enters through the calculation of coefficients $A^{m_1,m_2,m_3}_{m_4,m_5,m_6}$. At the end of Appendix~\ref{App: expansion_coeffs_V_L1_L2_L3}, we give examples for both fermions and bosons to make this distinction clear.

The $n$-cluster amplitudes must satisfy the following sum rule~\cite{Simon07a, Wojs01}:
\begin{equation}
\label{eq: sum_rule_n_cluster}
    \sum_{i_{1}<i_{2}<\cdots<i_{n}}\sum_{\mathfrak{m}} \langle \hat{\mathcal{P}}^{(n)}_{i_{1}i_{2}\cdots i_{n}}(\mathfrak{m})\rangle = \binom{N}{n}.
\end{equation}
This is because the sum over all $n$-cluster amplitudes gives us the total number of $n$-clusters, which is $\binom{N}{n}$. When there are multiple configurations at a given $n$ and $\mathfrak{m}$, we sum over all these configurations in Eq.~\eqref{eq: sum_rule_n_cluster}.

Next, we provide some simple applications of our formalism by obtaining the triplet amplitudes of the $\nu{=}1$ integer quantum Hall (IQH) state and the $\nu{=}1/\tilde{m}$ Laughlin states. Then we establish a relation between the triplet amplitudes of particle-hole (PH) conjugate-pair states. In section~\ref{sec: Results}, we show the resulting triplet amplitudes of various FQH states of interest obtained using both the exact and MC density correlators.

\subsection{Triplet amplitudes of integer quantum Hall states are exact}
\label{subsec: triplet_amplitudes_IQH}

The $N$-electron IQH state at $\nu{=}1$ has all its available $2Q{+}1$ orbitals in the LLL occupied. Thus, for this state, we have $N{=}2Q{+}1$. Since there is no vacant orbital within the LLL where an electron can be created, $\bar \rho^\dagger_{L, M}|\Psi_{\nu{=}1}\rangle {=} 0$ except for $L{=}M{=}0$, where the operator is just a constant. Thus, both the $3$-density and $2$-density correlators trivially simplify  to:
\begin{align}
    \bar{D}^{(3)}(L_1,L_2,L_3)&= N\delta_{L_1,0}\delta_{L_2,0}\delta_{L_3,0},\\ \bar{S}(L)&=N\delta_{L,0}.
\end{align}
The triplet amplitude for this state [using Eq.~\eqref{eq: 3body_energy_proj_Hamiltonian}] can then be written as
\begin{align}
\label{eq: 3body_triplet_amplitude_IQH_exapnded}
    \nonumber
    & \langle \bar{H}^{(3)} \rangle = \frac{N^3}{6}\Bigg[V_{0,0,0} - \frac{3(4\pi)}{(2Q+1)^2}\sum_L V_{L,L,0}\frac{(-1)^L\mathcal{F}(L)^2}{\sqrt{2L+1}} \\ \nonumber& \quad + 2\left(\frac{\sqrt{4\pi}}{2Q+1}\right)^3 \sum_{L_1,L_2,L_3} V_{L_1,L_2,L_3}\mathcal{F}(L_1)\mathcal{F}(L_2)\mathcal{F}(L_3)\\ &\quad \times\left\{ \begin{array}{ccc} L_1 & L_2 & L_3 \\ Q & Q & Q\end{array} \right\} \Bigg].
\end{align}
From Eq.~\eqref{eq: V_L1_L2_L3_final}, it is straightforward to obtain that $V_{0,0,0}{=}(2J{+}1)/N^3$. Furthermore, sum rules from Eq.~\eqref{eq: sum_rules_V_L1_L2_L3} directly lead us to the following non-zero triplet amplitudes for the $\nu{=}1$ IQH state:
\begin{equation}
\label{eq: 3body_triplet_amplitude_IQH_final}
    \langle \bar{H}^{(3)} \rangle_{\nu=1} = \langle \hat{\mathcal{P}}^{(3)}(\mathfrak{m}) \rangle_{\nu=1} = 2J+1 = 3N-2(\mathfrak{m}+1).
\end{equation}
The average $k$-cluster amplitudes for the $\nu{=}1$ IQH state in the relative angular momentum $\mathfrak{m}$ for $N$ electrons on the sphere is
\begin{equation}
    \langle \hat{\mathcal{P}}^{(k)}(\mathfrak{m}) \rangle = [ k N - (2 \mathfrak{m} + k - 1) ] \mathcal{N}^{(k)}_{\mathfrak{m}},
    \label{eq: nu_1_IQH_k_cluster_amplitudes}
\end{equation}
where $\mathcal{N}^{(k)}_{\mathfrak{m}}$ is the number of states of $k$ particles with total orbital angular momentum $L{=}kQ{-}\mathfrak{m}$ in the LLL at flux $2Q{=}N{-}1$. The degeneracy factor $\mathcal{N}^{(k)}_{\mathfrak{m}}$ can be computed from size-restricted partitions (each part${\leq}\mathfrak{m}$) of $L{=}kQ{-}\mathfrak{m}$~\cite{Simon07}. 

\subsection{Triplet amplitudes of $1/\tilde{m}$ Laughlin states for $\mathfrak{m}{<}3\tilde{m}$ are zero}
\label{subsec: triplet_amplitudes_Laughlin}

When three particles come together, the Laughlin wavefunction at $1/\tilde{m}$ [see Eq.~\eqref{eq: Laughlin_wf_real_space}] vanishes as ${\sim}r^{3\tilde{m}}$. Thus, the probability of finding three particles with relative angular momentum $\mathfrak{m}{<}3\tilde{m}$ is zero. From the density correlators of the Laughlin wavefunction, we indeed obtain that the triplet amplitudes using Eq.~\eqref{eq: 3body_energy_proj_Hamiltonian} are zero up to $\mathfrak{m}{=}8$ for fermions at $\nu{=}1/3$ and $\mathfrak{m}{=}5$ for the bosons at $\nu_b{=}1/2$. The Laughlin wavefunctions have a finite amplitude in the $\mathfrak{m}{\ge} 3\tilde{m}$ channels.

\subsection{Triplet amplitudes of hole-conjugate states}
\label{subsec: triplet_amplitudes_hole_conj}

Consider a fermionic FQH ground state $|\Psi_\nu\rangle$ in the LLL, with $N$ particles at filling $\nu$. Its hole-conjugate state $|\Psi_{1{-}\nu}^{(h)}\rangle$ has $N^{(h)}{=}2Q{+}1{-}N$ particles, corresponding to filling $1{-}\nu$ in the thermodynamic limit. To obtain results for the hole-conjugate state, we can  continue working with the particle state $|\Psi_\nu\rangle$, but replace the particle-density operators with hole-density operators, i.e.,
\begin{align}
\nonumber
    &\bar\rho_{L,M} = \sum_{m} \bar\rho(L,M,m)\chi_{m+M}^\dagger \chi_m \\ &\longrightarrow \bar\rho^{(h)}_{L,M} = \sum_m \bar\rho(L,M,m)\chi_{m+M} \chi_m^\dagger,
\end{align}
where $\bar \rho(L,M,m)$ are real numbers given in Eq.~\eqref{eq: rhobar_L_M_m}. The relation between the above two operators can be obtained by taking the Hermitian conjugate of the particle operator and using the commutation relation of the LLL operators $\chi_m$ and $\chi^\dagger_m$. Upon doing so, we get
\begin{align}
    \bar\rho_{L,M}^\dagger &= \frac{2Q+1}{\sqrt{4\pi}}\delta_{L,0} - \bar\rho^{(h)}_{L,M}.
\end{align}
Inserting this into the $3$-density correlator $\bar{D}^{(3)}$, and using $\bar\rho_{L,M}^\dagger{=}(-1)^M\bar\rho_{L,-M}$, we obtain the following relation:
\begin{align}
\label{eq: PH_D3bar_relation}
\nonumber
    \bar{D}^{(3),(h)}(L_1,L_2,L_3) &= (-1)^{L_1+L_2+L_3+a}\Bigl(\frac{N}{N^{(h)}}\Bigr)^{a-1}\\ &\quad \times ~\bar D^{(3)}(L_1,L_2,L_3),
\end{align}
where $a$ is the number of non-zero $L_i$ and $\bar{D}^{(3),(h)}$ is the $3$-density correlator for the hole state. An analogous relation for $\bar{S}(L)$~\cite{Dora25} is
\begin{align}
\label{eq: PH_Sbar_relation}
    \bar{S}^{(h)}(L) = \frac{N}{N^{(h)}}\bar{S}(L) \quad \forall L>0.
\end{align}
For $L{=}0$, we define $\bar{S}^{(h)}{=}N^{(h)}$. We note that replacing the particle density correlators with hole density correlators in the energy formula given in Eq.~\eqref{eq: 3body_energy_proj_Hamiltonian} is equivalent to writing the trial wavefunction for the hole state and then numerically computing the correlators and energy. Although straightforward in Fock-space computations, the latter process is comparatively tedious to do in large-system MC computations.

In essence, the above relations allow us to directly relate quantities like triplet amplitudes and GMP gaps of the particle-hole conjugate-pair states, such as the MR and aPf states, from the exact relations between their $\bar D^{(3)}$ and $\bar S$. As explained in the previous subsection, the triplet amplitude of the Laughlin state at $\nu{=}1/3$ vanishes for $\mathfrak{m}{<}9$. However, the $\mathfrak{m}{<}9$ triplet amplitudes of the hole-conjugate of the $1/3$ Laughlin state at $\nu{=}2/3$ are finite and can be obtained using the above approach from the density correlators of the $1/3$ Laughlin state.
%%%%%%%%%%%%%%%%%%%%%%%%%%%%%%%%%%%%%%%%%%%%%%%%%%%%%%%%%%%%%%%%%%%%%%%%%%%%%%%%%%%%%%%%%%%%
\section{Real-space density and dispersion of the Girvin-MacDonald-Platzman mode}
\label{sec: density_and_GMP_gap}
In this section, we consider neutral excitations of FQH states, obtained following the GMP ansatz. We will first compute the real-space density of GMP states, and then discuss the dispersion of GMP states for three-body Hamiltonians.

\subsection{Real-space density of GMP states}
\label{subsec: threeB_correlations_GMP_density}
Using the three-body and two-body density correlators defined in the previous sections, we can compute the real-space density distribution of a GMP state, which we discuss below. The average density of $|\Psi^{\rm GMP}_{L, M}\rangle{=}\bar{\rho}_{L, M}|\Psi_{\nu}\rangle$ directly connects to the three-body density correlation function as
\begin{align}
\label{eq: GMP_density}
    \nonumber &\big\langle \Psi^{\rm GMP}_{L, M}\big| \bar{\rho}\left(\boldsymbol{\Omega}\right)\big|\Psi^{\rm GMP}_{L, M}\big\rangle \\
    &=\sum_{\tilde{L}{=}0}^{2Q}~\sum_{\tilde{M}{=}-\tilde{L}}^{\tilde{L}} \left[Y_{\tilde{L},\tilde{M}} \left(\boldsymbol{\Omega} \right)\right]^{*} \big\langle \Psi_{\nu}\big| \left[\bar{\rho}_{L, M}\right]^{\dagger}~\bar{\rho}_{\tilde{L},\tilde{M}}~\bar{\rho}_{L, M}\big|\Psi_{\nu}\big\rangle \nonumber\\
    &=(-1)^M\sum_{\tilde{L}{=}0}^{2Q} \left[Y_{\tilde{L},0} \left(\boldsymbol{\Omega} \right)\right]^{*} \big\langle \Psi_{\nu}\big| \bar{\rho}_{L, -M} \bar{\rho}_{\tilde{L},0}~\bar{\rho}_{L, M}\big|\Psi_{\nu}\big\rangle.
\end{align}
In the second line of the above equation, we have expressed the real-space density operator in angular momentum space using Eq.~\eqref{eq: rhobar_to_rhobarLM}. We have also removed the summation over $\tilde{M}$ as $\big\langle \Psi_{\nu}\big| \left[\bar{\rho}_{L, M}\right]^{\dagger}~\bar{\rho}_{\tilde{L},\tilde{M}}~\bar{\rho}_{L, M}\big|\Psi_{\nu}\big\rangle$ is non-zero only for $\tilde{M}{=}0$. We have also used $\bar{\rho}^\dagger_{L,M}{=}(-1)^M \bar{\rho}_{L,-M}$. Thus, to compute the average density of $|\Psi^{\rm GMP}_{L, M}\rangle$, we require the knowledge of $2Q$ number of three-body density correlation functions $\big\langle \Psi_{\nu}\big| \bar\rho_{L,-M}\bar\rho_{\tilde{L},0}~\bar\rho_{L, M}\big|\Psi_{\nu}\big\rangle$ for each $0{<}\tilde{L}{\leq}2Q$.

We normalize the average density of the GMP state in real space over the surface of the sphere and relate it to LLL-projected $3$-density correlators as:
\begin{align}
\label{eq: GMP_density_normalized}
    \nonumber
    &\frac{\big\langle \Psi^{\rm GMP}_{L, M}\big| \bar{\rho}(\bm{\Omega})\big|\Psi^{\rm GMP}_{L, M}\big\rangle}{R^2\big\langle \Psi^{\rm GMP}_{L, M}\big|\Psi^{\rm GMP}_{L, M}\big\rangle} \\
    &= (-1)^M \frac{4\pi}{NQ\bar{S}(L)} \sum_{\tilde{L}=0}^{2Q} Y_{\tilde L,0}(\bm{\Omega})\big\langle \Psi_{\nu}\big| \bar{\rho}_{L, -M}~\bar{\rho}_{\tilde{L},0}~\bar{\rho}_{L, M}\big|\Psi_{\nu}\big\rangle \nonumber \\ &= \frac{(-1)^M N}{\sqrt{4\pi} Q\bar{S}(L)}\sum_{\tilde{L}=0}^{2Q} Y_{\tilde L,0}(\bm{\Omega}) \bar{D}^{(3)}(L,\tilde{L},L) \left( \begin{array}{ccc} L & \tilde{L} & L \\ -M & 0 & M\end{array}\right) \nonumber\\
    &=\frac{N}{4\pi Q}\biggl[ 1 + \frac{(-1)^M}{\bar{S}(L)} \sum_{\tilde{L}=1}^{2Q} \sqrt{2 \tilde L+1}P_{\tilde L}\left(\cos \left(\theta \right) \right)\nonumber\\ 
    &\quad \times \bar{D}^{(3)}(L,\tilde{L},L) \left( \begin{array}{ccc} L & \tilde{L} & L \\ -M & 0 & M\end{array}\right) \biggr].
\end{align} 
Recall that $R{=}\sqrt{Q}\ell$ is the radius of the sphere and $\ell$ is the magnetic length (set to unity). $P_{\tilde{L}}$ is the Legendre polynomial, which is related to the spherical harmonics through the relation $Y_{\tilde{L},0}{=}P_{\tilde{L}}\sqrt{(2\tilde{L}+1)/(4\pi)}$. We have also used property (c) from Eq.~\eqref{eq: D3_properties} to arrive at the last step in the above equation.

Next, we show that the normalized average density defined in Eq.~\eqref{eq: GMP_density_normalized} follows the sum rule, namely, its integral over the surface of the sphere yields the total number of particles $N$:
\begin{align}
\label{eq: sum_rule_GMP_density}
    \nonumber
    &\int R^2d \bm{\Omega} \left(\frac{\big\langle \Psi^{\rm GMP}_{L, M}\big| \bar{\rho}(\bm{\Omega})\big|\Psi^{\rm GMP}_{L, M}\big\rangle}{R^2\big\langle \Psi^{\rm GMP}_{L, M}\big|\Psi^{\rm GMP}_{L, M}\big\rangle}\right) = \frac{(-1)^M N}{\sqrt{4\pi}Q\bar{S}(L)}\sum_{\tilde{L}} \\ \nonumber &\quad \times \left(\int R^2 d\bm\Omega~Y_{\tilde L,0}(\bm{\Omega})\right)\bar{D}^{(3)}(L,\tilde{L},L) \left( \begin{array}{ccc} L & \tilde{L} & L \\ -M & 0 & M\end{array}\right) \\
    \nonumber &= \frac{(-1)^M N}{\sqrt{4\pi}\bar{S}(L)}\sum_{\tilde{L}}(\sqrt{4\pi}~\delta_{\tilde L,0}) \bar{D}^{(3)}(L,\tilde{L},L) \left( \begin{array}{ccc} L & \tilde{L} & L \\ -M & 0 & M\end{array}\right) \\ &= (-1)^M \frac{N}{\bar{S}(L)}\bar{D}^{(3)}(L,0,L) \left( \frac{(-1)^{L+M}}{\sqrt{2L+1}}\right) = N.
\end{align}
These densities can be used to evaluate moments, such as the dipole and quadrupole moments, of the density-distribution functions of these collective modes.

The real-space density of the GMP state depends on the choice of $M$, as is clear from Eq.~\eqref{eq: GMP_density_normalized}. This choice affects the density profile by fixing the orientation of the angular momentum on the sphere relative to the $z$-axis. On the plane, a GMP mode of momentum $\hbar \bm k$ carries an intrinsic electric dipole moment with a definite direction~\cite{Kallin84, Girvin86}. On the sphere, the choice $M{=}0$ gives an axisymmetric density profile that is symmetric between the two hemispheres. In the planar limit, this can be viewed as analogous to averaging over the orientations of the excitation, so that its in-plane dipole moment cancels. Choosing $M{=}{\pm}L$ instead gives states with maximal angular-momentum projection along the $z$-axis and provides a natural choice for resolving the directional density profile. A change in the sign of $M$ only reflects the density profile along the $R\theta$ axis. Thus, without any loss of generality, we choose $M{=}{-}L$.

\subsection{Dispersion of the GMP mode for three-body Hamiltonians}
\label{subsec: threeB_correlations_GMP_dispersion}
In this section, we compute the dispersion of the GMP density mode~\cite{Girvin85, Girvin86} for the three-body Hamiltonian  $\bar{H}^{(3)}$. Let us consider the ground state $|\Psi_\nu\rangle$ as an exact eigenstate of $\bar{H}^{(3)}$ with energy $E_0$. The energy gap between the ground state and the excited GMP state $|\Psi^{\rm GMP}_{L, M}\rangle {=}\bar{\rho}_{L, M}|\Psi_\nu\rangle$ is given by
\begin{align}
\label{eq: GMP_gap_original}
    \Delta(L)&= \frac{\langle \Psi_{\nu}|[\bar{\rho}_{L,M}]^{\dagger}~\bar{H}^{(3)}~\bar{\rho}_{L,M}|\Psi_{\nu}\rangle}{\langle\Psi_{\nu}|[\bar{\rho}_{L,M}]^{\dagger}\bar{\rho}_{L,M}|\Psi_{\nu}\rangle} - E_{0},
\end{align}
which can also be equivalently written as:
\begin{align}
\label{eq: GMP_gap_osc_term}
     \Delta(L)&= \frac{4\pi}{N}\frac{\bar{F}(L)}{\bar{S}(L)},
 \intertext{where the oscillator strength}
    \bar{F}(L)&=\frac{1}{2}\left\langle \Psi_{\nu}\right|\left[\left[\bar{\rho}_{L,M}\right]^{\dagger},\left[\bar{H}^{(3)},\bar{\rho}_{L,M}\right]\right]\left|\Psi_{\nu}\right\rangle\nonumber.
\end{align}
As written in Eq.~\eqref{eq: 3body_energy_proj_Hamiltonian} and Eq.~\eqref{eq: 3body_energy_proj_hterms}, the Hamiltonian contains a three-body term, a two-body term, and a single-body term, of which the last one does not contribute to the GMP gap~\cite{Dora24}. This leads us to write the oscillator strength as:
\begin{align}
\label{eq: osc_strength_derived}
    \bar{F}(L) &= \frac{1}{2}\frac{\left(\sqrt{4\pi}\right)^3}{6}\sum_{L_1,L_2,L_3} V_{L_1,L_2,L_3} \left( f_L^{(3)} - f_L^{(2)}\right),
\end{align}
where $f_L^{(3)}$ and $f_L^{(2)}$ are the contributions from the three-body term and two-body term of the Hamiltonian to the oscillator strength, respectively. Note that both these terms depend on $(L_1, L_2, L_3)$ and are obtained in a convenient form after lengthy algebra in Appendix~\ref{App: osc_strength_derivation}. The expressions for $f_L^{(3)}$ and $f_L^{(2)}$ are given in Eqs.~\eqref{eq: osc_strength_fL3} and~\eqref{eq: osc_strength_fL2} of that appendix, respectively.

\section{Results}
\label{sec: Results}

In this section, we present our main results on triplet amplitudes, GMP-mode dispersions and real-space density profiles in several fermionic and bosonic FQH states. These quantities are obtained from the aforementioned key ingredients---the LLL-projected $3$-density and $2$-density correlators. Throughout, we quote energies in Coulomb units of $e^2/(\epsilon\ell)$, where $\epsilon$ is the dielectric constant of the background host material, and real-space densities in units of $\ell^{-2}$.

%%%%%%%%%%%%%%%%%% triplet amplitude PLOTS %%%%%%%%%%%%%%%%%
\begin{figure*}[tbh!]
\includegraphics[width=0.99\columnwidth]{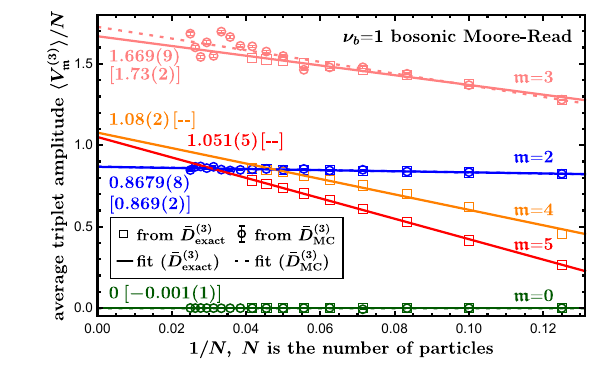}
\includegraphics[width=0.99\columnwidth]{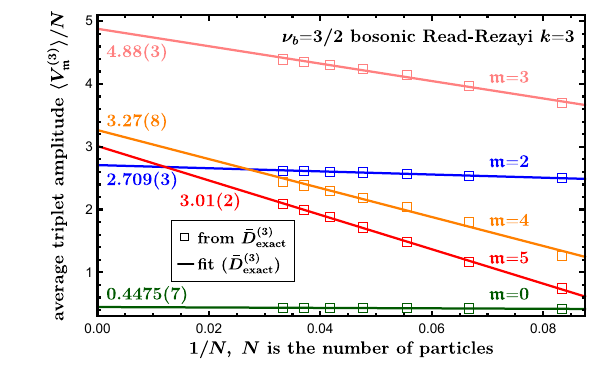}\\
\includegraphics[width=0.99\columnwidth]{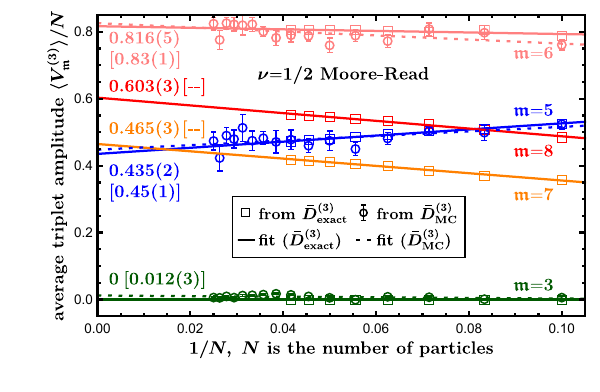}
\includegraphics[width=0.99\columnwidth]{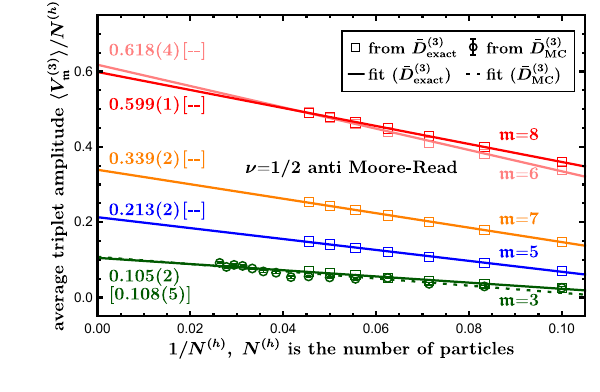}\\
\includegraphics[width=0.99\columnwidth]{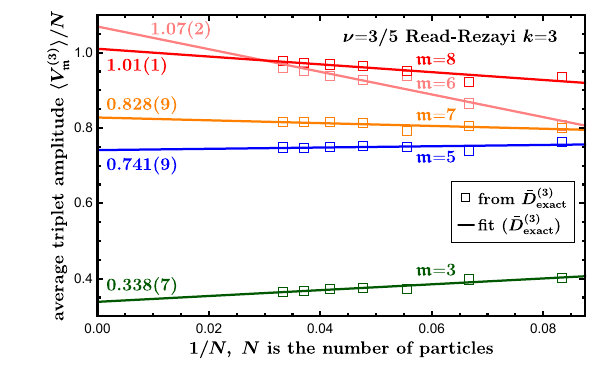}
\includegraphics[width=0.99\columnwidth]{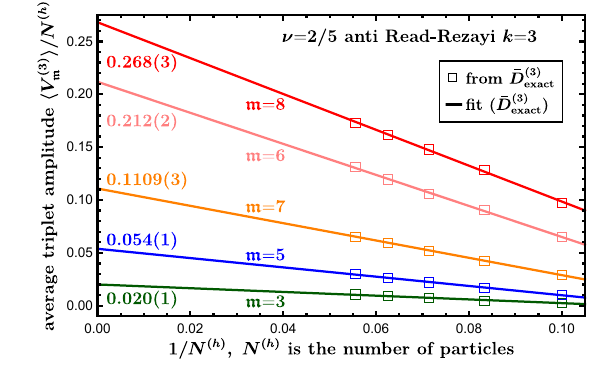}
\caption{Density-corrected per-particle triplet amplitudes computed using Eq.~\eqref{eq: 3body_energy_proj_Hamiltonian} for fermionic, hole-conjugate fermionic, and bosonic states as a function of $1/N$ (or $1/N^{(h)}$ for hole-conjugate states) from both the exact and Monte Carlo $3$-density correlators for various three-body relative angular momentum $(\mathfrak{m})$ values. The triplet amplitude values are extrapolated to the thermodynamic limit $1/N{\rightarrow}0$ and are shown on the left side of the plots (with Monte Carlo extrapolated values being shown in square brackets). Triplet amplitudes for hole-conjugate states are obtained using the procedure outlined in Sec.~\ref{subsec: triplet_amplitudes_hole_conj}. Both $\bar{S}_{\rm MC}$ and $\bar{D}^{(3)}_{\rm MC}$ have been computed from $S_{\rm MC}$ and $D^{(3)}_{\rm MC}$ [see Eqs.~\eqref{eq: relation_S_Sbar} and~\eqref{eq: D3_proj_unproj_relation}], respectively, and are regularized before computing the triplet amplitudes, as explained in the text.}
\label{fig: Triplet_amplitudes_MC_vs_Exact}
\end{figure*}

%%%%%%%%%%%%%%%%%% GMP DISPERSION PLOTS %%%%%%%%%%%%%%%%%

\begin{figure*}[tbh!]
\includegraphics[width=0.99\columnwidth]{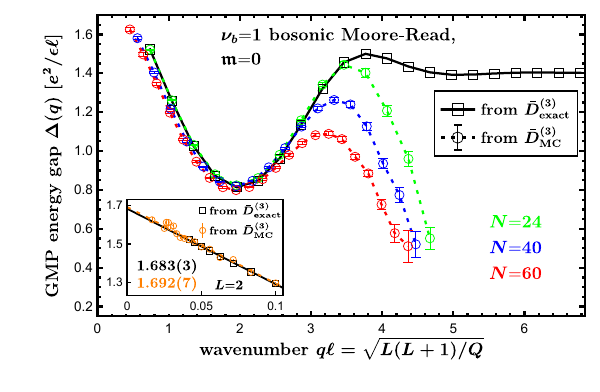}
\includegraphics[width=0.99\columnwidth]{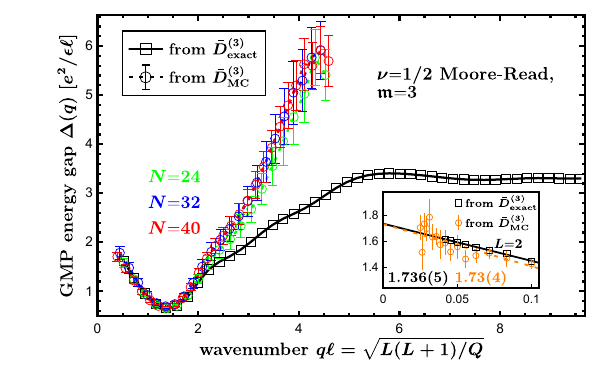}
\caption{Density-corrected dispersion of the Girvin-MacDonald-Platzman density-wave mode [see Eqs.~\eqref{eq: GMP_gap_osc_term} and \eqref{eq: osc_strength_derived}] of the bosonic Moore--Read state at $\nu{=}1$ (left panel) and fermionic Moore--Read state at $\nu{=}1/2$ (right panel) as a function of wavenumber $q\ell$ ($\ell$ set to unity) for various systems using both the exact and Monte Carlo $3$-density correlators. Both the $\bar{S}_{\rm MC}$ and $\bar{D}^{(3)}_{\rm MC}$ have been computed from $S_{\rm MC}$ and $D^{(3)}_{\rm MC}$ [see Eqs.~\eqref{eq: relation_S_Sbar} and~\eqref{eq: D3_proj_unproj_relation}], respectively, and are regularized before computing the energy gaps. Consequently, GMP gaps for $L{>}L_{\rm cut{-}off}$ are not shown for Monte Carlo data as $\bar{S}_{\rm MC}{=}0$ beyond this cutoff limit. The insets show the density-corrected GMP gaps as a function of $1/N$. The gaps quoted inside the insets are the $L{=}2$ gaps extrapolated to the thermodynamic limit.}
\label{fig: GMP_gap_MC_vs_Exact}
\end{figure*}

\subsection{Triplet amplitudes and the dispersion of the GMP mode}
\label{subsec: results_tripletAmp_GMP_gap}

To compute the triplet amplitudes and GMP dispersions for large systems, it is necessary to truncate the high-angular-momentum contributions from the $3$-density and $2$-density correlators. This is because, unlike the spherical harmonic expansion coefficients $v_L$ of the long-range Coulomb interaction that decay as $v_L{\sim}1/L$~\cite{Simon94a, Dora24} for large $L$, the expansion coefficients $V_{L_1, L_2, L_3}$ of the short-range $3$-body interactions considered here do not decay with increasing $L_i$. This in turn enhances the statistical errors in the projected correlators at large $L_i$, which can lead to substantial errors in the calculated energies. The regularization procedure described in Sec.~\ref{subsec: threeB_correlations_MC_errors} suppresses statistically unreliable high-angular-momentum contributions while retaining those that can be resolved within the MC accuracy. The accuracy of this procedure is assessed by comparing the MC results with exact calculations for smaller systems, as discussed below.

Fig.~\ref{fig: Triplet_amplitudes_MC_vs_Exact} shows the per-particle triplet amplitudes for MR and RR$3$ states as a function of $1/N$. For the hole-conjugate states, we follow the procedure described in Sec.~\ref{subsec: triplet_amplitudes_hole_conj}, with $N^{(h)}{=}2Q{+}1{-}N$ denoting the number of particles in the hole-conjugate state. To reduce finite-size effects, we apply a density correction by rescaling the per-particle triplet amplitudes by $\sqrt{2Q\nu/N}$~\cite{Morf86}, and then extrapolate them to the thermodynamic limit using a linear fit in $1/N$. For MR, the largest system for which we have exact results is $N{=}24~[N^{(h)}{=}22]$ while MC data is available up to $N{=}40~(N^{(h)}{=}38)$. For RR$3$, the largest system accessible to an exact computation is $N{=}30~[N^{(h)}{=}18]$. For RR$3$ states, we show the triplet amplitudes and the GMP gaps computed from only the exact density correlators, as, owing to the symmetrization, their real-space forms are not readily amenable to MC evaluation [see Sec.~\ref{subsec: Background_fqh_states}].

The close agreement between the exact and Monte Carlo results, wherever both are available, provides a nontrivial validation of our projection relation and the regularization procedure. In particular, the agreement between the corresponding thermodynamic extrapolations provides evidence that the MC approach reproduces the triplet amplitudes obtained from exact calculations, while allowing us to extend the analysis to larger systems.

For bosons, starting from $\mathfrak{m}{=}3$, and for fermions, starting from $\mathfrak{m}{=}6$, we find that the MC estimates for triplet amplitudes become increasingly unreliable due to large statistical errors. This deterioration is associated with the relatively large angular-momentum expansion coefficients $V_{L_1, L_2, L_3}$ for these pseudopotential channels, which amplify the statistical uncertainties in the corresponding projected correlators. Thus, we only show MC triplet amplitudes for $\mathfrak{m}$ smaller than these values. In the thermodynamic extrapolation of the MC triplet amplitudes shown in Fig.~\ref{fig: Triplet_amplitudes_MC_vs_Exact}, the linear fit is weighted by the inverse of the variance of each data point so that points with larger uncertainties receive smaller weights in the extrapolation.

Note also that, for the $\nu{=}1/2$ anti-MR state, we show the MC triplet amplitudes only for $\mathfrak{m}{=}3$. Although the MC errors for the anti-MR state are of the same order as those for the $\nu{=}1/2$ MR state, its triplet amplitudes are smaller, which leads to larger fractional errors. In addition, regularizing the correlators introduces a systematic shift that arises from a small subset of values that are being set to zero in our regularization scheme. Together, these effects make the anti-MR triplet amplitudes for $\mathfrak{m}{>}3$ unreliable. This can be remedied by generating more accurate MC correlators or by adopting an improved regularization scheme, which is beyond the scope of the current work.

The triplet amplitudes presented here can be used to compute the corrections to the energies due to LLM. The second-order correction to the energy due to virtual transitions into higher LLs is negative~\cite{Bishara09, Peterson13, Sodemann13} (virtual excursions into higher LLs allow electrons to develop additional correlations that lower their interaction energy). In particular, the effective three-body interaction generated by LLM contributes to the energy through the triplet amplitudes. The fermionic MR state has no amplitude in the $\mathfrak{m}{=}3$ channel, while the aPf has a finite weight in it. Thus, when the LLM correction associated with the shortest-range three-body pseudopotential is considered in isolation, which is negative~\cite{Bishara09, Peterson13, Sodemann13}, it favors the aPf over the MR state at $\nu{=}5/2$. A more detailed computation with several $\mathfrak{m}$ corrections kept continues to favor the aPf~\cite{Rezayi17} in the second LL of GaAs. Experimentally, the FQH effect at $2/5$ has been observed in the second LL of GaAs, but not at $3/5$. Explaining this observation likely requires looking at gaps of the two fractions under the influence of LLM~\cite{Pakrouski16}, or their competition with other phases, which lies beyond the triplet amplitudes of the RR$3$ and anti-RR$3$ states, which are only candidate ground states at these fillings.

%%%%%%%%%%%%%%%% GMP gaps for Gaffnian %%%%%%%%%%%%%%
\begin{figure*}[tbh!]
\includegraphics[width=0.99\columnwidth]{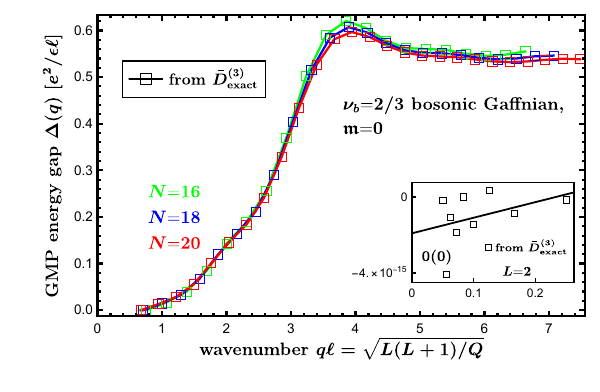}
\includegraphics[width=0.99\columnwidth]{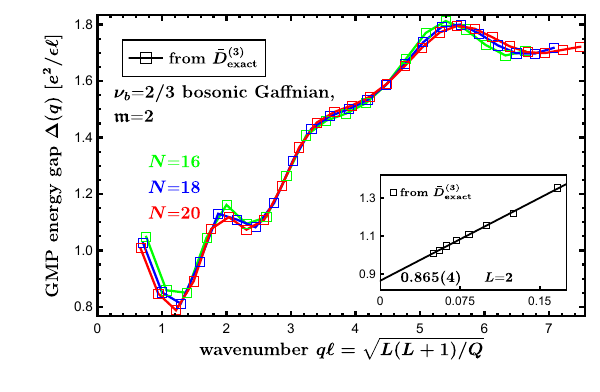}\\
\includegraphics[width=0.99\columnwidth]{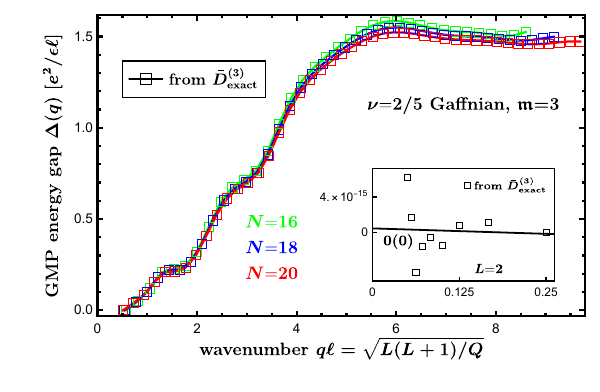}
\includegraphics[width=0.99\columnwidth]{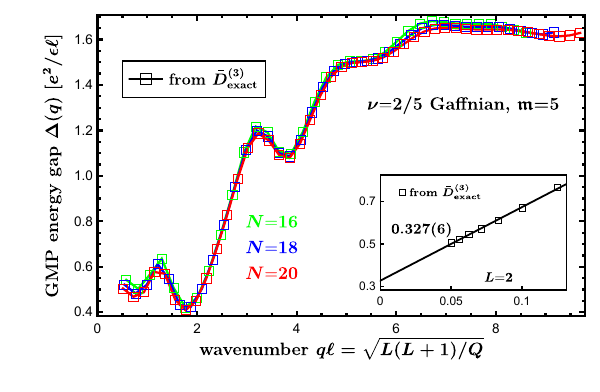}
\caption{Density-corrected dispersion of the Girvin-MacDonald-Platzman density-wave mode [see Eqs.~\eqref{eq: GMP_gap_osc_term} and \eqref{eq: osc_strength_derived}] of the Gaffnian state for short-range three-body interactions in the relative angular momentum $\mathfrak{m}$ as a function of wavenumber $q\ell$ ($\ell$ set to unity) for various systems using the exact $3$-density correlators. The insets show the density-corrected GMP gaps as a function of $1/N$. The gaps quoted inside the insets are the $L{=}2$ gaps extrapolated to the thermodynamic limit.}
\label{fig: GMP_gap_exact_Gaffnian}
\end{figure*}

%%%%%%%%%%%%%%%% GMP gaps for Haffnian %%%%%%%%%%%%%%

\begin{figure*}[tbh!]
\includegraphics[width=0.67\columnwidth]{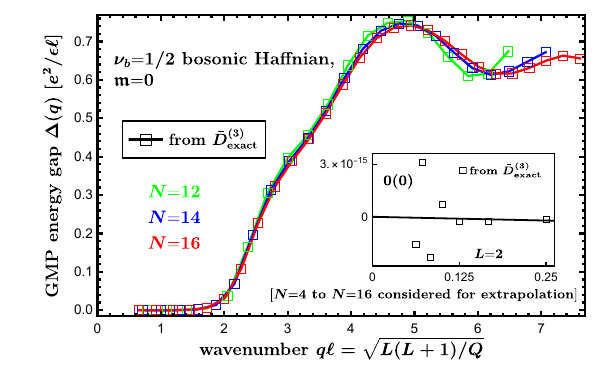}
\includegraphics[width=0.67\columnwidth]{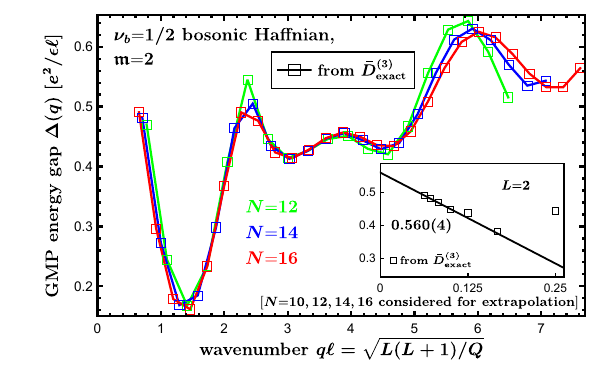}
\includegraphics[width=0.67\columnwidth]{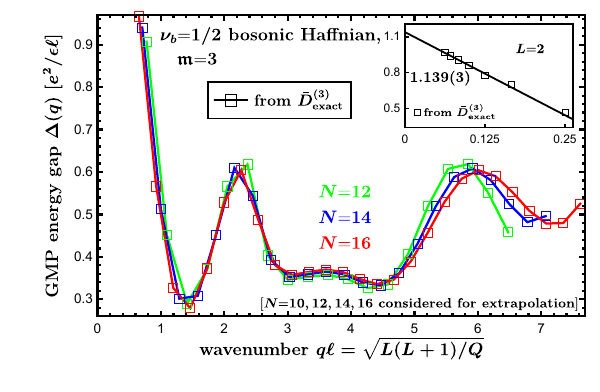}\\
\includegraphics[width=0.67\columnwidth]{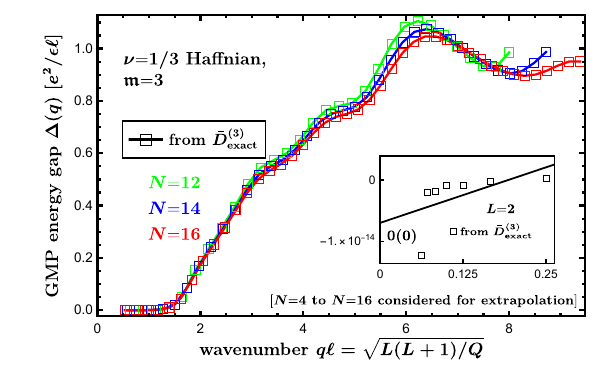}
\includegraphics[width=0.67\columnwidth]{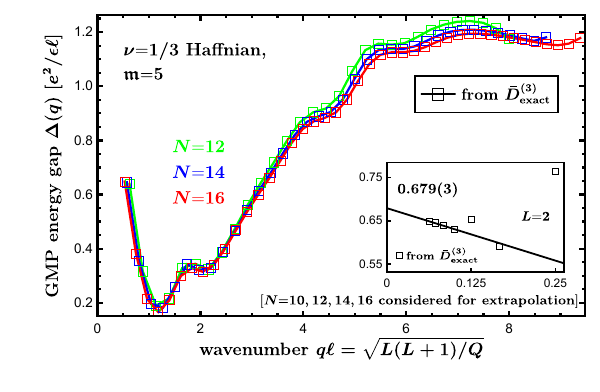}
\includegraphics[width=0.67\columnwidth]{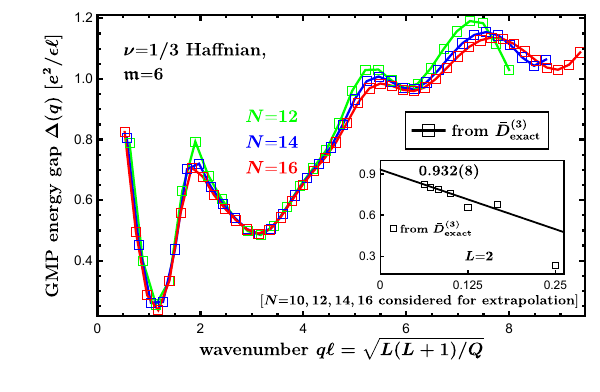}
\caption{Density-corrected dispersion of the Girvin-MacDonald-Platzman density-wave mode [see Eqs.~\eqref{eq: GMP_gap_osc_term} and \eqref{eq: osc_strength_derived}] of the $\nu_{b}{=}1/2$ bosonic (top panels) and $\nu{=}1/3$ fermionic (bottom panels) Haffnian state for various short-range interactions in the relative angular momentum channel $\mathfrak{m}$ of three-particles as a function of wavenumber $q\ell$ ($\ell$ set to unity) for various systems using the exact $3$-density correlators. The insets show the density-corrected GMP gaps as a function of $1/N$. The gaps quoted inside the insets are the $L{=}2$ gaps extrapolated to the thermodynamic limit.}
\label{fig: GMP_gap_exact_Haffnian}
\end{figure*}

Next, we discuss our results on the GMP gaps of the MR states for short-range three-body interactions. As in the case of the triplet amplitudes, we density-correct the GMP gaps by multiplying them by a factor of $\sqrt{2Q\nu/N}$~\cite{Morf86} before extrapolating to the thermodynamic limit. In Fig.~\ref{fig: GMP_gap_MC_vs_Exact}, we show the density-corrected GMP gaps for $\nu_b{=1}$ bosonic and $\nu{=}1/2$ fermionic MR states for only the shortest-range interactions, i.e., $\mathfrak{m}{=}0$ and $\mathfrak{m}{=}3$, respectively. They are plotted as a function of wavenumber $q\ell{=}\sqrt{L(L{+}1)/Q}$~\cite{Anakru25, Dora25} to facilitate a comparison with planar results. In the main plot of Fig.~\ref{fig: GMP_gap_MC_vs_Exact}, GMP gaps computed using $\bar{D}^{(3)}_{\rm exact}$ are shown for the largest system for which we have exact results, $N{=}24$, for the bosonic and fermionic MR states. The excellent agreement between the exact and MC results at small $L$ provides a stringent check of our correlator-based approach. At larger $L$, however, the MC estimates increasingly deviate from the exact results, reflecting the effects of the regularization procedure. Therefore, the MC gaps are quantitatively reliable only up to momenta near the magnetoroton minimum, i.e., the first local minimum of the dispersion as $q$ increases from zero. In the insets, we show the density-corrected GMP gaps at $L{=}2$ as a function of $1/N$ and extrapolate them to the thermodynamic limit. The extrapolated graviton gaps, corresponding to the $L{=}2$ GMP mode, obtained from MC results for the $\nu_b{=1}$ bosonic and $\nu{=}1/2$ fermionic MR states in the thermodynamic limit is $1.69(1)$ and $1.73(4)$, respectively. These values are consistent with the earlier smaller system results of Ref.~\cite{Yang12b}.

Likewise, the density-corrected GMP gaps of the fermionic Gaffnian state at $2/5$ and the bosonic Gaffnian state at $2/3$ are shown in Fig.~\ref{fig: GMP_gap_exact_Gaffnian} for the two lowest three-body relative angular momenta. The largest system for which we have exact results for the Gaffnian is $N{=}20$. As with the RR$3$ wavefunction, the Gaffnian wavefunction in real space, given in Eq.~\eqref{eq: Gf_wf_real_space} does not readily lend itself to a MC evaluation [see Sec.~\ref{subsec: Background_fqh_states}]. Hence, we only show the exact results for it. Previously, numerical exact diagonalization of the model Hamiltonian has suggested that the lowest-lying $L{=}2$ excitation is what goes gapless~\cite{Jolicoeur14}. A natural candidate for this excitation is the $L{=}2$ GMP mode. However, we find that the $L{=}2$ GMP gap vanishes identically for the lowest relative-angular-momentum channel for all systems, but remains finite for the second-lowest channel. This behavior is consistent with the results obtained in the torus geometry for a smaller system of $N{=}10$ particles~\cite{Kang17}.

%%%%%%%%%%%%%%%%%%%% GMP DENSITY PLOT %%%%%%%%%%%%%%%%%%%%%
\begin{figure*}[tbh!]
\includegraphics[width=0.99\columnwidth]{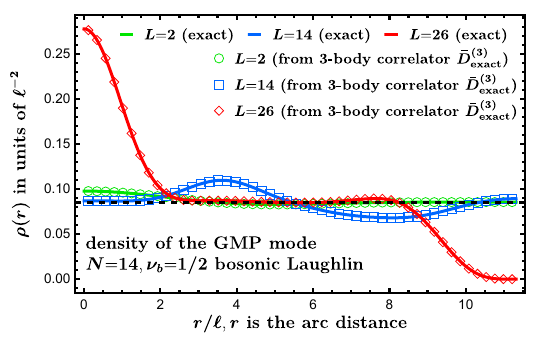}
\includegraphics[width=0.99\columnwidth]{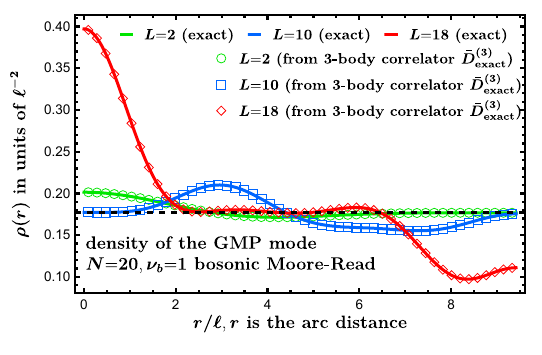} \\
\includegraphics[width=0.99\columnwidth]{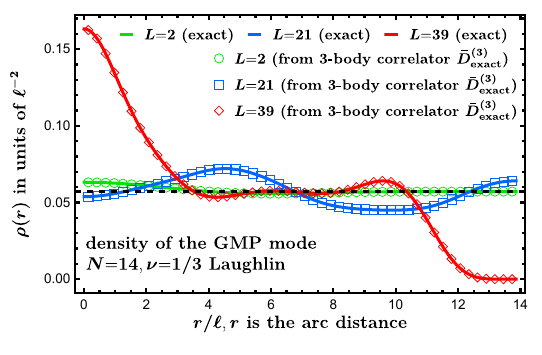}
\includegraphics[width=0.99\columnwidth]{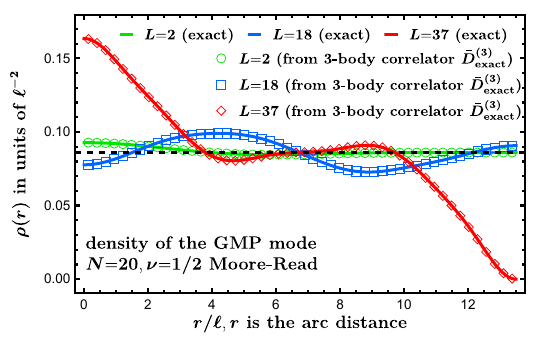}
 \caption{Density of the Girvin-MacDonald-Platzman (GMP) density-wave mode at orbital angular momentum $L$ and azimuthal angular momentum $M{=}{-}L$ calculated using exact three-body correlators $\bar{D}^{(3)}_{\rm exact}$ [defined in Eq.~\eqref{eq: projD3_def}] for some bosonic and fermionic fractional quantum Hall states for $N$ particles as a function of the arc distance (in units of the magnetic length $\ell$) on the sphere. For comparison, the exact densities of the GMP states are also shown. The dashed horizontal lines mark the background uniform ground-state density $\rho_{0}{=}N/(4\pi R^2)$, where $R$ is the sphere radius.}
 \label{fig: GMP_density_exactD3}
\end{figure*}

We can understand this by noting that $\bar{\rho}_{L, M}$ is a rank-$L$ tensor operator, which acting on any triple, changes the total angular momentum by at most $L$, so it changes the $\mathfrak{m}$ by at most $L$. The Gaffnian has no weight below $\mathfrak{m}_{\rm min}$, where $\mathfrak{m}_{\rm min}{=}3$ for bosons, and $\mathfrak{m}_{\rm min}{=}6$ for fermions. Thus, $\bar{\rho}_{L, M}|\Psi\rangle$ has no weight in the $\mathfrak{m}$ channels, where $\mathfrak{m}{<}\mathfrak{m}_{\rm min}{-}2$. Thus, the bosonic and fermionic $L{=}2$ GMP states of the Gaffnian have exact zero-energy for the $V_0^{(3)}$- and $V_3^{(3)}$-only pseudopotential Hamiltonians. The other parent-Hamiltonian channels are not excluded by this selection rule, and their nonzero contributions are confirmed by our numerical results.

The density-corrected GMP gaps for the bosonic Haffnian at $1/2$ and the fermionic Haffnian at $1/3$ [see Eq.~\eqref{eq: Hf_wf_real_space}] are shown in Fig.~\ref{fig: GMP_gap_exact_Haffnian}. The largest systems considered for both the bosonic and fermionic Haffnian states are $N{=}16$. The Haffnian exhibits a similar trend: the $L{=}2$ GMP gap vanishes identically for all systems for the lowest $\mathfrak{m}$ channel, whereas it remains finite for the other two channels. Again, this can be understood by noting that the Haffnian has no weight below $\mathfrak{m}_{\rm min}$, where $\mathfrak{m}_{\rm min}{=}4$ for bosons, and $\mathfrak{m}_{\rm min}{=}7$ for fermions. Thus, the bosonic and fermionic $L{=}2$ GMP states of the Haffnian have exact zero-energy for the $V_0^{(3)}$- and $V_3^{(3)}$-only pseudopotential Hamiltonians. The same argument also shows that the $L{=}3$ GMP state of the Haffnian has zero energy for the lowest $\mathfrak{m}$ channel, as seen in Fig.~\ref{fig: GMP_gap_exact_Haffnian}.

Since the Gaffnian and Haffnian states are zero-energy eigenstates of each of the positive-semidefinite pseudopotential terms entering their respective parent Hamiltonians, the oscillator strength is additive in these terms. The GMP gap for the full parent Hamiltonian is therefore the corresponding positive linear combination of the individual pseudopotential contributions, with a common structure-factor denominator. Consequently, even though the contribution from the lowest $\mathfrak{m}$ channel vanishes, the finite contributions from the remaining channels ensure that the long-wavelength GMP gap remains finite for the full parent Hamiltonian in both states. Thus, the gapless excitation in these states is not the GMP density mode. A related separation between the magnetoroton and the gapless neutral excitation has also been observed numerically in the Haldane--Rezayi spin-singlet state~\cite{Haldane88a, Haldane88b}, which is described by a non-unitary CFT~\cite{Gurarie97a}, where the magnetoroton remains gapped while the ``neutral-fermion" gap closes~\cite{Nguyen23}.

GMP gaps of anti-MR ($\nu{=}1/2$), RR3 ($\nu{=}3/5$), anti-RR3 ($\nu{=}2/5$) and bosonic RR3 ($\nu_b{=}3/2$) trial states, which are \emph{not} the exact eigenstates of three-body Hamiltonians, are shown in Fig.~\ref{fig: GMP_gap_MC_vs_Exact_additional} of the Appendix~\ref{App: supplementary_figures}. Triplet amplitudes and GMP gaps of RR4 states are also shown there in Fig.~\ref{fig: TripletAmp_GMP_gap_exact_RR4}.

\subsection{Real-space densities of the GMP modes}
\label{subsec: results_GMP_density}

%%%%%%%%%%%%%%%%%%%% GMP DENSITY PLOT %%%%%%%%%%%%%%%%%%%%%
\begin{figure*}[tbh!]
\includegraphics[width=0.99\columnwidth]{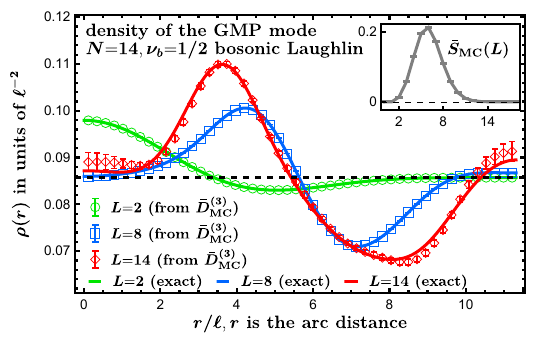}
\includegraphics[width=0.99\columnwidth]{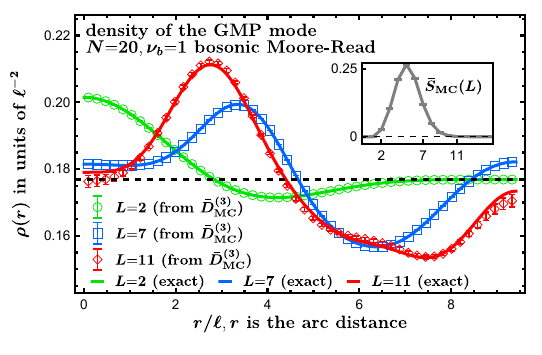}\\
\includegraphics[width=0.99\columnwidth]{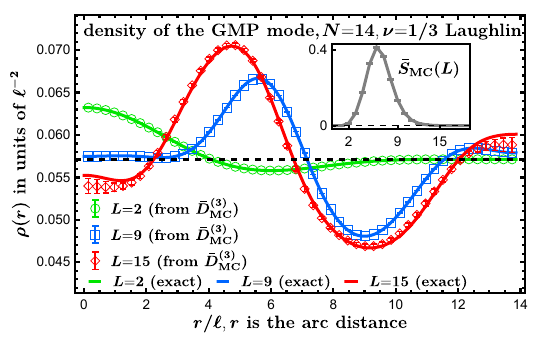}
\includegraphics[width=0.99\columnwidth]{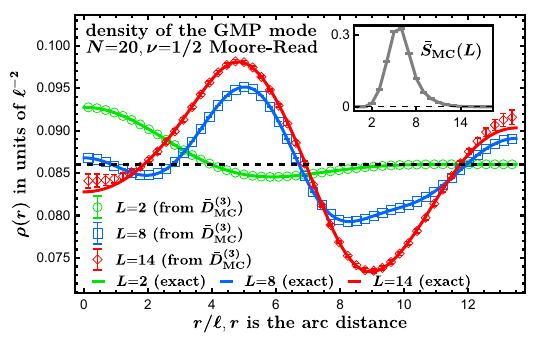}
 \caption{Density of the Girvin-MacDonald-Platzman (GMP) density-wave mode at orbital angular momentum $L$ and azimuthal angular momentum $M{=}{-}L$ calculated using regularized three-body correlators $\bar{D}^{(3)}_{\rm MC}$ [defined in Eq.~\eqref{eq: projD3_def}], which are obtained from $D_{\rm MC}^{(3)}$ [see Eq.~\eqref{eq: D3_proj_unproj_relation}] via Monte Carlo (MC) simulations, for some bosonic and fermionic fractional quantum Hall states for $N$ particles as a function of the arc distance (in units of the magnetic length $\ell$) on the sphere. The error bars are the statistical uncertainty ascertained from the MC calculations. The exact densities of the GMP states, also shown in Fig.~\ref{fig: GMP_density_exactD3}, are presented for comparison. The dashed horizontal lines mark the background uniform ground-state density $\rho_{0}{=}N/(4\pi R^2)$, where $R$ is the sphere radius. Each inset shows the MC projected structure factor $\bar{S}_{\rm MC}(L)$ as a function of $L$ for the system for which the main plot is shown [We have set $\bar{S}_{\rm MC}(L{=}0){=}0$ for ease of visibility.].}
 \label{fig: GMP_density_exactD3_MCD3}
\end{figure*}

In this section, we present results on the densities of GMP modes in the following states: (1) $\nu_b{=}1/2$ bosonic Laughlin, (2) $\nu{=}1/3$ Laughlin, (3) $\nu_b{=}1$ bosonic MR, and (4) $\nu{=}1/2$ MR. The RR$3$ and RR$4$ states are omitted from this analysis, since only the data obtained from exact density correlators in small systems are accessible for these states. Our goal is to demonstrate that for the four states listed above and other states accessible to large-size MC evaluations, the real-space density calculations can be carried out with high accuracy.

Fig.~\ref{fig: GMP_density_exactD3} shows the real-space density of the GMP state obtained from Eq.~\eqref{eq: GMP_density_normalized} using exact density correlators as a function of $r/\ell$, where $r{=}R\theta$ is the arc length, $\theta$ is the polar angle, and $R{=}\sqrt{Q}\ell$ is the radius of the sphere. These are being compared against the densities obtained directly from the GMP states in the Fock space. As expected, these match to machine precision.

The oscillating features seen in the densities of the GMP modes presented in Fig.~\ref{fig: GMP_density_exactD3} arise from the substructure of the constituent (quasi)hole and (quasi)particle, which are not point-like objects, but have a characteristic shape~\cite{Gattu26}. At sufficiently large $L$, as the constituent electron and hole pair in the GMP mode are far separated from each other, we expect that it will result in a peak in the density at the north pole, corresponding to an electron, and a dip at the south pole, corresponding to a hole. In Fig.~\ref{fig: GMP_density_exactD3}, one can observe that this is indeed the case. We re-emphasize that the GMP mode at intermediate and large $L$ does not provide a good description of the actual magnetoroton mode of FQH states.

In Fig.~\ref{fig: GMP_density_exactD3_MCD3}, we compare the GMP state densities computed from the exact and regularized MC density correlators. As $L$ increases, the projected structure factor appearing in the denominator decays towards zero, leading to a strong amplification of the statistical uncertainty in the MC data. Therefore, the MC densities become unreliable beyond a certain value of $L$. To illustrate this, we show the MC projected structure factor as a function of $L$ in the insets of Fig.~\ref{fig: GMP_density_exactD3_MCD3}. Also, note that the errors in the MC densities are the largest at the poles. This is because the overall magnitude of the uncertainty is controlled by $|P_{\tilde{L}}\left(\cos\left(\theta\right)\right)|$, whose value is maximal at the poles. Regularizing the correlators does not improve the situation here since most of the contribution to the density comes from the first few $\tilde{L}$ components [see Eq.~\eqref{eq: GMP_density_normalized}]. The zeroed $\bar{D}^{(3)}_{\rm MC}$, occurring at large $\tilde{L}$ post-regularization, thus has negligible effects on the overall value of the GMP state's density.

%%%%%%%%%%%%%%%%%%%% GMP DENSITY PLOT %%%%%%%%%%%%%%%%%%%%%
\begin{figure*}[tbh!]
\includegraphics[width=0.99\columnwidth]{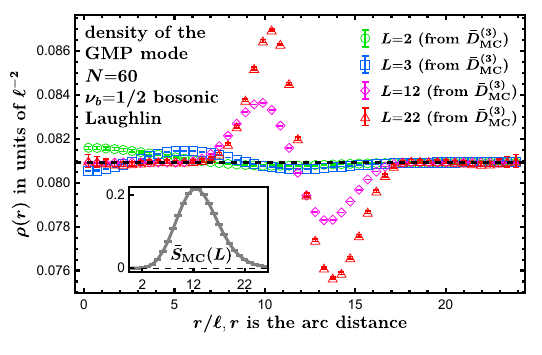}
\includegraphics[width=0.99\columnwidth]{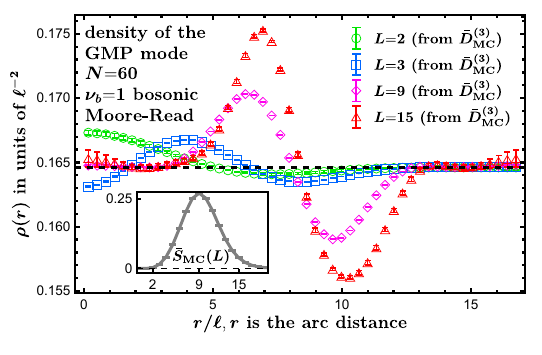} \\
\includegraphics[width=0.99\columnwidth]{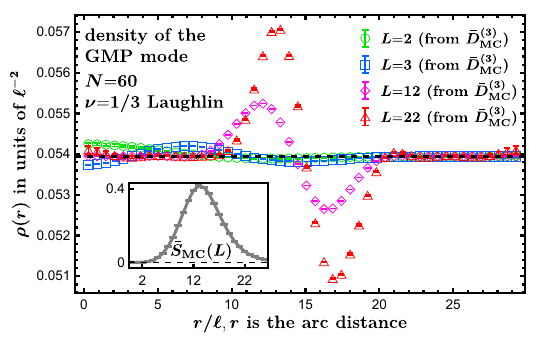}
\includegraphics[width=0.99\columnwidth]{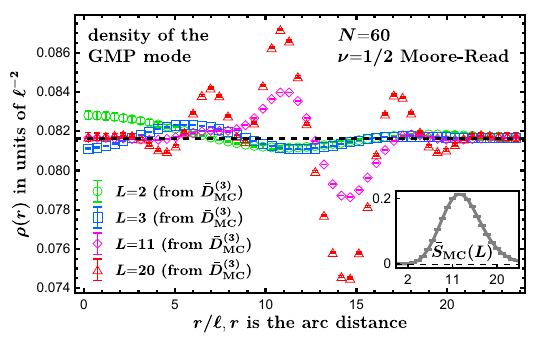}
\caption{Density of the Girvin-MacDonald-Platzman (GMP) density-wave mode at orbital angular momentum $L$ and azimuthal angular momentum $M{=}{-}L$ calculated using regularized three-body correlators $\bar{D}^{(3)}_{\rm MC}$ [defined in Eq.~\eqref{eq: projD3_def}], which are obtained from $D_{\rm MC}^{(3)}$ [see Eq.~\eqref{eq: D3_proj_unproj_relation}] via Monte Carlo (MC) simulations, for some bosonic and fermionic fractional quantum Hall states for $N{=}60$ particles as a function of the arc distance (in units of the magnetic length $\ell$) on the sphere. The error bars are the statistical uncertainty ascertained from the MC calculations. The dashed horizontal lines mark the background uniform ground-state density $\rho_{0}{=}N/(4\pi R^2)$, where $R$ is the sphere radius. Each inset shows the MC projected structure factor $\bar{S}_{\rm MC}(L)$ as a function of $L$ for the system for which the main plot is shown (We have set $\bar{S}_{\rm MC}(L{=}0){=}0$ for ease of visibility).}
 \label{fig: GMP_density_MCD3}
\end{figure*}

In Fig.~\ref{fig: GMP_density_MCD3}, we show the GMP state densities computed from the MC correlators for system size $N{=}60$ for each state. Insets show the MC LLL-projected structure factor against $L$. Each of the curves follows the sum rule given in Eq.~\eqref{eq: sum_rule_GMP_density} within error bars. Generically, the GMP mode of the MR states is more spread out than those of the Laughlin states.

Recent studies~\cite{Pu24, Balram24, Dora24} show that the GMP wavefunction at $L{=}2,3$ matches the corresponding composite-fermion exciton (CFE)~\cite{Kamilla96b, Jain07} wavefunction for Laughlin states. Thus, we can compare the GMP densities at these angular momenta with the CFE states, which we can obtain for large systems via the Jain-Kamilla projection method~\cite{Jain97, Jain07}. These comparisons are shown in Appendix~\ref{App: equivalence_JK_direct_CFE}, in particular in Fig.~\ref{fig: GMP_density_MCD3_CFE}, and support the identification of the $L{=}2,3$ GMP wavefunctions with the corresponding CFE wavefunctions for Laughlin states.

%%%%%%%%%%%%%%%%%%%%%%%%%%%%%%%%%%%%%%%%%%%%%%%%%%%%%%%%
\section{Discussion}
\label{sec: Discussion}

In summary, we introduced and studied the three-body density correlators on the Haldane sphere. We derived an exact relation between their unprojected and LLL-projected forms. For many trial FQH states, including the Laughlin and Moore--Read states, the unprojected correlators can be evaluated for large systems using MC simulations. The exact projection relation then allows us to obtain the corresponding LLL-projected correlators, from which we derive expressions for triplet amplitudes, the GMP gaps for three-body Hamiltonians, and the real-space densities of the GMP modes. We evaluated these quantities using exact Fock-space calculations for small systems and MC simulations for larger systems. The agreement between the two approaches, wherever both are available, provides a validation of our correlator-based framework. We have also investigated whether the long-wavelength GMP excitation becomes gapless in the Gaffnian and Haffnian states by studying the $L{=}2$ mode. Our numerical results show that the GMP dispersions remain nonzero throughout the momentum range considered for the full parent Hamiltonians of both states. In particular, the long-wavelength $L{=}2$ gaps remain finite in the thermodynamic limit. Thus, the gapless excitation in these states is not the GMP density mode. Identifying the actual lowest-lying neutral excitation remains an open question.

Several interesting directions remain to be explored. A natural extension would be to apply our three-body framework to multicomponent systems, such as spinful or bilayer FQH fluids, which require spin- or pseudospin-density operators~\cite{Rasolt85, Rasolt86, Liu20, Dora25, Kundu26} and their corresponding commutation relations. Another worthwhile direction would be to extend the framework to relative-angular-momentum sectors in which multiple independent three-particle states share the same relative angular momentum $\mathfrak{m}$; such instances first appear at $\mathfrak{m}{=}6$  for bosons and $\mathfrak{m}{=}9$ for fermions. Furthermore, our framework could be extended to four- and higher-body interactions, which are relevant for trial states such as RR$k$ with $k{>}2$. We note that recently, a way to probe three-body correlations in quantum Hall fluids experimentally has been proposed~\cite{Das26}. Finally, the methodology developed here may also be adapted to other systems outside the FQH regime where three-body density correlations play a useful role.

\textbf{\textit{Data availability.}} All data used in this study are publicly available in the linked \href{https://github.com/AbhijeetPatel19/three_body_correlators_FQHE_Patel_Dora_Balram}{GitHub repository}.

\begin{acknowledgments}
We acknowledge useful discussions with Byungmin Kang, G J Sreejith, Jainendra K. Jain, Joel Moore, and Steven H. Simon. The work was made possible by financial support from the Anusandhan National Research Foundation (ANRF) of the Department of Science and Technology (DST) via the Mathematical Research Impact Centric Support (MATRICS) Grant No. MTR/2023/000002 and the Advanced Research Grant No. ANRF/ARG/2025/000562/PS. Computational portions of this research work were conducted using the Nandadevi and Kamet supercomputers maintained and supported by the Institute of Mathematical Sciences' High-Performance Computing Center. This research was supported in part by the International Centre for Theoretical Sciences (ICTS) for participation in the discussion meeting - Quantum Many-Body Physics in the Age of Quantum Information (code: 38/2024-11-DM153-QMBQI). Some numerical calculations were performed using the DiagHam package~\cite{diagham}, for which we are grateful to its authors. The code for the numerics was developed with assistance from AI tools Claude and ChatGPT; it was fully reviewed, tested, and verified by the authors.
\end{acknowledgments}
%%%%%%%%%%%%%%%%%%%%%%%%%%%%%%%%%%%%%%%%%%%%%%%%%%%%%%%%
\appendix

\section{Relation between projected and unprojected $3$-density correlators}
\label{App: relation_proj_unproj_D3}

In this appendix, we derive the relation between $3$-density correlators $\bar{D}^{{(3)}}$ and $D^{(3)}$. We begin by noting that the expectation value of a normal-ordered operator in a LLL-projected state remains the same regardless of whether the operator is itself projected onto the LLL or not. Thus, if $|\Psi_\nu\rangle$ is a LLL-projected ground state, then $\langle {\colon}\bar\rho(\bm\Omega_1)\bar\rho(\bm\Omega_2)\bar\rho(\bm\Omega_3){\colon}\rangle_{\Psi_\nu}{=}\langle {\colon}\rho(\bm\Omega_1)\rho(\bm\Omega_2)\rho(\bm\Omega_3){\colon}\rangle_{\Psi_\nu}$, where the unprojected density operator $\rho(\bm\Omega){=}\left[\Psi(\bm\Omega)\right]^\dagger \Psi(\bm\Omega)$ and the LLL-projected density operator $\bar\rho(\bm\Omega){=}\left[\bar\Psi(\bm\Omega)\right]^\dagger \bar\Psi(\bm\Omega)$ in the second quantization language. Here, the real-space field operator $\left[\Psi(\bm\Omega)\right]^\dagger$ creates a particle at position $\bm\Omega$. Hereafter, in this section, we drop the subscript $\Psi_\nu$ from the expectation values for simplicity.

The operators $\left[\Psi(\bm\Omega)\right]^\dagger$ and $\Psi(\bm\Omega)$ can be expanded using the completeness of LL eigenstates as
\begin{align}
\label{eq: unprojeced_creation_operator}
    \left[\Psi(\bm\Omega)\right]^\dagger &= \sum_{l,m}\left[Y^Q_{l,m}(\bm\Omega)\right]^*~\left[\chi_{l,m}\right]^\dagger, \\ 
    \Psi(\bm\Omega) &= \sum_{l,m}Y^Q_{l,m}(\bm\Omega)~\chi_{l,m},
    \label{eq: psi_expansion_in_chi}
\end{align}
where $\left[\chi_{l,m}\right]^\dagger$ and $\chi_{l,m}$ are the single-particle LL creation and annihilation operators, respectively. We remind the reader that $l$ runs from $Q$ to $\infty$ while $m$ runs from $-l$ to $l$; both in integer steps. Using the usual bosonic (fermionic) commutation (anti-commutation) algebra of these single-particle operators, we see that the real-space field operators also obey a closed algebra:
\begin{align}
\label{eq: psi_commutation_relation}    \left[\Psi(\bm\Omega),\Psi(\bm{\Omega'})^\dagger\right]_{\pm}=\delta(\bm{\Omega}-\bm{\Omega'}).
\end{align}
The sign $+(-)$ outside the brackets refers to the anticommutator (commutator). The LLL-projected counterparts of the above operators $\left[\Psi(\bm\Omega)\right]^\dagger$, $\Psi(\bm\Omega)$ are obtained by restricting the summation to $l{=}Q$ [see Eqs.~\eqref{eq: unprojeced_creation_operator} and~\eqref{eq: psi_expansion_in_chi}], resulting in a different closed algebra that they obey:
\begin{align}
\label{eq: psibar_commutation_relation}    \left[\bar\Psi(\bm\Omega),\bar\Psi(\bm{\Omega'})^\dagger\right]_{\pm}=\sum_{m}\left[Y^Q_{Q,m}(\bm{\Omega'})\right]^*Y^Q_{Q,m}(\bm\Omega).
\end{align}
Using Eq.~\eqref{eq: psi_commutation_relation}, we expand the normal-ordered product of three unprojected density operators and rewrite it in terms of the bare product:
\begin{align}
\label{eq: normal_to_bare_unproj}
    \nonumber &\colon\rho(\bm{\Omega}_1)\rho(\bm{\Omega}_2)\rho(\bm{\Omega}_3)\colon \\ &= \nonumber
    \Psi(\bm\Omega_1)^\dagger \Psi(\bm\Omega_2)^\dagger \Psi(\bm\Omega_3)^\dagger \Psi(\bm\Omega_3) \Psi(\bm\Omega_2) \Psi(\bm\Omega_1) \\ &= \nonumber\Bigl[\rho(\bm{\Omega}_1) \rho(\bm{\Omega}_2) \rho(\bm{\Omega}_3) -\Psi(\bm\Omega_1)^\dagger \Psi(\bm\Omega_3) \rho(\bm{\Omega}_2) \delta(\bm{\Omega}_{31}) \\ \nonumber & ~~{-}\Psi(\bm\Omega_2)^\dagger \Psi(\bm\Omega_3)\rho(\bm{\Omega}_1) \delta(\bm{\Omega}_{23}) {-} \Psi(\bm\Omega_1)^\dagger \Psi(\bm\Omega_2)\rho(\bm{\Omega}_3)
    \delta(\bm{\Omega}_{12}) \\ & ~~{+}\left(\Psi(\bm\Omega_1)^\dagger \Psi(\bm\Omega_2) {+} \Psi(\bm\Omega_2)^\dagger \Psi(\bm\Omega_1)\right)
    \delta(\bm{\Omega}_{23})\delta(\bm{\Omega}_{31})\Bigr],
    \end{align}
where we have written $\bm\Omega_{ij}{=}\bm\Omega_i-\bm\Omega_j$ for simplicity. Similarly, using Eq.~\eqref{eq: psibar_commutation_relation}, we write the normal-ordered product of three LLL-projected density operators in terms of the bare product:
\begin{align}
\label{eq: normal_to_bare_proj}
    \nonumber &\colon\bar\rho(\bm{\Omega}_1)\bar\rho(\bm{\Omega}_2)\bar\rho(\bm{\Omega}_3)\colon\\
    &= \nonumber
    \bar\Psi(\bm\Omega_1)^\dagger \bar\Psi(\bm\Omega_2)^\dagger \bar\Psi(\bm\Omega_3)^\dagger \bar\Psi(\bm\Omega_3) \bar\Psi(\bm\Omega_2) \bar\Psi(\bm\Omega_1) \\
    &= \nonumber
    \Bigg[ \bar\rho(\bm{\Omega}_1) \bar\rho(\bm{\Omega}_2) \bar\rho(\bm{\Omega}_3) \\ \nonumber &\quad - \bar\Psi(\bm\Omega_1)^\dagger \bar\Psi(\bm\Omega_3) \bar\rho(\bm{\Omega}_2) \sum_{m} \left[Y^{Q}_{m}(\bm\Omega_3)\right]^* Y^Q_{m}(\bm\Omega_1) \\ &\quad \nonumber
    -\bar\Psi(\bm\Omega_2)^\dagger \bar\Psi(\bm\Omega_3) \bar\rho(\bm{\Omega}_1) \sum_{m} \left[Y^{Q}_{m}(\bm\Omega_3)\right]^* Y^Q_{m}(\bm\Omega_2) \\ &\quad \nonumber
    -\bar\Psi(\bm\Omega_1)^\dagger \bar\Psi(\bm\Omega_2) \bar\rho(\bm{\Omega}_3) \sum_{m} \left[Y^{Q}_{m}(\bm\Omega_2)\right]^* Y^Q_{m}(\bm\Omega_1) \\ \nonumber
    & \quad + \bigg(\bar\Psi(\bm\Omega_1)^\dagger \bar\Psi(\bm\Omega_2)\sum_{m} \left[Y^{Q}_{m}(\bm\Omega_3)\right]^* Y^Q_{m}(\bm\Omega_1)\\ & \quad \times \sum_{m^\prime} \left[Y^{Q}_{m^\prime}(\bm\Omega_2)\right]^* Y^Q_{m^\prime}(\bm\Omega_3) + \text{h.c.}\bigg) \Bigg],
    \end{align}
where h.c. is the abbreviation for the Hermitian conjugate of the associated term in round brackets. We have written $Y^Q_{Q,m} {=} Y^Q_m$ for brevity. Dummy indices in all the sums of the above equation run from ${-}Q$ to $Q$.

Next, we write Eqs.~\eqref{eq: normal_to_bare_unproj} and~\eqref{eq: normal_to_bare_proj} in the angular momentum space by applying the integral operator
\begin{align}
    \hat{\mathcal{I}}=\int d\bm{\Omega_1}d\bm{\Omega_2}d\bm{\Omega_3}~Y_{L_1,M_1}(\bm\Omega_1)Y_{L_2,M_2}(\bm\Omega_2)Y_{L_3,M_3}(\bm\Omega_3)
\end{align}
to both. It is easy to see that, for a rotationally invariant state $|\Psi_\nu\rangle$, the density correlator $D^{(3)}$ [see Eq.~\eqref{eq: unprojD3_def}] follows from the expectation value of the bare product of angular momentum-space density operators: one applies $\hat{\mathcal{I}}$ to $\langle \rho(\bm\Omega_1)\rho(\bm\Omega_2)\rho(\bm\Omega_3)\rangle$, multiplies by Wigner-$3j$ symbol $\{(L_1, M_1),(L_2, M_2),(L_3, M_3)\}$, and sums over all $M_i$.The same procedure yields the LLL-projected correlator $\bar{D}^{(3)}$ from the expectation value of the product of projected density operators, $\langle\bar\rho(\bm\Omega_1)\bar\rho(\bm\Omega_2)\bar\rho(\bm\Omega_3)\rangle$. 

Let us first apply the aforementioned operations to each of the three dissimilar terms on the right-hand side of Eq.~\eqref{eq: normal_to_bare_unproj}:
\begin{align}
\label{eq: unproj_product_simplification_1}
\nonumber
    &\sum_{M_i}\left(\begin{array}{ccc} L_1 & L_2 & L_3 \\ M_1 & M_2 & M_3\end{array} \right) \langle\hat{\mathcal{I}}\left[ \rho(\bm\Omega_1)\rho(\bm\Omega_2)\rho(\bm\Omega_3) \right]\rangle \\ & = \frac{N^2}{\left(\sqrt{4\pi}\right)^3} D^{(3)}(L_1,L_2,L_3),\\
\label{eq: unproj_product_simplification_2}
    \nonumber
    &\sum_{M_i}\left(\begin{array}{ccc} L_1 & L_2 & L_3 \\ M_1 & M_2 & M_3\end{array} \right) \langle\hat{\mathcal{I}}\left[ \Psi(\bm\Omega_1)^\dagger \Psi(\bm\Omega_3) \rho(\bm{\Omega}_2) \delta(\bm{\Omega}_{31}) \right]\rangle \\ \nonumber & {=} \sum_{M_i} \left(\begin{array}{ccc} L_1 & L_2 & L_3 \\ M_1 & M_2 & M_3\end{array} \right) \langle \rho_{L_2,M_2}^\dagger \rho_{L_2,M_2}\rangle {\int} d\bm{\Omega}\prod_{j=1}^3 Y_{L_j,M_j}(\bm\Omega) \\ &{=} \frac{N}{\left(\sqrt{4\pi}\right)^3} S(L_2) \left(\begin{array}{ccc} L_1 & L_2 & L_3 \\ 0 & 0 & 0\end{array} \right) \prod_j\sqrt{(2L_j+1)},
\end{align}
and
\begin{align}
\label{eq: unproj_product_simplification_3}
    \nonumber & \sum_{M_i}\left(\begin{array}{ccc} L_1 & L_2 & L_3 \\ M_1 & M_2 & M_3\end{array} \right) \langle\hat{\mathcal{I}}\left[ \Psi(\bm\Omega_1)^\dagger \Psi(\bm\Omega_2) \delta(\bm{\Omega}_{23}) \delta(\bm{\Omega}_{31}) \right]\rangle \\ &= \frac{N}{\left(\sqrt{4\pi}\right)^3}\left(\begin{array}{ccc} L_1 & L_2 & L_3 \\ 0 & 0 & 0\end{array} \right) \prod_j\sqrt{(2L_j+1)}.
\end{align}
The remaining terms in the equation simplify similarly. Below, we outline the steps leading to Eqs.~\eqref{eq: unproj_product_simplification_1}--\eqref{eq: unproj_product_simplification_3}. To obtain Eq.~\eqref{eq: unproj_product_simplification_1}, we used $\rho_{L,M}{=}\int d\bm\Omega~Y_{L,M}(\bm\Omega) \rho(\bm\Omega)$ and the definition of $3$-density correlator from Eq.~\eqref{eq: unprojD3_def}. To obtain Eq.~\eqref{eq: unproj_product_simplification_2}, we used $\langle\rho_{L,M}^\dagger\rho_{L',M'}\rangle{=}\delta_{L,L'}\delta_{M,M'}\langle\rho_{L,M}^\dagger\rho_{L,M}\rangle$, definition of the structure factor from Eq.~\eqref{eq: definition_S}, the value of the Gaunt integral:
\begin{align}
\label{eq: Gaunt_int}
    \nonumber &\int d\bm\Omega~Y_{L_1,M_1}(\bm\Omega)Y_{L_2,M_2}(\bm\Omega)Y_{L_3,M_3}(\bm\Omega) \\ & = \frac{1}{\sqrt{4\pi}}\prod_j\sqrt{(2L_j+1)} \left(\begin{array}{ccc} L_1 & L_2 & L_3 \\ 0 & 0 & 0\end{array} \right)\left(\begin{array}{ccc} L_1 & L_2 & L_3 \\ M_1 & M_2 & M_3\end{array} \right),
\end{align}
and that the sum $\sum_{M_i}\{(L_1,M_1),(L_2,M_2)(L_3,M_3)\}^2{=}1$. Finally, to arrive at Eq.~\eqref{eq: unproj_product_simplification_3}, we again used the value of the Gaunt integral, the sum over $M_i$ of the square of the Wigner-$3j$ symbol being unity, and the fact that for a rotationally invariant ($L=0$) state in the LLL, the expectation value of the unprojected density operator is
\begin{align}
\label{eq: exp_rho_exp_rhobar}
    &\langle\rho(\bm\Omega)\rangle = \sum_{l,m}\sum_{l^\prime,m^\prime}\left[Y^Q_{l,m}(\bm\Omega)\right]^*Y^Q_{l^\prime,m^\prime}(\bm\Omega)\,\langle\chi_{l,m}^\dagger\chi_{l^\prime,m^\prime}\rangle \nonumber\\ \nonumber
    & =\sum_{m,m^\prime}\left[Y^Q_{m}(\bm\Omega)\right]^*Y^Q_{m^\prime}(\bm\Omega)\,\langle\chi_{m}^\dagger\chi_{m^\prime}\rangle = \langle\bar{\rho}(\bm\Omega)\rangle \\ & =\bar\nu\sum_{m=-Q}^{Q} \left|Y^Q_{m}(\bm\Omega)\right|^2=\frac{N}{4\pi}.
\end{align}
In the second step, only the $l{=}l^\prime{=}Q$ terms survive, because $\chi_{l',m'}$ with $l^\prime{>}Q$ annihilates the LLL state. Thus,  $\langle\rho(\bm\Omega)\rangle{=}\langle\bar\rho(\bm\Omega)\rangle$. In the third step, we used $\langle\chi_{m}^\dagger\chi_{m^\prime}\rangle{=}\bar\nu\,\delta_{m,m^\prime}$, which follows from rotational invariance, with $\bar\nu{=}N/(2Q+1)$ the average occupancy of an LLL orbital, and $\sum_m|Y^Q_m(\bm\Omega)|^2{=}(2Q{+}1)/(4\pi)$.

Next, we similarly evaluate the equations for the product of LLL-projected density operators given in Eq.~\eqref{eq: normal_to_bare_proj} after applying the same operations as in the above case of Eq.~\eqref{eq: normal_to_bare_unproj}. The three dissimilar terms result in:
\begin{align}
\label{eq: proj_product_simplification_1}
\nonumber
    &\sum_{M_i}\left(\begin{array}{ccc} L_1 & L_2 & L_3 \\ M_1 & M_2 & M_3\end{array} \right) \langle\hat{\mathcal{I}}\left[ \bar\rho(\bm\Omega_1)\bar\rho(\bm\Omega_2)\bar\rho(\bm\Omega_3) \right]\rangle \\ & = \frac{N^2}{\left(\sqrt{4\pi}\right)^3} \bar{D}^{(3)}(L_1,L_2,L_3),\\
\label{eq: proj_product_simplification_2}
    \nonumber
    &\sum_{M_i}\left(\begin{array}{ccc} L_1 & L_2 & L_3 \\ M_1 & M_2 & M_3\end{array} \right) \langle\hat{\mathcal{I}}\bigg[ \bar\Psi(\bm\Omega_1)^\dagger \bar\Psi(\bm\Omega_3) \bar\rho(\bm{\Omega}_2) \\ \nonumber & \quad \times\sum_m \left[Y^Q_{m}(\bm\Omega_3)\right]^*Y^Q_m(\bm\Omega_1)  \bigg]\rangle \\ \nonumber & = \sum_{M_i} \left(\begin{array}{ccc} L_1 & L_2 & L_3 \\ M_1 & M_2 & M_3\end{array} \right) \sum_m \bar{\rho}(L_1,M_1,m)\bar{\rho}(L_3,M_3,m{-}M_3)\\ \nonumber &\quad \times\langle \chi^\dagger_{m+M_1} \chi_{m{-}M_3} \bar{\rho}_{L_2,M_2}\rangle \\ &= \frac{N}{4\pi} \left\{ \begin{array}{ccc} L_1 & L_2 & L_3 \\ Q & Q & Q\end{array} \right\}\frac{\mathcal{F}(L_1)\mathcal{F}(L_3)}{\mathcal{F}(L_2)}(2L_2+1)\bar{S}(L_2),
\end{align}
and
\begin{align}
\label{eq: proj_product_simplification_3}
    \nonumber &\sum_{M_i}\left(\begin{array}{ccc} L_1 & L_2 & L_3 \\ M_1 & M_2 & M_3\end{array} \right) \langle\hat{\mathcal{I}}\bigg[ \bar\Psi(\bm\Omega_1)^\dagger \bar\Psi(\bm\Omega_2) \\ \nonumber & \times \sum_{m} \left[Y^Q_{m}(\bm\Omega_3)\right]^* Y^Q_{m}(\bm\Omega_1) \sum_{m^\prime} \left[Y^Q_{m^\prime}(\bm\Omega_2)\right]^* Y^Q_{m^\prime}(\bm\Omega_3)  \bigg]\rangle \\ \nonumber&= \sum_{M_i}\left(\begin{array}{ccc} L_1 & L_2 & L_3 \\ M_1 & M_2 & M_3\end{array} \right) \sum_m \bar\rho(L_1,M_1,m{+}M_3) \\ \nonumber & \times \bar\rho(L_2,M_2,m{-}M_2) \bar\rho(L_3,M_3,m) \langle \chi^\dagger_{m{-}M_2}\chi_{m{-}M_2} \rangle \\ &= \frac{N}{(2Q+1)} \left\{ \begin{array}{ccc} L_1 & L_2 & L_3 \\ Q & Q & Q\end{array} \right\} \prod_{i=1}^3 \mathcal{F}(L_i).
\end{align}
Here, $\mathcal{F}(K)$ is the LLL form factor given in Eq.~\eqref{eq: form_factor} and we have defined
\begin{align}
\label{eq: rhobar_L_M_m}
    \nonumber &\bar{\rho}(L,M,m) = \int d\bm\Omega~Y_{L,M}(\bm\Omega) Y^Q_{Q,m}(\bm\Omega)[Y^Q_{Q,m+M}(\bm\Omega)]^* \\
    &= (-1)^{L+m+M-Q} \mathcal{F}(L) \left( \begin{array}{ccc} Q & Q & L \\ -m-M & m & M\end{array}\right).
\end{align}
Note that the other three terms in Eq.~\eqref{eq: normal_to_bare_proj} simplify similarly except with an overall factor $(-1)^{L_1{+}L_2{+}L_3}$ in them. This is because of our choice of ordering density operators in that equation. 

We see that Eq.~\eqref{eq: proj_product_simplification_1} is straightforward to obtain, as in the unprojected case. Obtaining Eq.~\eqref{eq: proj_product_simplification_2} requires the following steps. First, we expand $\bar\Psi(\bm\Omega)$ and $\left[\bar\Psi(\bm\Omega)\right]^\dagger$ in single-particle operators. Now we note that the integrals left over for each element $d\bm\Omega$ are zero unless they are of the form given in Eq.~\eqref{eq: rhobar_L_M_m}. This collapses the sums over single-particle operators. Next, we write $\chi_{m+M_1}^\dagger\chi_{m+M_1+M_2}$ ($M_1{+}M_2{=}-M_3$) in terms of $\bar\rho_{L,M}$ by inverting the following equation~\cite{Dora25}:
\begin{equation}
\label{eq: rhobar_L_M_expansion_chi}
    \bar\rho_{L,M} = \sum_m \bar \rho(L,M,m) \chi^\dagger_{M+m}\chi_{m}.
\end{equation}
This can be achieved by using the orthogonality identity of Wigner-$3j$ symbols
\begin{equation}
    \sum_L (2L{+}1)\left( \begin{array}{ccc} Q & Q & L \\ m_1 & m_2 & M\end{array}\right)\left( \begin{array}{ccc} Q & Q & L \\ m_1^\prime & m_2^\prime & M\end{array}\right){=}\delta_{m_1,m_1^\prime}\delta_{m_2,m_2^\prime}.
\end{equation}
The resulting inversion relation is
\begin{align}
\label{eq: inv_rhobar_L_M_expansion_chi}
    \nonumber
    & \sum_{L=|M|}^{2Q} \bar\rho_{L,M} (-1)^{L+M+Q-m^\prime}\frac{(2L{+}1)}{\mathcal{F}(L)} \left( \begin{array}{ccc} Q & Q & L \\ {-}m^\prime{-}M & m^\prime & M \end{array}\right) \\ & = \chi^\dagger_{M+m^\prime} \chi_{m^\prime}.
\end{align}
The final expression in Eq.~\eqref{eq: proj_product_simplification_2} follows from the identity
\begin{align}
\label{eq: three_3j_to_6j}
    \nonumber&\sum_m (-1)^{L_1+L+L_3+m-Q-M_2}
    \left(\begin{array}{ccc} Q & Q & L_1\\ -m-M_1 & m & M_1\end{array}\right)\\ \nonumber & \times
    \left(\begin{array}{ccc} Q & Q & L_3\\ -m & m-M_3 & M_3\end{array}\right)
    \left(\begin{array}{ccc} Q & Q & L\\ -m-M_1 & m-M_3 & -M_2\end{array}\right)\\ & = \left\{\begin{array}{ccc} L_1 & L & L_3\\ Q & Q & Q\end{array}\right\}\left(\begin{array}{ccc} L_1 & L & L_3\\ M_1 & M_2 & M_3\end{array}\right),
    \end{align}
and that
\begin{equation}
    \sum_{M_1,M_3} \left(\begin{array}{ccc} L_1 & L & L_3\\ M_1 & M_2 & M_3\end{array}\right)\left(\begin{array}{ccc} L_1 & L_2 & L_3\\ M_1 & M_2 & M_3\end{array}\right)=\frac{\delta_{L,L_2}}{2L_2+1}.
\end{equation}

To obtain Eq.~\eqref{eq: proj_product_simplification_3}, we first expand $\bar\Psi(\bm\Omega)$ and $\left[\bar\Psi(\bm\Omega)\right]^\dagger$ in single-particle operators. The remaining integrals over each $d\bm\Omega$ are again non-zero if and only if they have the form given in Eq.~\eqref{eq: rhobar_L_M_m}. This fixes three of the summation variables. Then use $\langle \chi^\dagger_{m{-}M_2}\chi_{m{-}M_2} \rangle{=}N/(2Q{+}1)$. The remaining sums over $m$ and $M_i$ have four Wigner-$3j$ symbols which again reduce to a Wigner-$6j$ symbol using the relation in Eq.~\eqref{eq: three_3j_to_6j}.

Let us summarize the above results:
\begin{align}
\nonumber
    \label{eq: appendix1_result_unproj}
    & \text{(a)}~ \sum_{M_i}\left(\begin{array}{ccc} L_1 & L_2 & L_3 \\ M_1 & M_2 & M_3\end{array} \right) \langle\hat{\mathcal{I}}\left[ \colon\rho(\bm\Omega_1)\rho(\bm\Omega_2)\rho(\bm\Omega_3) \colon \right]\rangle \\ \nonumber &= \frac{N}{\left(\sqrt{4\pi}\right)^3}\Bigg[ND^{(3)}(L_1,L_2,L_3)+ \left(\begin{array}{ccc} L_1 & L_2 & L_3 \\ 0 & 0 & 0\end{array} \right)\\ &\times \bigg(\prod_{j=1}^3 \sqrt{(2L_j+1)}\bigg)\bigg(2-\sum_{j}S(L_j)\bigg) \Bigg], 
    \\ \label{eq: appendix1_result_proj} \nonumber & \text{(b)}~ \sum_{M_i}\left(\begin{array}{ccc} L_1 & L_2 & L_3 \\ M_1 & M_2 & M_3\end{array} \right) \langle\hat{\mathcal{I}}\left[ \colon \bar\rho(\bm\Omega_1) \bar\rho(\bm\Omega_2) \bar\rho(\bm\Omega_3) \colon \right]\rangle \\ \nonumber & =\frac{N}{\left(\sqrt{4\pi}\right)^3}\Bigg[N \bar{D}^{(3)}(L_1,L_2,L_3) - \sqrt{4\pi}\left\{\begin{array}{ccc} L_1 & L_2 & L_3\\ Q & Q & Q\end{array}\right\} \\ \nonumber &\times \prod_j \mathcal{F}(L_j)\Bigg( \bigg(\sum_j (-1)^{j(L_1+L_2+L_3)}\frac{(2L_j+1)\bar{S}(L_j)}{\mathcal{F}(L_j)^2}\bigg)\\ & - \left((-1)^{L_1+L_2+L_3}+1\right)\frac{4\pi}{(2Q+1)}\Bigg) \Bigg].
\end{align}
To finally obtain the relation between $\bar{D}^{(3)}$ and $D^{(3)}$, as given in Eq.~\eqref{eq: D3_proj_unproj_relation}, we equate (a) and (b) from above and write the whole expression in terms of only unprojected structure factors. Conversion from $\bar S$ to $S$ is given in Eq.~\eqref{eq: relation_S_Sbar}.

\section{Sum rule for projected $3$-density correlators of fermionic states}
\label{App: sum_rule_D3bar}

In this appendix, we derive a sum rule that the LLL-projected $3$-density correlators of uniform fermionic states obey, analogous to a sum rule for the $2$-correlator case: $\sum_L \bar{S}(L)(2L{+}1){=}(2Q{+}1)$~\cite{Dora25}. A similar calculation for three-point density correlation functions on the plane has been worked out in Ref.~\cite{Brownlie00}. The underlying idea remains the same: the Pauli exclusion principle restricts clustering of fermions at any point in space.

On a sphere, the three-point density correlation function in real space for a uniform LLL-projected ground state is defined as
\begin{align}
\label{eq: 3point_density_correlation}
    \nonumber
    g^{(3)}(\Omega_{12}, \Omega_{23}, \Omega_{31})&=\frac{1}{\rho_0^3}\langle\colon \rho(\bm\Omega_1)\rho(\bm\Omega_2)\rho(\bm\Omega_3) \colon\rangle \\
    & = \frac{1}{\rho_0^3}\langle\colon \bar\rho(\bm\Omega_1) \bar\rho(\bm\Omega_2) \bar\rho(\bm\Omega_3) \colon\rangle,
\end{align}
where $\rho_0{=}N/(4\pi Q)$ is the uniform density. $g^{(3)}$ must vanish for fermions when they all approach together to a common point $\bm\Omega$. Expanding the normal-ordered product of the projected density operators, we thus find
\begin{align}
\label{eq: g3_000}
    \nonumber
    & g^{(3)}(0,0,0)=\frac{1}{\rho_0^3}\Bigg[\langle\bar\rho(\bm\Omega)^3\rangle-3\langle\bar\rho(\bm\Omega)^2\rangle \sum_{m=-Q}^Q\left|Y_{m}^Q(\bm\Omega)\right|^2 \\ & \quad + 2\langle\bar\rho(\bm\Omega)\rangle \Bigg(\sum_{m=-Q}^Q \left|Y_{m}^Q(\bm\Omega)\right|^2\Bigg)^2 \Bigg].
\end{align}
The first term in the above equation is related to $\bar{D}^{(3)}$ as
\begin{align}
\label{eq: g3_000_term1_expansion}
    \nonumber
    & \langle\bar\rho(\bm\Omega)^3\rangle {=} \sum_{L_i}\sum_{M_i} \langle \bar\rho_{L_1,M_1} \bar\rho_{L_2,M_2} \bar\rho_{L_3,M_3}\rangle \prod_{j=1}^3\left[Y_{L_j,M_j}(\bm\Omega)\right]^* \\ \nonumber & {=} {\sum_{L_i, M_i}} \frac{N^2 \bar{D}^{(3)}(L_1,L_2,L_3)}{\left(\sqrt{4\pi}\right)^3} \begin{pmatrix} L_1 & L_2 & L_3 \\ M_1 & M_2 & M_3\end{pmatrix}\prod_{j=1}^3\left[Y_{L_j,M_j}(\bm\Omega)\right]^* \\ &{=} \sum_{L_i} \frac{N^2 \bar{D}^{(3)}(L_1,L_2,L_3)}{(4\pi)^3} \left(\begin{array}{ccc} L_1 & L_2 & L_3 \\ 0 & 0 & 0\end{array} \right) \prod_{j=1}^3\sqrt{(2L_j{+}1)},
\end{align}
where each $L_i$ runs from $0$ to $2Q$ in integer steps and each $M_i$ runs from ${-}L_i$ to ${+}L_i$ in integer steps. To obtain the last line, we carried out the sum over $M_i$ as follows:
\begin{align}
    \nonumber & \sum_{M_i} \left(\begin{array}{ccc} L_1 & L_2 & L_3 \\ M_1 & M_2 & M_3\end{array} \right) \prod_j \left[Y_{L_j,M_j}(\bm\Omega)\right]^* \\ &= \left(\begin{array}{ccc} L_1 & L_2 & L_3 \\ 0 & 0 & 0\end{array} \right) \prod_j \sqrt{\frac{2L_j+1}{4\pi}}.
\end{align}

The second term in Eq.~\eqref{eq: g3_000} simplifies by noting that the sum $\sum_m \left|Y_{m}^Q(\bm\Omega)\right|^2{=}(2Q{+}1)/(4\pi)$ and that
\begin{align}
\label{eq: exp_rhobar_squared}
    \nonumber
    &\langle \bar\rho(\bm\Omega)^2\rangle = \sum_{L=0}^{2Q} \frac{N\bar{S}(L)}{4\pi}\sum_{M=-L}^L |Y_{L,M}(\bm\Omega)|^2 \\ & = \sum_L \frac{N\bar{S}(L)}{(4\pi)^2}(2L{+}1) = \frac{N(2Q+1)}{(4\pi)^2},
\end{align}
where in the last step we used the sum rule $\sum_L \bar{S}(L)(2L{+}1){=}(2Q{+}1)$. The third term in Eq.~\eqref{eq: g3_000} simplifies with the aid of Eq.~\eqref{eq: exp_rho_exp_rhobar}. Finally, we set $g^{(3)}(0,0,0)$ to zero and obtain the sum rule:
\begin{align}
\label{eq: sum_rule_fermion_D3bar}
    \nonumber
    &\sum_{L_1,L_2,L_3} \bar{D}^{(3)}(L_1,L_2,L_3)\left(\begin{array}{ccc} L_1 & L_2 & L_3 \\ 0 & 0 & 0\end{array} \right) \prod_{j=1}^3\sqrt{(2L_j{+}1)}\\ &\quad = \frac{(2Q+1)^2}{N}.
\end{align}

\section{Expectation value of the three-body Hamiltonian}
\label{App: energy_3body_derivation}

We derive here the expectation value of the three-body Hamiltonian as given in Eq.~\eqref{eq: 3body_energy_proj_Hamiltonian} starting from its real-space form given in Eq.~\eqref{eq: 3body_proj_Hamiltonian}. First, we expand the interaction potential $V(\Omega_{12}, \Omega_{23}, \Omega_{31})$ in spherical harmonics using Eq.~\eqref{eq: 3body_potential_expansion}. The integrals over elements $d\bm\Omega_i$ contain spherical harmonics and a normal-ordered product of the projected density operators. Notice that this is equivalent to applying the operator $\hat{\mathcal{I}}$ introduced in Appendix~\ref{App: relation_proj_unproj_D3}:
\begin{align}
    \nonumber & \bar{H}^{(3)} = \frac{\left(\sqrt{4\pi}\right)^3}{6}\sum_{L_1,L_2,L_3} V_{L_1,L_2,L_3}\sum_{M_1,M_2,M_3} \\ & \times \left(\begin{array}{ccc} L_1 & L_2 & L_3 \\ M_1 & M_2 & M_3\end{array} \right) \hat{\mathcal{I}}[\colon \bar\rho(\bm\Omega_1)\bar\rho(\bm\Omega_2)\bar\rho(\bm\Omega_3)\colon].
\end{align}

Next, we take the expectation value of the Hamiltonian. Together with the Wigner-$3j$ symbol $\{(L_1, M_1),(L_2, M_2),(L_3, M_3)\}$ and the outer sum over $M_i$, we realize that this is the same quantity which we had obtained in Eq.~\eqref{eq: appendix1_result_proj}. Since the interaction potential is symmetric under inversion $\bm\Omega_i{\rightarrow}{-}\bm\Omega_i$ of all the particles, it follows from Eq.~\eqref{eq: 3body_potential_expansion} that $V_{L_1, L_2, L_3}$ is non-zero if and only if $L_1{+}L_2{+}L_3$ is even. With this simplification, we find that the first, second and third terms of Eq.~\eqref{eq: appendix1_result_proj} are equal to $\langle\bar{\rm{h}}^{(3)}\rangle,\langle\bar{\rm{h}}^{(2)}\rangle$ and $\langle\bar{\rm{h}}^{(1)}\rangle$, respectively, assuming $L_1{+}L_2{+}L_3$ is even.

\section{Obtaining harmonic expansion coefficients $V_{L_1,L_2,L_3}$ for unit-strength pseudopotentials $V_{\mathfrak{m^\prime}}^{(3)}{=}\delta_{\mathfrak{m},\mathfrak{m'}}$}
\label{App: expansion_coeffs_V_L1_L2_L3}

In this appendix, we derive an expression for the harmonic expansion coefficients $V_{L_1, L_2, L_3}$ [Eq.~\eqref{eq: V_L1_L2_L3_final}], for the three-body interaction potential given in terms of 
pseudopotentials $V_{\mathfrak{m^\prime}}^{(3)}{=}\delta_{\mathfrak{m},\mathfrak{m'}}$. As written in Sec.~\ref{sec: Triplet_amplitudes}, the LLL-projected Hamiltonian for such a pseudopotential reduces to
\begin{align}
\label{eq: Hbar_expansion_T_JM}
    \nonumber
    & \bar{H}^{(3)} = \sum_{i<j<k} \hat{\mathcal{P}}^{(3)}_{ijk}(\mathfrak{m}) = \frac{1}{3!}\sum_{M=-J}^J T^\dagger_{J,M} T_{J,M} \\ & = \sum_{\{m_j\}}A^{m_1,m_2,m_3}_{m_4,m_5,m_6}~\chi_{m_1}^\dagger\chi_{m_2}^\dagger\chi_{m_3}^\dagger \chi_{m_6}\chi_{m_5}\chi_{m_4}.
\end{align}
Here, $T^\dagger_{J,M}$ are three-particle operators given in Eq.~\eqref{eq: operator_T_J} and $A^{m_1,m_2,m_3}_{m_4,m_5,m_6}{=}(1/6)C^{m_1,m_2,m_3}_{J,M} C^{m_4,m_5,m_6}_{J,M}$. The real coefficients $C$ are normalized to unity: $\sum_{m_1,m_2,m_3}(C^{m_1,m_2,m_3}_{L,M})^2{=}1$. By the definition of $T_{J,M}^\dagger$, $A$ is non-zero only if $m_1{+}m_2{+}m_3{=} m_4{+}m_5{+}m_6 {=} M$ and $|M|{\le}J$. $\{m_j\}$ in the sum refers to these two constraints. Using Eq.~\eqref{eq: 3body_potential_expansion} to expand the real-space interaction potential in terms of angular momentum-space coefficients $V_{L_1, L_2, L_3}$, the three-body Hamiltonian given in Eq.~\eqref{eq: 3body_proj_Hamiltonian} can also be written as
\begin{align}
\label{eq: Hbar_expansion_V_L1L2L3}
    \nonumber
    & \bar H^{(3)}=\frac{\left(\sqrt{4\pi}\right)^3}{6} \sum_{L_i} V_{L_1,L_2,L_3} \sum_{\{m_j\}}\prod_{i=1}^{3}\bar{\rho}(L_i,M_i,m_i) \\ & \times \left(\begin{array}{ccc} L_1 & L_2 & L_3 \\ M_1 & M_2 & M_3\end{array} \right) \chi^\dagger_{m_1} \chi^\dagger_{m_2}\chi^\dagger_{m_3}\chi_{m_6}\chi_{m_5}\chi_{m_4},
\end{align}
where $\bar{\rho}(L_i,M_i,m_i)$ is given in Eq.~\eqref{eq: rhobar_L_M_m}. It fixes $M_i{=}m_i{-}m_{i+3}$, hence there is no sum over $M_i$ in the above equation. On comparing Eq.~\eqref{eq: Hbar_expansion_T_JM} with Eq.~\eqref{eq: Hbar_expansion_V_L1L2L3}, we find that
\begin{align}
\label{eq: A_to_V_L1L2L3}
    & A^{m_1,m_2,m_3}_{m_4,m_5,m_6} \nonumber \\ & = \sum_{L_i} \frac{\left(\sqrt{4\pi}\right)^3}{6}V_{L_1,L_2,L_3} \begin{pmatrix} L_1 & L_2 & L_3 \\ M_1 & M_2 & M_3\end{pmatrix} \prod_{i=1}^{3}\bar{\rho}(L_i,M_i,m_i).
\end{align}
The inverse mapping is straightforward to obtain. The Wigner-$3j$ symbols in $\bar\rho(L,M,m)$ follow orthogonality relation:
\begin{equation}
    \sum_{m,m^\prime} \left(\begin{array}{ccc} Q & Q & L \\ -m & m^\prime & M\end{array} \right) \left(\begin{array}{ccc} Q & Q & L^\prime \\ -m & m^\prime & M^\prime\end{array} \right) = \frac{\delta_{L,L^\prime}\delta_{M,M^\prime}}{2L+1}.
\end{equation}
We also know that $\sum_{M_i}\{(L_1,M_1),(L_2,M_2),(L_3,M_3)\}^2{=}1$. Utilizing the explicit form of $\bar{\rho}(L,M,m)$, we thus find the inverse relation for Eq.~\eqref{eq: A_to_V_L1L2L3} to be
\begin{align}
\label{eq: V_L1L2L3_to_A_prefinal}
    \nonumber
    &V_{L_1,L_2,L_3} = \frac{6}{(2Q+1)^3}\prod_{i=1}^3 \sqrt{2L_i+1}\left(\begin{array}{ccc} Q & Q & L_i \\ -Q & Q & 0 \end{array}\right)^{-1}\\ \nonumber & \times \sum_{\{m_j\}}(-1)^{Q+m_1+m_2+m_3} \left(\begin{array}{ccc} L_1 & L_2 & L_3 \\ m_1-m_4 & m_2-m_5 & m_3-m_6 \end{array}\right) \\ & \times A^{m_1,m_2,m_3}_{m_4,m_5,m_6} \prod_{i=1}^3 \left(\begin{array}{ccc} Q & Q & L_i \\ -m_i & m_{i+3} & m_i - m_{i+3} \end{array}\right).
\end{align}
As the total flux $2Q$ increases, the computational cost of finding $V_{L_1, L_2, L_3}$ from the above equation increases as roughly $Q^5$. The aim is to simplify the sum over $\{m_j\}$ using the rotational invariance of the interaction. We do this through the following arguments.

Let us denote all the terms multiplying $A$ inside the sum over $\{m_j\}$ as $W$. It depends only on $L_i$ and $\{m_j\}$, and it includes the sign $(-1)^{Q{+}m_1{+}m_2{+}m_3}$. Let us also write
\begin{equation}
    \sum_{\{m_j\}} W A^{m_1,m_2,m_3}_{m_4,m_5,m_6} = \sum_{M=-J}^J \left[\text{block M}\right],
\end{equation}
where ``[block M]'' refers to the sum over $\{m_j\}$. There are $2J{+}1$ such blocks. From the definition of $T^\dagger_{J, M}$ and the (anti)symmetry of C, it follows that
\begin{equation}
\label{eq: chi_m_T_JM_0}
    \chi_{m_6}\chi_{m_5}\chi_{m_4}T^\dagger_{J,M}|0\rangle = 3!~C^{m_4,m_5,m_6}_{J,M}|0\rangle,
\end{equation}
where $|0\rangle$ is the vacuum state. Following a simple algebra and with the aid of Eq.~\eqref{eq: chi_m_T_JM_0}, we see that
\begin{align}
    \nonumber & \text{[block M]} \\ \nonumber &= \frac{1}{(3!)^3}\langle 0|T_{J,M} \left(\sum_{\{m_j\}}W \chi^\dagger_{m_1} \chi^\dagger_{m_2}\chi^\dagger_{m_3}\chi_{m_6}\chi_{m_5}\chi_{m_4}\right) T^\dagger_{J,M}|0 \rangle \\ &= \text{[block J]},
\end{align}
where the last step follows from the Wigner--Eckart theorem~\cite{Biedenharn84} as the operator inside the expectation is a rotational invariant. Therefore, Eq.~\eqref{eq: V_L1L2L3_to_A_prefinal} simplifies to the final form of $V_{L_1,L_2,L_3}$ given in Eq.~\eqref{eq: V_L1_L2_L3_final}. The computational cost reduces to finding just a handful of Fock states from the top block, rather than ${\sim} Q^5$.

It remains to determine the coefficients $C^{m_1,m_2,m_3}_{J,J}$ entering into block $J$. Following Ref.~\cite{Kang17}, we use the fact that, for the non-degenerate cases considered here, $T^\dagger_{J, J}|0\rangle$ is, up to normalization, the unique three-particle state with $m_1{+}m_2{+}m_3{=}J$ that is annihilated by the raising operator
\begin{equation}
\label{eq: L_plus}
    L^{(3)}_+=\sum_{m=-Q}^{Q-1}\sqrt{(Q-m)(Q+m+1)}\;\chi^\dagger_{m+1}\chi_m .
\end{equation}
The construction proceeds in four steps.
(i) We list the three-particle Fock states with total angular momentum $J{=}3Q{-}\mathfrak{m}$, taking $m_1{\ge}m_2{\ge}m_3$ for bosons and $m_1{>}m_2{>}m_3$ for fermions.
(ii) We compute the matrix of $L_+^{(3)}$ from these states to the Fock states with total angular momentum $J{+}1$, and find its null space. If no states with total $J{+}1$ exist, the state with total $J$ is itself the highest-weight state.
(iii) We write the normalized null vector thereby obtained as $T^\dagger_{J, J}|0\rangle/\sqrt{3!} {=}\sum_s\gamma_s|s\rangle$ with $\sum_s\gamma_s^2{=}1$, where $|s\rangle$ are normalized Fock states.
(iv) Every ordering of the orbitals of $|s\rangle$ appears in the sum of $T^\dagger_{J,J}$. Hence, for each distinct ordering, $C{=}\gamma_s\sqrt{\prod_k n_k!/3!}$ for bosons, where $n_k$ are the occupation numbers of $|s\rangle$, and $C{=}\gamma_s\,\mathrm{sgn}(m_1 m_2 m_3)/\sqrt{3!}$ for fermions, where $\mathrm{sgn}(m_1 m_2 m_3)$ is the sign of the ordering relative to $m_1{>}m_2{>}m_3$. This choice satisfies normalization condition $\sum_{m_1,m_2,m_3}(C^{m_1,m_2,m_3}_{J,J})^2{=}1$. Since $L_+^{(3)}$ has real matrix elements, the $\gamma_s$ can be chosen real.

\subsection{Worked out examples for both fermions and bosons}
We now illustrate the procedure of finding $V_{L_1,L_2,L_3}$
for smallest $\mathfrak{m}$ states with an arbitrary flux $2Q$.

(i) Bosons, $\mathfrak{m}{=}0$. The only Fock state with total angular momentum $J{=}3Q$ has all three bosons in orbital $m{=}Q$, and no state with total $J{+}1$ exists. Hence $C^{Q,Q,Q}_{J,J}{=}1$ and $A^{Q,Q,Q}_{Q,Q,Q}{=}1/6$. In Eq.~\eqref{eq: V_L1_L2_L3_final}, all $m_j{=}Q$, so each single-particle Wigner-$3j$ symbol cancels the corresponding inverse $3j$ symbol in the prefactor. This gives the closed form
\begin{equation}
    V_{L_1,L_2,L_3}=\frac{6Q+1}{(2Q+1)^3}\left(\begin{array}{ccc} L_1 & L_2 & L_3 \\ 0 & 0 & 0 \end{array}\right)\prod_{i=1}^3\sqrt{(2L_i+1)}.
\end{equation}

(ii) Bosons, $\mathfrak{m}{=}2$. Two Fock states have total angular momentum $J{=}3Q{-}2$. In the first, $|s_1\rangle$, two bosons occupy $m{=}Q$ and one occupies $m{=}Q{-}2$. In the second, $|s_2\rangle$, one boson occupies $m{=}Q$ and two occupy $m{=}Q{-}1$. The only state with total angular momentum $J{+}1$ is $|s_3\rangle$, which has two bosons in $m{=}Q$ and one in $m{=}Q{-}1$. From Eq.~\eqref{eq: L_plus},
\begin{equation}
    L_+^{(3)}|s_1\rangle=\sqrt{2(2Q-1)}\,|s_3\rangle,\quad L_+^{(3)}|s_2\rangle=\sqrt{8Q}\,|s_3\rangle,
\end{equation}
so the normalized null vector is $\left(2\sqrt{Q}\,|s_1\rangle{-}\sqrt{2Q{-}1}\,|s_2\rangle\right)/\sqrt{6Q{-}1}$. For each of the three orderings of $(Q,Q,Q{-}2)$ we therefore have $C{=}2\sqrt{Q}/\sqrt{3(6Q{-}1)}$, and for each of the three orderings of $(Q,Q{-}1,Q{-}1)$ we have $C{=}{-}\sqrt{2Q{-}1}/\sqrt{3(6Q{-}1)}$. The non-zero coefficients in block $J$ are
\begin{align*}
    & A_{11}=\frac{2Q}{9(6Q-1)},\quad
    A_{22}=\frac{2Q-1}{18(6Q-1)},\\ &
    A_{12}=A_{21}=-\frac{\sqrt{Q(2Q-1)}}{9(6Q-1)}.
\end{align*}
Here, for example, $A_{12}$ denotes $A^{m_1,m_2,m_3}_{m_4,m_5,m_6}$ with $(m_1,m_2,m_3)$ any ordering of $(Q,Q,Q{-}2)$ and $(m_4,m_5,m_6)$ any ordering of $(Q,Q{-}1,Q{-}1)$. Inserting these into Eq.~\eqref{eq: V_L1_L2_L3_final}, the sum runs over $6{\times}6{=}36$ pairs of ordered triplets, with $2J{+}1{=}6Q{-}3$.

(iii) Fermions, $\mathfrak{m}{=}3$. The only Fock state with total angular momentum $J{=}3Q{-}3$ has orbitals $m{=}Q,Q{-}1,Q{-}2$ occupied. No state with total angular momentum $J{+}1$ exists as no two fermions can occupy the same orbital. Hence $C{=}\mathrm{sgn}(m_1 m_2 m_3)/\sqrt{6}$ for each of the six orderings, and
\begin{equation}
    A^{m_1,m_2,m_3}_{m_4,m_5,m_6}=\frac{1}{36}\,\mathrm{sgn}(m_1 m_2 m_3)\,\mathrm{sgn}(m_4 m_5 m_6),
\end{equation}
where $\mathrm{sgn}$ is the sign of the ordering relative to $(Q,Q{-}1,Q{-}2)$. As before, the sum in Eq.~\eqref{eq: V_L1_L2_L3_final} runs over $36$ pairs of ordered triplets.

\subsection{Sum rules for $V_{L_1,L_2,L_3}$}
After some algebra that involves the use of standard identities of Wigner-$3j$ and Wigner-$6j$ symbols, we arrive at the following two sum rules for $V_{L_1, L_2, L_3}$:
\begin{align}
    \label{eq: sum_rules_V_L1_L2_L3}
    \nonumber &\sum_{L_1,L_2,L_3} V_{L_1,L_2,L_3} \Bigl(\prod_{i=1}^3\mathcal{F}(L_i)\Bigr) \left\{ \begin{array}{ccc} L_1 & L_2 & L_3 \\ Q & Q & Q\end{array} \right\}=\frac{2J+1}{(\sqrt{4\pi})^3}, \\
    &\quad \sum_{L} V_{L,L,0} \frac{(-1)^L\mathcal{F}(L)^2}{\sqrt{2L+1}}= \eta \frac{2J+1}{4\pi(2Q+1)}.
\end{align}
Here, $\eta{=}{+}1$ for bosons and ${-}1$ for fermions. Both sum rules are used to obtain an exact expression for the triplet amplitudes of the $\nu{=}1$ IQH state [see Eq.~\eqref{eq: 3body_triplet_amplitude_IQH_exapnded}]. Moreover, the first sum rule above also simplifies the last term involving $\rm{\bar{h}}^{(1)}$ in Eq.~\eqref{eq: 3body_energy_proj_Hamiltonian}.

\section{Equivalence between the Jain-Kamilla and direct projections for the composite fermion exciton for Laughlin states}
\label{App: equivalence_JK_direct_CFE}

In this appendix, we will show the equivalence between the Jain-Kamilla and direct projections for the composite fermion exciton for Laughlin states. We will discuss this in the context of spherical geometry.

The JK method is defined in terms of the operators $D_{u_j}$ and $D_{v_j}$, which stand for $\partial_{u_j}$ and $\partial_{v_j}$, respectively. Depending on the value of $n$, which is the CF-LL or $\Lambda$L index of the CF particle, the projection operator contains terms of the form $D^s_{u_j} D^{n-s}_{v_j}$, where $u,v$ are the spinor coordinates on the sphere. This operator acts trivially on the part of the Jastrow factor that is independent of $j$, and acts non-trivially on the following part:
\begin{equation}
    J^{2p}_{j} = \prod_{1{\leq}k{\leq N}, k\neq j} (u_j v_k-u_k v_j)^{2p}.
\end{equation}
The non-trivial action can be broken down into the following pieces.
\begin{eqnarray}
    J^{-2p}_{j} D_{u_j} J^{2p}_{j} &=& 2p\sum_{1{\leq}k{\leq N}, k\neq j} \frac{v_k}{u_j v_k - u_k v_j} {+} \frac{\partial}{\partial u_{j}}, \\
    J^{-2p}_{j} D_{v_j} J^{2p}_{j} &=& 2p\sum_{1{\leq}k{\leq N}, k\neq j} \frac{-u_k}{u_j v_k - u_k v_j} {+} \frac{\partial}{\partial v_{j}}.
\end{eqnarray}
These are identical to the standard JK projection results [see Eqs. (J.27), (J.28) of Ref.~\cite{Jain07}], but with the vorticity factor $p$ replaced by $2p$. Therefore, exact or direct projection~\cite{Girvin84b} can be carried out for the CF-exciton of the Laughlin states, where there is only one CF particle outside the LLL, by using the JK projection, with $p$ replaced by $2p$. Moreover, in the lowest-lying CFE (what is referred to as CFE), where the CF particle resides in $n{=}1~\Lambda$L, the factor change from $p$ to $2p$ plays no role since it is merely factored out as an overall scale~\cite{Balram15a}. Therefore, in this particular case, the exact projection is identical to the JK projection up to an overall normalization, and this is the result we used in the main text.

\begin{figure}[tbh!]
\includegraphics[width=0.99\columnwidth]{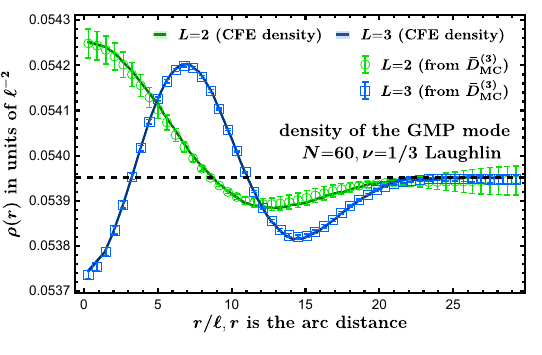}
 \caption{Density of the Girvin-MacDonald-Platzman (GMP) density-wave mode at orbital angular momentum $L$ and azimuthal angular momentum $M{=}{-}L$ calculated using regularized three-body correlators $\bar{D}^{(3)}_{\rm MC}$ [defined in Eq.~\eqref{eq: projD3_def}], which are obtained from $D_{\rm MC}^{(3)}$ [see Eq.~\eqref{eq: D3_proj_unproj_relation}] via Monte Carlo (MC) simulations, for the $\nu{=}1/3$ Laughlin state for $N$ electrons as a function of the arc distance (in units of the magnetic length $\ell$) on the sphere. A comparison with the composite fermion exciton density for the same system is shown. A dashed horizontal line marks the background uniform ground-state density $\rho_{0}{=}N/(4\pi R^2)$, where $R$ is the sphere radius.}
 \label{fig: GMP_density_MCD3_CFE}
\end{figure}

\section{Derivation of the Oscillator strength formula}
\label{App: osc_strength_derivation}

In this appendix, we derive an expression for the oscillator strength $\bar{F}(L)$ for three-body Hamiltonians. We start with the definition of $\bar{F}(L)$ as given in Eq.~\eqref{eq: GMP_gap_osc_term}:
\begin{equation}
\label{eq: osc_strength_in_H3}
    \bar{F}(L)=\frac{1}{2}\langle \left[ \left[\bar{\rho}_{L,M}\right]^\dagger,\left[ \bar{H}^{(3)},\bar{\rho}_{L,M} \right] \right]\rangle_{\Psi_\nu}.
\end{equation}
We can set $M{=}0$ without loss of generality since the GMP gap is a rotationally invariant quantity and use $\bar\rho^\dagger_{L,0}{=}\bar\rho_{L,0}$. As specified in Sec.~\ref{subsec: threeB_correlations_GMP_dispersion}, the single-body operator terms from the Hamiltonian do not make any contribution to $\bar{F}(L)$. Three-body and two-body contributions are denoted as $f_L^{(3)}$ and $f_L^{(2)}$ in Eq.~\eqref{eq: osc_strength_derived}.

Let us first look at the two-body density operator terms from the Hamiltonian. Following the same steps as in the derivation of Eq.~\eqref{eq: proj_product_simplification_2}, we find that
\begin{align}
\label{eq: fL2_orig}
    \nonumber & f^{(2)}_L = \mathcal{F}(L_1)\mathcal{F}(L_2)\mathcal{F}(L_3) \left\{ \begin{array}{ccc} L_1 & L_2 & L_3 \\ Q & Q & Q\end{array} \right\}\\ & \times \sum_{i=1}^3 \frac{1}{\mathcal{F}(L_i)^2} \sum_{M_i=-L_i}^{L_i} \langle\left[ \bar\rho_{L,0}, \left[ \bar\rho_{L_i,M_i}^\dagger \bar\rho_{L_i,M_i}, \bar\rho_{L,0} \right] \right] \rangle.
\end{align}
Making use of the commutation relation between LLL-projected density operators, the expectation of the commutation simplifies to~\cite{Dora24}:
\begin{align}
\label{eq: fL2_commutation_operators}
    \nonumber & \langle \left[ \bar\rho_{L,0}, \left[ \bar\rho_{L_i,M_i}^\dagger \bar\rho_{L_i,M_i}, \bar\rho_{L,0} \right] \right] \rangle = \frac{N}{4\pi} \sum_{\lambda} \bigg( 2\alpha_{\lambda}^{(L_i,L,M_i,0)} \\ & \times \alpha_{L_i}^{(L,\lambda,0,M_i)}\bar{S}(L_i) + 2\left(\alpha_{\lambda}^{(L_i,L,M_i,0)}\right)^2 \bar{S}(\lambda)\bigg),
\end{align}
where $\lambda$ runs from $|L{-}L_i|{+}1$ to $|L{+}L_i{-}1|$ in steps of two. Note that all the $M_i$ dependence comes from coefficients $\alpha$. Let us then write these coefficients as
\begin{equation}
    \alpha^{L_1,L_2,M_1,M_2}_{\lambda}{=}\tilde{\alpha}^{L_1,L_2}_{\lambda}(-1)^{M_1{+}M_2} \left(\begin{array}{ccc} L_1 & L_2 & \lambda \\ M_1 & M_2 & {-}M_1{-}M_2\end{array} \right),
\end{equation}
where
\begin{align}
    \tilde{\alpha}^{L_1,L_2}_{\lambda} = -2(2\lambda + 1)\frac{\mathcal{F}(L_1)\mathcal{F}(L_2)}{\mathcal{F}(\lambda)}\left\{\begin{array}{lll}
    L_1 & L_2 & \lambda \\
    Q & Q & Q
    \end{array}\right\}
\end{align}
when $L_1{+}L_2{+}\lambda$ is odd; otherwise it is zero.

We put Eq.~\eqref{eq: fL2_commutation_operators} in Eq.~\eqref{eq: fL2_orig} and perform sum over $M_i$ using the usual orthogonality relation of the Wigner-$3j$ symbols to find the final expression:
\begin{align}
\label{eq: osc_strength_fL2}
    \nonumber & f_L^{(2)} = \frac{N}{4\pi}\frac{\mathcal{F}(L_1)\mathcal{F}(L_2)\mathcal{F}(L_3)}{2L+1} \left\{ \begin{array}{ccc} L_1 & L_2 & L_3 \\ Q & Q & Q\end{array} \right\} \\ \nonumber & \times\sum_i \left(\frac{4}{\mathcal{F}(L_i)^2}\right)\sum_\lambda \Bigg[ \frac{1}{2}(\tilde{\alpha}^{L,L_i}_\lambda)^2\bar{S}(\lambda) - 2\mathcal{F}(L)^2 \\ & \times (2L_i+1)(2\lambda+1)\left\{ \begin{array}{ccc} L_i & L & \lambda \\ Q & Q & Q\end{array} \right\}^2 \bar{S}(L_i) \Bigg].
\end{align}

Similarly, the three-body density operator term from the Hamiltonian contributes to the oscillator strength
\begin{align}
\label{eq: fL3_orig}
    \nonumber & f_L^{(3)}(L_1,L_2,L_3) = \sum_{M_i} \left(\begin{array}{ccc} L_1 & L_2 & L_3 \\ M_1 & M_2 & M_3\end{array} \right) \\ & \times \langle\left[ \bar\rho_{L,0}, \left[ \bar\rho_{L_1,M_1} \bar\rho_{L_2,M_2} \bar\rho_{L_3,M_3}, \bar\rho_{L,0} \right] \right] \rangle.
\end{align}
Expanding the two commutators, we find that $f_L^{(3)}$ contains a total of nine individual terms containing products of three density operators. However, there are only two dissimilar terms that need simplification, while the rest follow in the exact same manner. The first kind is
\begin{align}
\label{eq: fL31_orig}
    \nonumber & f^{(3)(1)}_L =  \sum_{M_i} \left(\begin{array}{ccc} L_1 & L_2 & L_3 \\ M_1 & M_2 & M_3\end{array} \right) \sum_{\lambda,\lambda^\prime} \alpha^{L_1,L,M_1,0}_{\lambda}\alpha^{L,\lambda,0,M_1}_{\lambda^\prime} \\ \nonumber & \times \langle \bar\rho_{\lambda^\prime,M_1} \bar\rho_{L_2,M_2} \bar\rho_{L_3,M_3} \rangle \\ \nonumber & = \frac{N^2}{\left(\sqrt{4\pi}\right)^3}\sum_{M_i} \left(\begin{array}{ccc} L_1 & L_2 & L_3 \\ M_1 & M_2 & M_3\end{array} \right) \sum_{\lambda,\lambda^\prime} \alpha^{L_1,L,M_1,0}_{\lambda}\alpha^{L,\lambda,0,M_1}_{\lambda^\prime} \\ & \times \bar{D}^{(3)}(\lambda^\prime,L_2,L_3) \left(\begin{array}{ccc} \lambda^\prime & L_2 & L_3 \\ M_1 & M_2 & M_3\end{array} \right),
\end{align}
where $\lambda$ runs from $|L{-}L_1|{+}1$ to $|L{+}L_1{-}1|$ in steps of two while $\lambda^\prime$ runs from $|L{-}\lambda|{+}1$ to $|L{+}\lambda{-}1|$ in steps of two. Again, the sums over $M_i$ can be carried out. We first sum over $M_2$ and $M_3$ and utilize the orthogonality relation of the two Wigner-$3j$ symbols in the above equation. This fixes $\lambda^\prime{=}L_1$ and so the $\bar{D}^{(3)}$ can be pulled out of remaining sums over $M_1$ and $\lambda$. Next, we carry out the sum over $M_1$, which contains two $\alpha$ coefficients, and again utilize the orthogonality relation as in the two-body case. Thus, we obtain
\begin{align}
\label{eq: fl31_final}
    \nonumber & f^{(3)(1)}_L (L_1,L_2,L_3) = \frac{-4 N^2 \mathcal{F}(L)^2}{\left(\sqrt{4\pi}\right)^3 (2L+1)} \bar{D}^{(3)}(L_1,L_2,L_3) \\ & \times \sum_{\lambda}(2\lambda+1)\left\{ \begin{array}{ccc} L_1 & L & \lambda \\ Q & Q & Q\end{array} \right\}^2.
\end{align}

The other dissimilar term out of the total nine terms in $f^{(3)}_L$ is
\begin{align}
\label{eq: fL32_orig}
    \nonumber & f^{(3)(2)}_L = \sum_{M_i} \left(\begin{array}{ccc} L_1 & L_2 & L_3 \\ M_1 & M_2 & M_3\end{array} \right) \sum_{\lambda_1,\lambda_2} \alpha^{(L,L_1,0,M_1)}_{\lambda_1} \alpha^{(L_2,L,M_2,0)}_{\lambda_2} \\ \nonumber & \times \langle \bar\rho_{\lambda_1,M_1} \bar\rho_{\lambda_2,M_2} \bar\rho_{L_3,M_3} \rangle \\ \nonumber & = \frac{N^2}{\left(\sqrt{4\pi}\right)^3}\sum_{M_i} \left(\begin{array}{ccc} L_1 & L_2 & L_3 \\ M_1 & M_2 & M_3\end{array} \right) \sum_{\lambda_1,\lambda_2} \alpha^{L,L_1,0,M_1}_{\lambda_1}\alpha^{L_2,L,M_2,0}_{\lambda_2} \\ & \times \bar{D}^{(3)}(\lambda_1,\lambda_2,L_3) \left(\begin{array}{ccc} \lambda_1 & \lambda_2 & L_3 \\ M_1 & M_2 & M_3\end{array} \right),
\end{align}
where $\lambda_1$ runs from $|L{-}L_1|{+}1$ to $|L{+}L_1{-}1|$ in steps of two and $\lambda_2$ runs from $|L{-}L_2|{+}1$ to $|L{+}L_2{-}1|$
in steps of two. As we observe, there are four Wigner-$3j$ symbols inside the sums over $M_i$, and the orthogonality relation cannot be utilized immediately. However, we notice that sums over $M_1$ and $M_3$ contain three Wigner-$3j$ symbols and can be converted to one Wigner-$6j$ symbol and one Wigner-$3j$ symbol following the identity:
\begin{align}
    \nonumber & \sum_{M_1,M_3} (-1)^{M_1} \left(\begin{array}{ccc} L_1 & L_2 & L_3 \\ M_1 & M_2 & M_3\end{array} \right) \left(\begin{array}{ccc} L & L_1 & \lambda_1 \\ 0 & M_1 & -M_1\end{array} \right) \\ \nonumber & \times \left(\begin{array}{ccc} \lambda_1 & \lambda_2 & L_3 \\ M_1 & M_2 & M_3\end{array} \right) \\ & {=} (-1)^{L_2+\lambda_2+L_3-M_2} \left(\begin{array}{ccc} L_2 & \lambda_2 & L \\ M_2 & -M_2 & 0\end{array} \right) \left\{\begin{array}{ccc} L_1 & L_2 & L_3 \\ \lambda_2 & \lambda_1 & L\end{array} \right\}.
\end{align}
The factor $(-1)^{-M_2}$ cancels out with the existing $(-1)^{M_2}$ in $\alpha^{L_2,L,M_2,0}_{\lambda_2}$. Now the sum over $M_2$ can be carried out:
\begin{equation}
    \sum_{M_2} \left(\begin{array}{ccc} L_2 & \lambda_2 & L \\ M_2 & -M_2 & 0\end{array} \right)^2 = \frac{1}{2L+1}.
\end{equation}
In doing so, we swapped two columns of the Wigner-$3j$ symbol coming from $\alpha^{L_2, L, M_2,0}_{\lambda_2}$. This adds $L{+}L_2{+}\lambda_2$ to the overall phase.

Finally, we obtain
\begin{align}
\label{eq: fL32_final}
    \nonumber & f^{(3)(2)}_L (L_1,L_2,L_3) = \frac{N^2}{\left(\sqrt{4\pi}\right)^3(2L{+}1)} \sum_{\lambda_1,\lambda_2} (-1)^{\lambda_1+\lambda_2+L} \\ & \times \tilde{\alpha}^{L,L_1}_{\lambda_1} \tilde{\alpha}^{L_2,L}_{\lambda_2} \bar{D}^{(3)}(\lambda_1,\lambda_2,L_3) \left\{\begin{array}{ccc} L_1 & L_2 & L_3 \\ \lambda_2 & \lambda_1 & L\end{array} \right\}.
\end{align}
Combined, the overall contribution from the three-body density operator term in the Hamiltonian comes out to be
\begin{align}
\label{eq: osc_strength_fL3}
    \nonumber & f^{(3)}_L {=} \frac{N^2}{\left(\sqrt{4\pi}\right)^3(2L{+}1)}\Bigg[ \sum_{i\ne j\ne k} \sum_{\lambda_1,\lambda_2} (-1)^{\lambda_1+\lambda_2+L}~\tilde{\alpha}^{L,L_i}_{\lambda_1}\tilde{\alpha}^{L_j,L}_{\lambda_2} \\ \nonumber & \times \bar{D}^{(3)}(\lambda_1,\lambda_2,L_k) \left\{ \begin{array}{ccc} L_i & L_j & L_k \\ \lambda_2 & \lambda_1 & L\end{array} \right\} - 4\mathcal{F}(L)^2 \bar{D}^{(3)}(L_1,L_2,L_3) \\ & \times \sum_i \sum_\lambda (2\lambda+1)\left\{ \begin{array}{ccc} L_i & L & \lambda \\ Q & Q & Q\end{array} \right\}^2 \Bigg],
\end{align}
where, $i,j,k{\in}\{1,2,3\}$ are distinct. We have also used the fact that the selection rules in $\alpha$ and even parity of $L_1{+}L_2{+}L_3$ force $\lambda_1{+}\lambda_2{+}L_k$ to be even. Hence, $\bar{D}^{(3)}(\lambda_1,\lambda_2,L_k)$ is symmetric under permutations of $(\lambda_1,\lambda_2,L_k)$.

\section{Supplementary figures for triplet amplitudes and GMP gaps}
\label{App: supplementary_figures}

%%%%%%%%%%% Suppl. figures %%%%%%%%%%%
\begin{figure*}[tbh!]
\includegraphics[width=0.99\columnwidth]{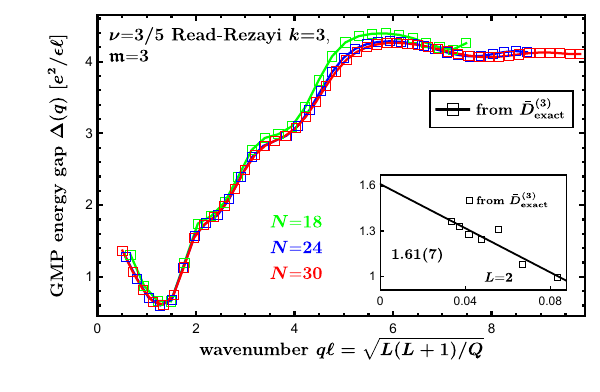}
\includegraphics[width=0.99\columnwidth]{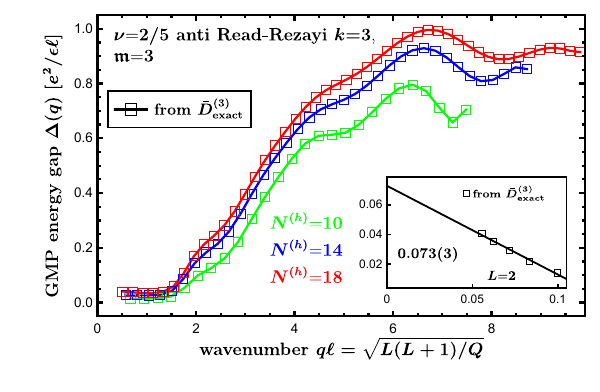}\\
\includegraphics[width=0.99\columnwidth]{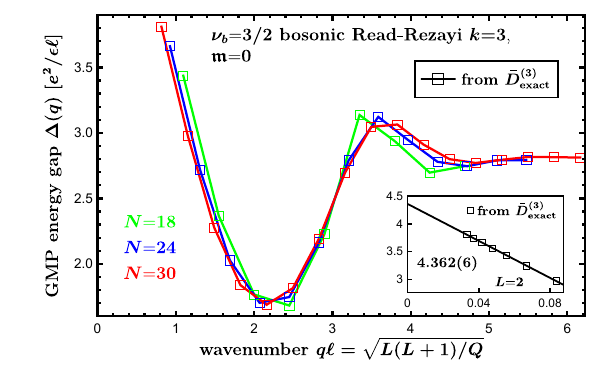}
\includegraphics[width=0.99\columnwidth]{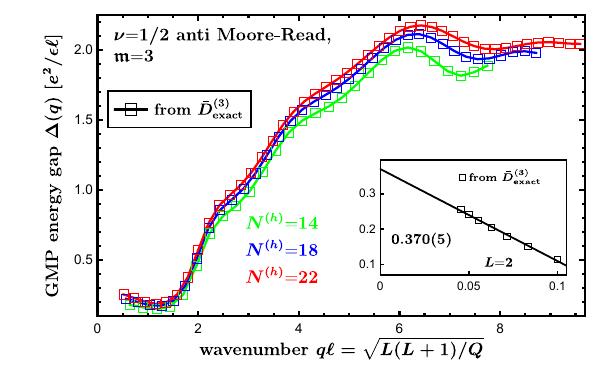}
\caption{Density-corrected dispersion of the Girvin-MacDonald-Platzman (GMP) density-wave mode [see Eqs.~\eqref{eq: GMP_gap_osc_term} and \eqref{eq: osc_strength_derived}] of  $3/5$ RR$3$, $2/5$ anti-RR$3$, $3/2$ bosonic RR$3$, $1/2$ anti-MR trial states, which are not zero-energy eigenstates of three-body interactions, as a function of wavenumber $q\ell$ ($\ell$ set to unity) for various systems using the exact $3$-density correlators. The insets show the density-corrected $L{=}2$ GMP gaps as a function of $1/N$. The gaps quoted inside the insets are the $L{=}2$ gaps extrapolated to the thermodynamic limit.}
\label{fig: GMP_gap_MC_vs_Exact_additional}
\end{figure*}

\begin{figure*}[tbh!]
\includegraphics[width=0.67\columnwidth]{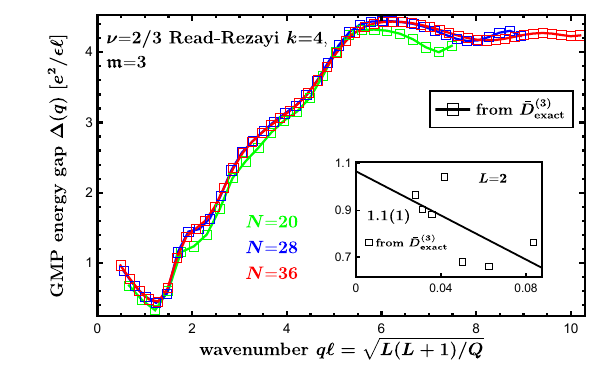}
\includegraphics[width=0.67\columnwidth]{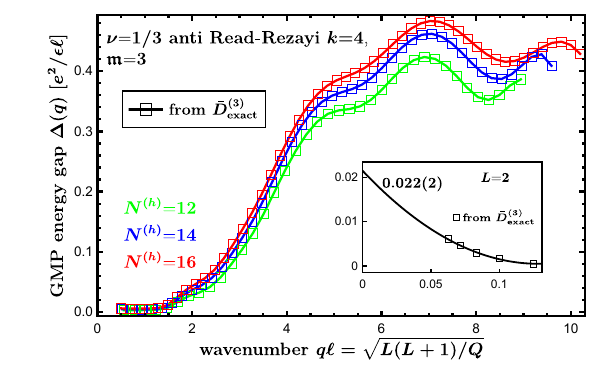}
\includegraphics[width=0.67\columnwidth]{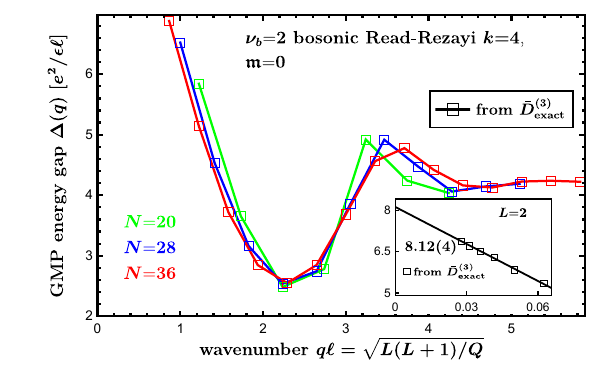}\\
\includegraphics[width=0.67\columnwidth]{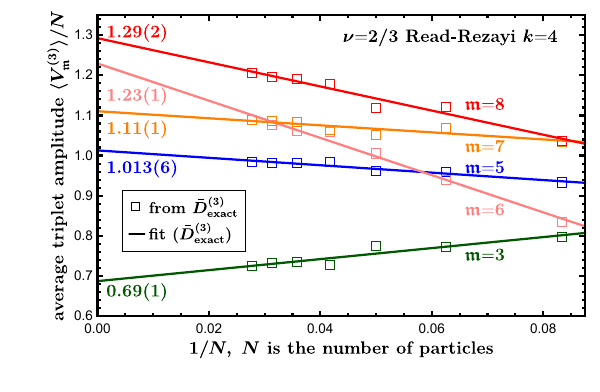}
\includegraphics[width=0.67\columnwidth]{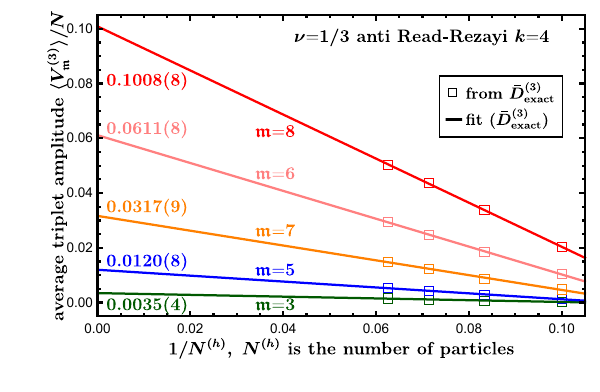}
\includegraphics[width=0.67\columnwidth]{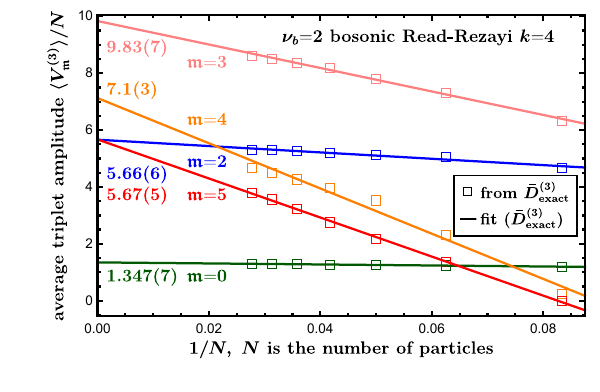}
\caption{(Top panel) Density-corrected dispersion of the Girvin-MacDonald-Platzman (GMP) density-wave mode of the $\nu{=}2/3$ RR$4$, $\nu{=}1/3$ anti-RR$4$ and $\nu_b{=}2$ bosonic RR$4$ states for three-body interactions as a function of wavenumber $q\ell$ ($\ell$ set to unity) for various systems using the exact $3$-density correlators. The insets show the density-corrected $L{=}2$ GMP gaps as a function of $1/N$. The gaps quoted inside the insets are the $L{=}2$ gaps extrapolated to the thermodynamic limit. (Bottom panel) Density-corrected per-particle triplet amplitudes computed using Eq.~\eqref{eq: 3body_energy_proj_Hamiltonian} for the same RR$4$ states as a function of $1/N$ (or $1/N^{(h)}$ for hole-conjugate states) from the exact $3$-density correlators for various three-body relative angular momentum $(\mathfrak{m})$ values. The triplet amplitude values are extrapolated to the thermodynamic limit $1/N{\rightarrow}0$ and are shown on the left side of the plots. Triplet amplitudes for hole-conjugate states are obtained using the procedure outlined in Sec.~\ref{subsec: triplet_amplitudes_hole_conj}.}
\label{fig: TripletAmp_GMP_gap_exact_RR4}
\end{figure*}

In Fig.~\ref{fig: GMP_gap_MC_vs_Exact_additional}, we show the density-corrected GMP gaps as a function of wavenumber $q\ell$, computed using exact $3$-density correlators, for trial states: (i) RR$3$ at $\nu{=}3/5$, (ii) anti-RR$3$ at $\nu{=}2/5$, (iii) bosonic RR$3$ at $\nu_b{=}3/2$ and (iv) anti-MR at $\nu{=}1/2$. Results for the largest system are shown in red. The insets show the density-corrected $L{=}2$ GMP gaps as a function of $1/N$, and the values quoted beside the fitted curves are the thermodynamic-limit extrapolations. The GMP gap derivation [see Eq.~\eqref{eq: GMP_gap_osc_term}] assumes that the trial state is an exact eigenstate of the Hamiltonian. None of the states considered here is an exact eigenstate of the three-body Hamiltonian used in our work. This is because RR$3$ states are exact zero-energy states of four-body interactions, while the anti-states are exact only for the particle–hole-conjugated Hamiltonians. Therefore, the shown gaps are not true variational gaps.  Nevertheless, we show them here for completeness.

In Fig.~\ref{fig: TripletAmp_GMP_gap_exact_RR4}, we show density-corrected GMP gaps and per-particle triplet amplitudes in the top and bottom panels, respectively, for the RR$4$ states using exact $3$-density correlators. Of interest is the anti-RR$4$ state, which is proposed to be a good candidate for the FQH plateau at $\nu{=}7/3$~\cite{Peterson15, Jeong16}. Note that for the anti-RR$4$ state, we have fitted the data quadratically to obtain the extrapolation value and avoided showing the poorly estimated value from linear regression.

%%%%%%%%%%%%%%%%%%%%%%%%%%%%%%%%%%%%%%%%%%%%%%%%%%%%%%%%%%%%%%
\bibliography{main}

\end{document}